\documentclass[11pt,a4paper]{article}
\usepackage[T1]{fontenc}
\usepackage{lmodern}
\usepackage[margin=20mm]{geometry}
\usepackage{amsmath,amssymb,graphicx,booktabs,microtype,array}
\graphicspath{{figures/}{artwork/}}
\newcolumntype{L}[1]{>{\raggedright\arraybackslash}p{#1}}
\usepackage[font=small,labelfont=bf]{caption}
\usepackage{float,placeins}
\usepackage[numbers,sort&compress]{natbib}
\usepackage{xcolor}
\definecolor{documentlink}{RGB}{26,68,112}
\usepackage[colorlinks,allcolors=documentlink]{hyperref}
\hypersetup{
  pdftitle={When forward diagnostics help language agents hand off verified inverse designs},
  pdfauthor={Shaoliang Yang and Jun Wang},
}
\newcommand{\backheading}[1]{\par\medskip\noindent\textbf{#1}\par\nobreak\smallskip}
\title{When forward diagnostics help language agents hand off verified inverse designs}
\author{Shaoliang Yang\textsuperscript{a}, Jun Wang\textsuperscript{a}\thanks{Corresponding author. Email:
\href{mailto:jwang22@scu.edu}{jwang22@scu.edu}.}\\[4pt]
\small \textsuperscript{a}Department of Mechanical Engineering, Santa Clara University\\
\small 500 El Camino Real, Santa Clara, CA 95053, USA}
\date{}

\begin{document}
\maketitle

\begin{abstract}
Inverse design under a deadline requires time to check a candidate as well as to find it. Numerical repairs already use forward-solver diagnostics, but it is unclear whether showing them to a language agent improves verified delivery. We evaluated six configurations from three providers on 60 targets for airfoil lift, periodic rib-cell stiffness and four-bar linkage motion: GPT-6.1-Sol (live under wall-clock deadlines) alongside reconstructed deadline scores from recorded decisions for GPT-6-Astra, Claude Opus 5.5, Claude Sonnet 5.5, Gemini 4 Hydrogen and Gemini 4 Neon. At the longer deadline, showing diagnostics raised observed verified handoffs for every configuration (7--37 of 60 versus 2--18 with solver evidence masked), led by fast GPT-6-Astra (37 versus 18), while live GPT-6.1-Sol verified 18 versus 5 (\(+21.7\) percentage points, simultaneous 95\% interval \(-6.8\) to \(+45.6\)) and slower Anthropic and Google configurations delivered 7--18; no within-configuration simultaneous strict-cap interval against masking ruled out a tie. The live agent also fell short of the prespecified \(+10\)-point gain required to replace the tuned numerical controller (31; upper bound \(+4.5\)) or learned selector (29; \(+6.6\)), and time-matched multi-start numerical search led overall (42). Cutoff-suspended scoring yielded 31--38 verified handoffs across all six aware configurations (versus 4--24 masked), whereas checking and retaining independently passing starting designs eliminated the live gap (19 versus 19) and narrowed slower-model contrasts. With millisecond forward solves, keeping a verified design and managing reply latency can matter as much as choosing a better repair.
\end{abstract}

\noindent\textbf{Keywords}\quad Inverse design, engineering knowledge representation,
language agents, numerical verification, diagnostic feedback, paired evaluation

\section{Introduction}

A design is useful at a deadline only if there is time to check it.
In \emph{inverse design}, the geometry can change while the target,
tolerance and admissibility rules stay fixed. A lift prediction, for
example, can help a designer decide whether to keep an airfoil, repair
it or restart from a supplied second geometry. An unnecessary repair
costs time that could have gone to verification. A promising
prediction can also fail an independent check. A periodic cell can miss
its stiffness target when checked on a mesh fitted to the geometry, and a
linkage can reach the specified positions without operating over the entire
cycle. The next engineering step depends on which geometry was checked and
what that check established.

Forward diagnostics inform the choice. The sign of a residual distinguishes
too much lift from too little. Convergence says the equations were solved,
not that the target was met. A finite-difference probe can show whether
changing the geometry moves a prediction in the desired direction. The
absence of a probe may mean no repair has been tried, not that the response
is insensitive. These observations describe the forward model. The
independent check decides whether the design can be handed off.

Does a language agent need to see the solver evidence if its repair
tools already use it? Periodic-cell search uses simulator feedback and
AirfoilAgent brings aerodynamic sensitivities into an agent workflow
\citep{priorcellsearch,fan2026}, but neither isolates what the policy
gains from seeing that evidence. We call this the \emph{observability gap}.
An agent that sees the evidence may avoid an unnecessary restart, but
its reply also takes time that could be spent on the repair itself.

We test whether showing diagnostics changes verified delivery on 60
held-out airfoil, periodic rib-cell and four-bar linkage targets. The
comparison covers six large language model (LLM) configurations across
OpenAI (GPT-6.1-Sol live; GPT-6-Astra reconstructed), Anthropic
(Claude Opus 5.5 and Claude Sonnet 5.5 reconstructed) and Google
(Gemini 4 Hydrogen and Gemini 4 Neon reconstructed). It makes three
contributions.
\begin{enumerate}
  \item A decision record shows which geometry a prediction describes and how
  far it is from the target. The independent verdict remains hidden.
  \item A paired evaluation tests diagnostic exposure against masking across
  all six configurations and compares them with a tuned numerical controller
  and a learned selector under matched wall-clock deadlines.
  \item Replays, solver checks and time-matched search test where
  reply latency, retaining a passing start, raster resolution and search
  time govern delivery.
\end{enumerate}

\begin{figure}[!htbp]
\centering
\includegraphics[width=\linewidth,height=0.81\textheight,keepaspectratio]{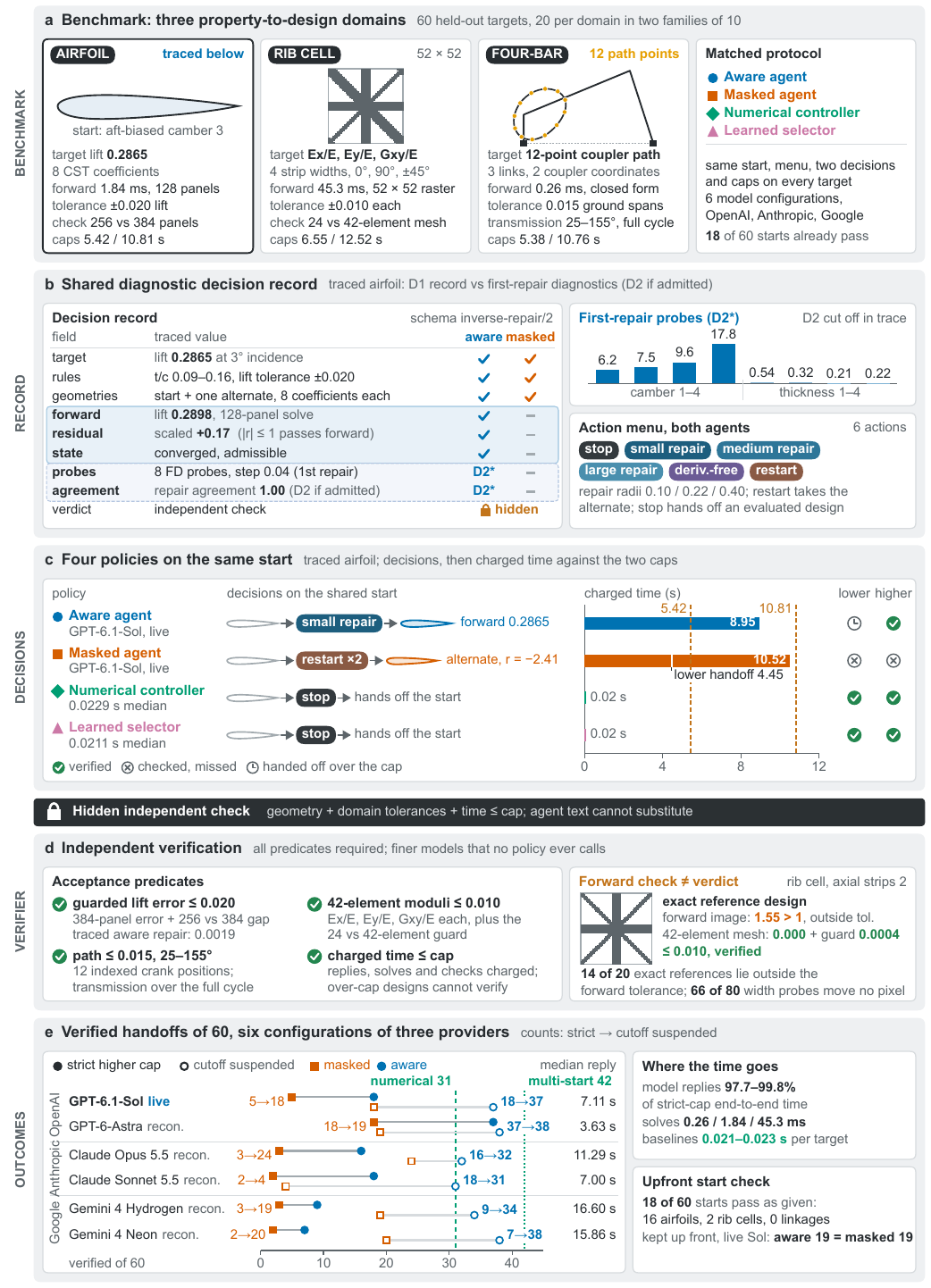}
\caption{From brief to verified handoff. (a) Three tasks share the
same protocol and end-to-end wall-clock time limits (caps). CST is the class--shape transformation used to describe
airfoil geometry. (b) Both agents choose from the same six actions,
but only the aware agent sees forward-solver evidence at decision 1 (D1).
Finite-difference probes (computed around the start during the first repair)
and repair agreement become visible only if a second decision (D2*) is
admitted; in this live trace, the aware arm issued only D1 before cutoff, so
those first-repair diagnostics were not shown to it. (c) The four policies take different paths from the same
airfoil. A repair that passed at the longer deadline was too late at
the shorter one. (d) An independent check, hidden from the policies,
decides whether a design can be handed off. The rib cell illustrates
why a forward prediction is not a verdict. (e) The longer-deadline
results are live for GPT-6.1-Sol and reconstructed from recorded decisions
for the other five configurations. The comparison without the deadline
uses recorded decisions for all six. Keeping the same 18 passing starts
in replay ties the live agents at 19 handoffs each. The controller and
time-matched multi-start search are shown for reference. Supplementary
Section~S6.1 gives the worked airfoil and panel details.}
\label{fig:workflow}
\end{figure}

For one airfoil, the numerical controller and learned selector
submitted the starting design without asking a language model what
to do next. That airfoil passed at both deadlines. The agent shown
diagnostics repaired the airfoil and also passed, but only at the
longer deadline. The repair was not needed for delivery
(Figure~\ref{fig:workflow} and Supplementary Section~S6.1). For engineers
building or using solver-assisted design tools, this separates two roles:
the diagnostic record can inform the next action, whereas independent
verification determines whether a design is ready to hand off.

\section{Related work}

\subsection{Representing engineering knowledge for a decision}

Evidence that guides a repair need not be visible to the policy that
chooses it. Budgeted periodic-cell search studies the first role
\citep{priorcellsearch}. Agent workflows can change the reasoning procedure,
tools or operator policy together
\citep{yao2023,schick2023,yao2024,fan2026,zhao2026,huang2026,zhong2025llmoa,berger2026},
and studies of human--agent teams vary what the designer and agent can
use together \citep{vyas2026}.

Knowledge-based engineering and ontologies make relationships among
designs, models and targets explicit \citep{larocca2012,gruber1993}.
With the feasible brief already fixed, the decision record makes the
direction and size of a response error visible for a particular geometry.
This differs from assessing a model's engineering knowledge
\citep{liang2026aecbench} or using a check to revise the brief \citep{park2026}.

Executable tests and physical grounding provide precedents for judging
what a proposal does \citep{jimenez2024,guo2026scene}.
AgenticTO separates a proposed specification from deterministic admissibility
checks and fine-grid acceptance \citep{prioroptworkflow}. AirfoilAgent coordinates
aerodynamic knowledge, sensitivities, fluid dynamics and optimization for
supercritical airfoils \citep{fan2026}. AutoMS decomposes cross-physics
requirements and combines evolutionary search with simulations and local
gradients \citep{zhao2026}. These workflows place decisions at different
stages and are not runtime comparators for choosing the next action
after a millisecond solve. The parallels and differences are summarized
alongside the worked record in Supplementary Section~S7.2.

\subsection{Numerical and learned inverse-design workflows}

The shared repairs use bounded trust-region least squares where a local model is
useful \citep{more1983} and derivative-free coordinate search when
it is unreliable \citep{kolda2003,conn2009}. The learned selector uses
ridge regression \citep{hoerl1970} to choose among those actions.
Held-out briefs separate evaluation from model selection \citep{varma2006}.

Surrogates can guide successive decisions
\citep{jones1998,peherstorfer2018,forrester2009}, and neural models can
predict optimized geometries \citep{sosnovik2019,kollmann2020,woldseth2022}.
Our \emph{deployment references} are three workflows that choose a starting
design and then use numerical repair without live model calls. Inverse
initialization predicts geometry from the target. Forward-surrogate
initialization predicts the responses of catalog geometries and ranks them
against the target once. Both fits are \emph{frozen}: neither is updated at
deployment. The independent check is the same for all three workflows.

\subsection{Physical models and the scope of their predictions}

Airfoil design involves choices about shape parameterization, geometry
constraints and endpoint behavior \citep{hicks1978,xie2023,kulfan2008}.
Gradients and learned predictions can guide the choice of shape
\citep{jameson1988,martins2022,li2022}. In this benchmark the parameterization,
incidence and lift target are fixed. The study pairs a Hess--Smith
potential-flow surface-panel prediction \citep{hess1967} with an
independent inviscid discretization (Supplementary Section~S1.1).
The check addresses sectional lift, not viscous effects that require
a boundary-layer model \citep{drela1989} or validation against
physical observations \citep{oberkampf2002}.

Periodic rib-cell design draws on homogenization and inverse
homogenization for effective stiffness
\citep{bendsoe1988,sigmund1994,diaz2003,andreassen2014}. Level-set
methods can evolve the boundaries \citep{wang2003,allaire2004}. The benchmark
fixes the topology and varies only the strip widths. For this task, a raster prediction is paired with an independent mesh fitted to the exact strip
boundaries. The check tests whether the predicted stiffness meets
the coupled targets when the geometry is represented more faithfully.

Four-bar linkage synthesis can determine dimensions algebraically,
predict them from a target path, or refine a design retrieved from a
catalog \citep{freudenstein1954,ye2023,nobari2024}. With the crank
positions fixed, the policy acts on an evaluated geometry.
The circle-intersection prediction is checked against an independent
vector-loop solution and analytic checks at the full-cycle extrema.
The check requires both indexed path accuracy and full-cycle
operability on one branch.

\subsection{Evaluating a policy under a resource constraint}

A time-matched comparison on a shared set of test briefs \citep{dolan2002}
asks which policy verifies more designs. Independent held-out briefs test
generalization, while repeats show how much a policy varies on a fixed
brief \citep{whiteson2011,agarwal2021}. A paired analysis separates an
observed difference \citep{mcnemar1947,newcombe1998} from a gain large
enough to justify replacement \citep{lakens2017}. Joint Bernoulli bounds
with union allocation protect the prespecified comparisons \citep{hoeffding1963}.

\section{Engineering tasks and available decisions}
\label{sec:tasks}

\subsection{Geometry and response targets}

The same decision comes up in all three tasks. Once a starting
design has been evaluated, the policy can keep it, repair it or try
the alternate. The target response, error tolerance and design bounds
stay fixed. What counts as a match differs by task, from a single
lift coefficient to a path the mechanism must trace without locking.

\paragraph{Airfoil.}
The aim is to match a single lift coefficient. The brief specifies
sectional lift \(C_L^*\) at \(3^\circ\) incidence and unit chord
(\(1\,\mathrm{m}\)), with an absolute lift-coefficient tolerance of 0.020.
The section must have positive interior thickness and a maximum
thickness-to-chord ratio of 0.09 to 0.16.

Lift is predicted by two-dimensional incompressible potential flow with
a Kutta condition. The airfoil uses a class--shape transformation (CST)
\citep{kulfan2008}. At normalized chord coordinate \(x\), the upper and
lower ordinates are
\begin{equation}
 y_\pm(x)=\sqrt{x}(1-x)\sum_{i=0}^{3}(m_i\pm t_i)
                 \binom{3}{i}x^i(1-x)^{3-i}.
\end{equation}
The coefficients \(m_i\) control camber and \(t_i\) control half-thickness.

\paragraph{Periodic rib cell.}
The policy adjusts four strip widths to match three coupled stiffnesses.
Periodic numerical homogenization \citep{andreassen2014} gives the
effective moduli \(E_x/E\), \(E_y/E\) and \(G_{xy}/E\). Each must be within
0.010 of its target. The cell is the union of centered periodic strips
along \(0^\circ\), \(90^\circ\), \(45^\circ\) and \(-45^\circ\) in a unit
square. The solid is isotropic linear elastic in plane stress, with
Young's modulus \(E=1\) and Poisson's ratio 0.30.

\paragraph{Four-bar linkage.}
The mechanism must follow the specified path and operate throughout the
cycle. The brief gives a coupler point at 12 equally spaced crank angles.
The largest straight-line error at those angles may not exceed 0.015
times the distance between the ground pivots. On the specified assembly
branch, the linkage must close throughout the revolution and keep its
transmission angle between \(25^\circ\) and \(155^\circ\), including
between the specified positions.

\begin{figure}[!htbp]
\centering
\includegraphics[width=\linewidth]{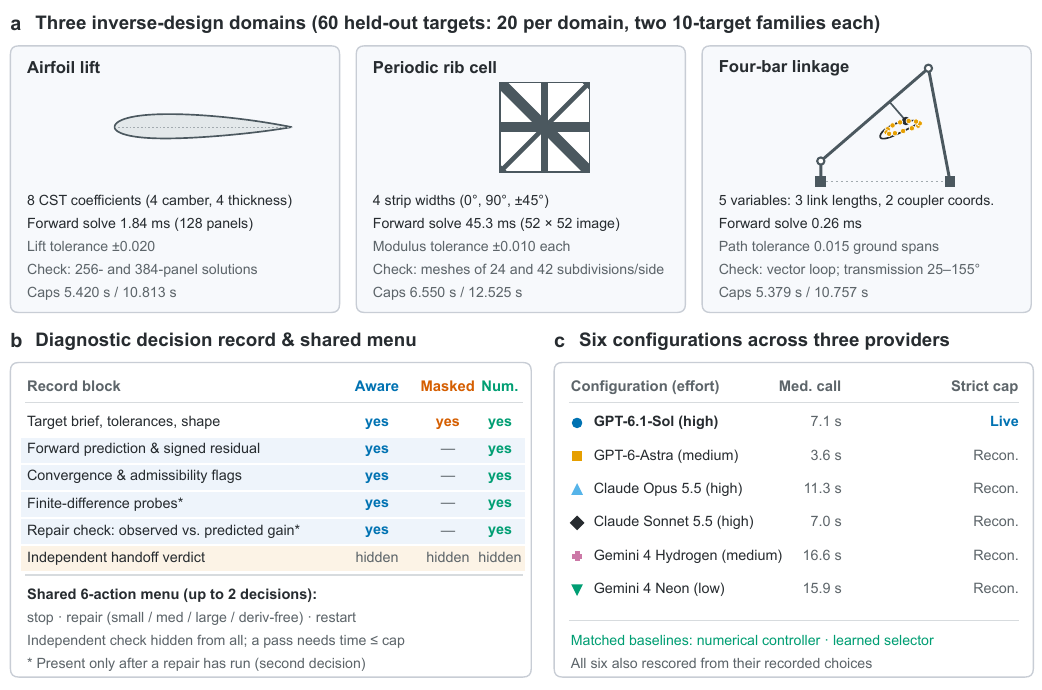}
\caption{The tasks and tools stay fixed while the evidence shown to
the agents changes. (a) The three tasks contribute 60 targets. The
airfoil uses eight class--shape transformation (CST) coefficients.
Forward-solve times helped set the two deadlines. (b) Both agents see the
brief and geometry history and choose from the same menu. From the first
decision, only the agent shown diagnostics sees the forward prediction,
the signed error, and whether the solver converged and the design met
the geometry and operability rules. At the second decision after a
repair, this agent can also see small perturbation tests and a comparison
of observed with predicted gain. The numerical controller uses the
same diagnostic fields. All policies share the repairs, and none sees
the independent verdict. (c) GPT-6.1-Sol searched live under the longer
deadline. Its first submission was scored at the shorter one. For the
other five configurations, both deadlines were applied to recorded
decisions. All six are also rescored from their recorded choices. Task
settings and units are given in Supplementary Section~S1.1.}
\label{fig:benchmark-record}
\end{figure}

Figure~\ref{fig:benchmark-record} shows how these three tasks fit the
matched comparison. The design bounds and coordinate conventions are
given in Supplementary Sections~S1.1 and~S7.1.

\subsection{Forward evaluation and available actions}
\label{sec:forward-actions}

The four matched policies receive the same evaluated start, brief, design
bounds, geometry history and deadline for the decision. When shown
diagnostics, they also see predictions, signed errors, convergence and
operability flags, and any probes or trial agreement from prior repair.
The full set of inputs is specified in Supplementary Section~S7.
For component \(j\) of the target response \(\mathbf{y}^{*}\), with tolerance \(\tau_j\), the reported residual is
\begin{equation}
 r_j=(y_j-y_j^*)/\tau_j.
\end{equation}
The scalar diagnostic for comparing candidates is the largest absolute scaled error for
airfoils and cells, or the largest scaled two-coordinate Euclidean error at any indexed
angle for linkages. A value of one corresponds to the forward tolerance boundary.

All four policies share the same \emph{menu} of actions:
local repair at normalized radius 0.10, 0.22 or 0.40, derivative-free
coordinate search, restart from the supplied alternate, or stop. The same
numerical procedures perform each action in all arms (policy variants).
Optional citations
of visible observations are descriptive.

\subsection{Diagnostic decision record and authority}

Table~\ref{tab:decision-record} distinguishes what each observation tells
the policy from what it authorizes. The masked agent does not see these
diagnostics, but its repairs still use them. An in-bounds design can miss
the target and a forward prediction within tolerance is not verification.
Neither agent sees the independent verdict, the reference geometry
that establishes target feasibility (the witness), the hidden
family label, the other policies' histories or the evaluator's private
time estimates. Replies specify an action and a nomination and may cite
a visible observation. The citation carries no authority over verification.
The full schema and a worked airfoil request appear in Supplementary Section~S7.2.

\begin{table}[!htbp]
\centering
\footnotesize
\setlength{\tabcolsep}{3pt}
\caption{Knowledge model of the decision record and the independent verdict}
\label{tab:decision-record}
\begin{tabular}{@{}L{.13\linewidth}L{.25\linewidth}L{.20\linewidth}L{.08\linewidth}L{.08\linewidth}L{.17\linewidth}@{}}
\toprule
Field & Engineering meaning & Type, units and source & Aware sees & Masked sees & Numerical use \\
\midrule
Brief and history & Target, tolerances, design bounds, evaluated geometries and their origin & Response and coordinate vectors in task-specific units, provenance from brief, starts and action outputs & Yes & Yes & Shared input \\
Forward response & Predicted lift, moduli or indexed positions & Task solver vector in lift-coefficient units, normalized moduli or ground spans & From decision 1 & No & Policy or repair \\
Signed residual & Direction and scale of a miss & Task solver errors divided by tolerance & From decision 1 & No & Scoring or repair \\
Convergence & Usable forward response & Task solver Boolean & From decision 1 & No & Gates response use \\
Admissibility & Geometry or operability meets rules & Geometry or operability Boolean & From decision 1 & No & Informs eligibility \\
Probes & Local change in response, including no change & Repair coordinate, normalized step and scaled derivative vector & Decision 2 if available & No & Local repair \\
Agreement & Observed against predicted improvement & Repair ratio, condition estimate and update Boolean & Decision 2 if available & No & Local repair \\
Nomination & Design committed for checking, or none & Candidate choice, action and optional agent observation reference & Own & Own & Commits design \\
Independent verdict & Admissible design meets the brief in time & Fine response, refinement allowance where applicable, admissibility and time from verifier and evaluator & Hidden & Hidden & Evaluator only \\
\bottomrule
\end{tabular}
\par\smallskip
\begin{minipage}{0.97\linewidth}\footnotesize
Aware means the agent is shown forward diagnostics. Masked means those
diagnostics are withheld.
\end{minipage}
\end{table}

\subsection{Shared numerical repair and nomination}

A \emph{nomination} is the design a policy submits for independent
verification. Before it acts, the policy can name an eligible evaluated
design, designate its action output awaiting evaluation, or choose no
design. The evaluator accepts a nomination only if the forward solution
converges and the design meets the geometry and operability rules. A new eligible nomination replaces
the previous one, even if search continues from a different geometry.
Without a new eligible nomination, the previous one stands unless
explicitly withdrawn. An invalid reply does not change the nomination
but still consumes time. The action-specific rules and reply checks are described in Supplementary Section~S7.2.

\subsection{Physical implementation of the forward and independent models}

The forward models guide search. The independent models check the same
designs without relying on the forward solver's convergence or response.
For lift, the check uses a vortex-sheet method on finer panel layouts and
tests thickness independently. For stiffness, both models use periodic
linear plane stress, but the check meshes the solid boundaries instead of
assigning material on a raster. For four-bars, the check solves the
linkage geometry in the fixed ground frame and tests operability across
the full cycle, not just at the indexed positions. The solver and geometry details are in Supplementary Section~S1.1.

\section{Evaluation design}
\label{sec:scoring-map}

The primary test uses GPT-6.1-Sol live. It asks whether showing the
agent diagnostics changes what it can deliver by the longer deadline.
Delivery means that its final submission passes independent verification
in time. The same rule applies to the masked agent and the numerical
and learned comparators.

Five other configurations---GPT-6-Astra, Claude Opus 5.5,
Claude Sonnet 5.5, Gemini 4 Hydrogen and Gemini 4 Neon---test the
comparison with masking on recorded choices. Applying the original
deadline rules to those choices yields reconstructed scores. We call
both the live and reconstructed results \emph{strict-cap} scores because
both enforce the original end-to-end wall-clock time limits (caps),
including the independent check. Table~\ref{tab:evaluation-matrix} sets
these scores apart from replays that change the time charged or which
design is credited.

\begin{table}[!htbp]
\centering
\footnotesize
\setlength{\tabcolsep}{3pt}
\caption{Evaluation matrix across live policies, six-configuration comparisons, reference workflows and offline analyses}
\label{tab:evaluation-matrix}
\begin{tabular}{@{}L{.19\linewidth}L{.20\linewidth}L{.18\linewidth}L{.18\linewidth}L{.15\linewidth}@{}}
\toprule
Arm or analysis & Decision information & Allowed actions & Deadline & Endpoint \\
\midrule
\multicolumn{5}{@{}l}{\emph{Prespecified matched comparison (GPT-6.1-Sol agents), 60 targets and 240 episodes}}\\
Aware agent & Brief, history, diagnostics & Repair, restart or stop & Live higher-cap admission & Verified final nomination \\
Masked agent & Brief and history & Same actions & Same admission & Same score \\
Numerical controller & Shared inputs and solver evidence for fixed rules & Same actions & Same admission & Same score \\
Learned selector & Shared inputs and features for fitted scores & Same actions & Same admission & Same score \\
\addlinespace
\multicolumn{5}{@{}l}{\emph{Descriptive live repeats and deployment references}}\\
Anchor repeats & Six fixed briefs & 96 additional episodes & Original caps & Within-brief variation \\
Three no-call references & Three initializers, 180 episodes & Shared controller & Both caps scored & Verified final nomination \\
\addlinespace
\multicolumn{5}{@{}l}{\emph{Six-configuration comparisons (OpenAI, Anthropic, Google) and offline sensitivities}}\\
Reconstructed strict cap & Both views, five configurations (GPT-6-Astra, Claude Opus/Sonnet 5.5, Gemini 4 Hydrogen/Neon) & Recorded choices & Original live gate simulated & Same score \\
Cutoff suspended & Both views, all six configurations & Up to two recorded decisions & No time cutoff & Verified nomination \\
Charge or cap replay & All six configurations (three providers) & Fixed choices & Vary charge or cap & Verified final nomination \\
Start-retention replay & Six configurations, live GPT-6.1-Sol traces separately & Passing starts kept, recorded choices scored on other targets & Charge the start check when capped & Retained or later verified design \\
Abstention fallback & Latest design: all six. Best forward score: four. Neither Gemini configuration abstained & Evaluated design replaces abstention & Strict or suspended & Verified final nomination \\
Feasibility and recovery & 60 witnesses, 29 controller misses & Check witnesses or try alternatives & Original recovery caps & Feasibility and recovery \\
Multi-start search & Brief and forward response & Numerical repair with restarts & Original higher caps & Verified handoff \\
Cell resolution and runtime & 20 cells or all six configurations & Finer raster or fixed two-reply work & No new handoff test & Solver agreement or time share \\
\bottomrule
\end{tabular}
\par\smallskip
\begin{minipage}{0.96\linewidth}
The six evaluated model configurations are GPT-6.1-Sol (live matched comparison) alongside GPT-6-Astra, Claude Opus 5.5, Claude Sonnet 5.5, Gemini 4 Hydrogen and Gemini 4 Neon (reconstructed strict-cap and cutoff-suspended comparisons; 60 targets per view, 120 episodes per configuration).
The live search admits work under the higher cap and is scored at both
deadlines. The higher-cap contrasts were prespecified. Lower-cap counts
are descriptive. Rolling handoff also counts an earlier verified design
if the final nomination does not pass in time. All handoff scores use an
independent check. Section~\ref{sec:forward-actions} defines the repairs and other shared actions.
\end{minipage}
\end{table}

\subsection{Matched action policies and deployment workflows}

All four policies receive the same evaluated starting design for each
held-out brief. The numerical controller uses a fixed rule, and the
learned selector uses scores fitted on development data. The two live
agents use GPT-6.1-Sol at high reasoning effort with a 60-second reply
timeout. The model, action menu and numerical repair tools are held fixed
between the agents. Only the diagnostic-aware agent receives the diagnostic
record in its tested prompt form (Table~\ref{tab:decision-record}). This
changes the diagnostic content and the prompt form together.

\subsubsection{Numerical controller and shared repair}

Local repair first estimates how a small change in shape affects the
predicted error. These sensitivities form the Jacobian \(J\) of the scaled
residual \(\mathbf{r}\) in normalized coordinates \(\mathbf{z}\). The repair
chooses a step \(\mathbf{s}\) that reduces the predicted error without moving
beyond the selected radius \(\rho\) or leaving the design bounds.
\begin{equation}
 \underset{\mathbf{s}}{\operatorname{minimize}}\quad
   \|\mathbf{r}+J\mathbf{s}\|_2^2+0.05\|\mathbf{s}\|_2^2
 \quad \text{subject to} \quad
   0\leq\mathbf{z}+\mathbf{s}\leq1,\qquad \|\mathbf{s}\|_\infty\leq\rho .
\end{equation}
The repair probes each normalized coordinate by 0.04, reversing the
step at the upper bound if necessary. It advances to an eligible trial
if the ratio of observed to predicted decrease in squared error is at
least 0.10, then updates the sensitivities by a rank-one secant correction.
Coordinate search tries a step of 0.10 per coordinate toward the
midpoint and selects the eligible trial with the lowest maximum scaled
error. All probes and trials count against the deadline.

The controller submits the best eligible design once its scaled error
is 0.60 or less. Otherwise it selects a repair or restart using the
available geometry, the reliability of the sensitivities and the
agreement between predicted and observed improvement. It nominates the
output of any non-stop action. Supplementary Section~S7.5 gives the
rules in the order they are applied.

\subsubsection{Small-sample linear action scoring}

The learned selector uses a separate ridge-regression feature block for
each action. Its features encode the best available forward error,
whether that error or an alternate evaluation is available, the decision
stage and the task. The training response is verified delivery at the
corresponding deadline, measured for 20 decisions on seven development
targets. Leave-one-target-out prediction error selected the penalty 0.1.
The selector takes the highest-scoring action, defers to the numerical
controller if no evaluated design is eligible, and submits the best
eligible design when it stops. Supplementary Section~S7.3 gives the
feature scaling and tie rules. This comparison does not cover nonlinear
or contextual-bandit selectors trained with more data.

\subsubsection{Initial designs and deployment references}

The matched policies share two starting geometries derived from eight
converged development labels per task. The catalog start has the smallest
maximum scaled response error among those labels. The inverse start comes
from a ridge fit from target responses to design coordinates, constrained
to yield a legal geometry. The fitting and geometry fallback are described
in Supplementary Section~S7.3.

The three deployment references change initialization and then use the same
numerical controller and verifier. Cold-start search draws legal geometries
without using the target and screens linkages for operability. The frozen
inverse workflow starts from its predicted geometry. The frozen forward
surrogate ranks catalog geometries once, before the solver evaluates the
selected design. Its fit uses 48 converged labels per task, including the
shared labels. Setup costs are reported in Supplementary Section~S5.

\subsection{Held-out targets and starts}
\label{sec:targets}

Each task supplied 20 targets, evenly divided between two families
outside the development sampling ranges. The families contrast forward
and aft camber, axial and diagonal rib widths, and short and long cranks.
Held-out airfoils used opposite signs of \(m_0-m_3\), with magnitude at
least 0.06. Rib cells used the same cutoff and opposing signs for the
difference between total axial and diagonal widths. Development targets
used magnitudes at most 0.03 for both contrasts. Held-out crank lengths
were 0.10--0.13 or 0.21--0.24 ground spans, compared with 0.14--0.20 in
development. The rules, policies, caps and statistical analysis were fixed before
the held-out draws. For each brief, a geometry drawn uniformly from the
parameter box had to pass the family, geometry and independent-solver
screens. The fine independent response defined the target. This
\emph{witness} had to pass the same acceptance rule as a submitted design,
so each retained target was feasible under that rule. Neither the witness
nor its family was visible to the policies, which could search the
full legal design domain. The first accepted brief in each family was
also an \emph{anchor}, a fixed brief and start used for repeat
observations. Outcomes by family are reported in Supplementary Section~S3.

\subsection{Ordering, isolation and scope of the control}

Within each family, a random assignment put the catalog geometry first
for half the targets and the inverse-fit geometry first for the other half.
All four matched policies received the same order for a given brief,
regardless of which geometry was closer to the target. Each policy pays
for the first evaluation and, if it restarts, for evaluating the second
geometry for the first time.

The agents ran in an order varied independently of the starting-design
order. They used the same response validation, and the numerical tools
executed actions outside the model. The masked agent could see trial
coordinates and apply static engineering rules, but it received no solver
verdict. For requests that were sent, changing private solver outcomes or
costs left the masked input unchanged when the decision number and visible
geometry history were the same (Supplementary Section~S1.2).

\subsection{Cost calibration and separate handoff scores}

The cap counts wall-clock time from preparation through the
independent check. At the longer deadline, the policy can start an
operation only if its estimated cost leaves time for verification.
Actual elapsed time determines whether the design passes in time.

The shorter deadline scores the first submission. If the policy stops
after its first decision, the same design, if any, is judged at both
deadlines. If it continues, a pass on the first submission does not
count at the longer deadline unless the final submission passes
(Supplementary Section~S6.2).

The caps were 1.5 times the reference times for preparing two starts,
checking one design, and making one or two decisions after evaluating
the first start (Table~\ref{tab:cost-caps}). The allowance of 3.579\,s
per decision came from one development reply. The median first reply
with diagnostics was longer in every held-out task. Admission and
scoring rules are given in Supplementary Section~S1.2.

\subsection{Independent acceptance and charged time}

The independent check first tests geometry and solver convergence.
It passes an airfoil or rib cell only if every response is within
tolerance after allowing for the change between two discretizations.
It fails a design if a response stays outside tolerance even after
giving the design the benefit of that allowance. The remaining cases
are unresolved and do not count as verified handoffs.

For response \(j\), the error \(e_j\) is the absolute difference between
the fine prediction and the target. The refinement allowance \(d_j\)
is the absolute difference between the medium and fine predictions.
The decision compares these quantities with the tolerance \(\tau_j\).
\begin{equation*}
\begin{aligned}
\text{Accept}     &\quad \text{if } e_j + d_j \le \tau_j \text{ for all } j,\\
\text{Reject}     &\quad \text{if } e_j - d_j > \tau_j \text{ for any } j,\\
\text{Unresolved} &\quad \text{otherwise}.
\end{aligned}
\end{equation*}

The independent airfoil and rib-cell solvers use finer discretizations
and separate implementations from the Hess--Smith panel method
\citep{hess1967} and the periodic raster used during search. For four-bars,
the checker tests the indexed path with a vector-loop solution. If the
loop residual exceeds tolerance, the result is unresolved. Failure to
close or to maintain the allowed transmission angle anywhere in the
cycle fails the operability rule. Checks on known responses,
operability and acceptance boundaries exercise these rules under the
specified models. Supplementary Section~S1.1 gives the resolutions,
numerical tolerances and validation cases.

\begin{table}[!htbp]
\centering
\small
\setlength{\tabcolsep}{4pt}
\caption{Task-specific end-to-end time caps}
\label{tab:cost-caps}
\begin{tabular}{lrr}
\toprule
Task & Lower cap (s) & Higher cap (s) \\
\midrule
Airfoil & 5.420 & 10.813 \\
Rib cell & 6.550 & 12.525 \\
Four-bar & 5.379 & 10.757 \\
\bottomrule
\end{tabular}
\par\smallskip
\begin{minipage}{0.97\linewidth}\footnotesize Each reference workload includes one independent verification. The lower and higher workloads include one and two reference decision steps, respectively, each budgeted at the same single development reply of 3.579\,s plus numerical work.\end{minipage}
\end{table}

Each policy is charged for preparing designs, choosing and carrying out
actions, and checking the submission, including shared work it would need
in deployment. Charges include communication and failed requests. Setup
costs and per-target charges are reported separately in Supplementary
Section~S5 and Table~S10.

\subsection{Paired outcomes, uncertainty and recovery}

The pairing asks where diagnostics change the outcome. A win means
that only the agent shown diagnostics delivers a verified design. A
loss means that only its comparator does. We report wins minus losses
per 100 targets, weighting the three tasks equally. Targets are the
independent units. Rates among checked designs use only those designs
as the denominator.

At the longer deadline, the prespecified 95\% intervals cover the
three gains together. A gain of zero means a tie, whereas replacing
an incumbent requires 10 more verified designs per 100 targets. An
interval can allow a tie and still rule out a gain that large.

The secondary tests compare wins with losses, not with the replacement
threshold. The calculations and planning sensitivity for the tests in
Table~\ref{tab:paired-comparison} are given in Supplementary Section~S2.
Shorter-cap, subgroup, repeat and deployment comparisons are descriptive.

A separate recovery analysis asks whether a controller miss could be
recovered from the same start within the same deadline. A target counts
once if another policy or a prespecified alternative action delivers a
verified design. This shows what was reachable, not what a live agent
would deliver (Supplementary Section~S7.3). Separately, a passing design
established feasibility for every target regardless of its start
(Section~\ref{sec:targets} and Supplementary Section~S1.1).

\subsection{Decision audit and repeated briefs}

On discordant briefs the audit identifies the first joint decision with
different actions or repair sizes, or records its absence. It compares
that decision with the last shared forward state, which remains masked
to the masked agent. Observation references are descriptive and do not
affect acceptance (Supplementary Section~S3).

Each matched policy was evaluated five times on the first accepted brief
in each family, including the original evaluation. The brief, order of
the starting designs and deadlines stayed fixed. Comparing the choices
and submitted geometries as well as the pass or miss at each deadline
distinguishes changes in the design from changes in whether it was
delivered in time. The deployment workflows were evaluated once per
target and were not part of the repeats (Supplementary Section~S4).

\subsection{Six configurations and a check on reconstructed scoring}

Two configurations from each of the three providers were tested
with diagnostics shown and with diagnostics masked: OpenAI GPT-6.1-Sol
and GPT-6-Astra, Anthropic Claude Opus 5.5 and Claude Sonnet 5.5, and
Google Gemini 4 Hydrogen and Gemini 4 Neon. Every pair used
the same tasks, starts, actions and deadlines. The diagnostic content
and prompt form changed together within a pair. Across configurations,
the comparison does not isolate provider, model, effort or reply time
(Figure~\ref{fig:benchmark-record}c, Table~\ref{tab:six-configurations}
and Supplementary Section~S7.2). Joint interval coverage applies to the
contrasts within each configuration and scoring rule, not across them
(Supplementary Section~S2).

We checked the scoring on a case where the live outcomes were known.
Applying the deadline rules to unchanged GPT-6.1-Sol decisions
reproduced all 336 live outcomes across the two deadlines, including
repeats. Fresh decisions substituted where the live search was
interrupted sometimes changed the outcome. The check therefore
validates the rescoring of the same choices, not how an agent would
respond to a live deadline (Supplementary Section~S9.2).

\section{Results}

\subsection{Diagnostics raised observed yield, but no agent reached time-matched search}

The live agent delivered more verified designs when shown
diagnostics, but not enough to replace either incumbent. At the
longer deadline it delivered 18 of 60 with diagnostics and 5 without,
a gain of \(+21.7\) percentage points (simultaneous 95\% interval
\([-6.8,+45.6]\)). This contrast changes the evidence and the form
in which it is presented, so it does not isolate the effect of
the evidence alone.

The live intervals allow ties with the incumbents but rule out
the prespecified \(+10\)-point replacement gain. The upper bounds
were \(+4.5\) points against the numerical controller and \(+6.6\)
against the learned selector. Secondary tests favored both incumbents
(Table~\ref{tab:paired-comparison} and Supplementary Figure~S1).

\begin{figure}[!htbp]
\centering
\includegraphics[width=\linewidth]{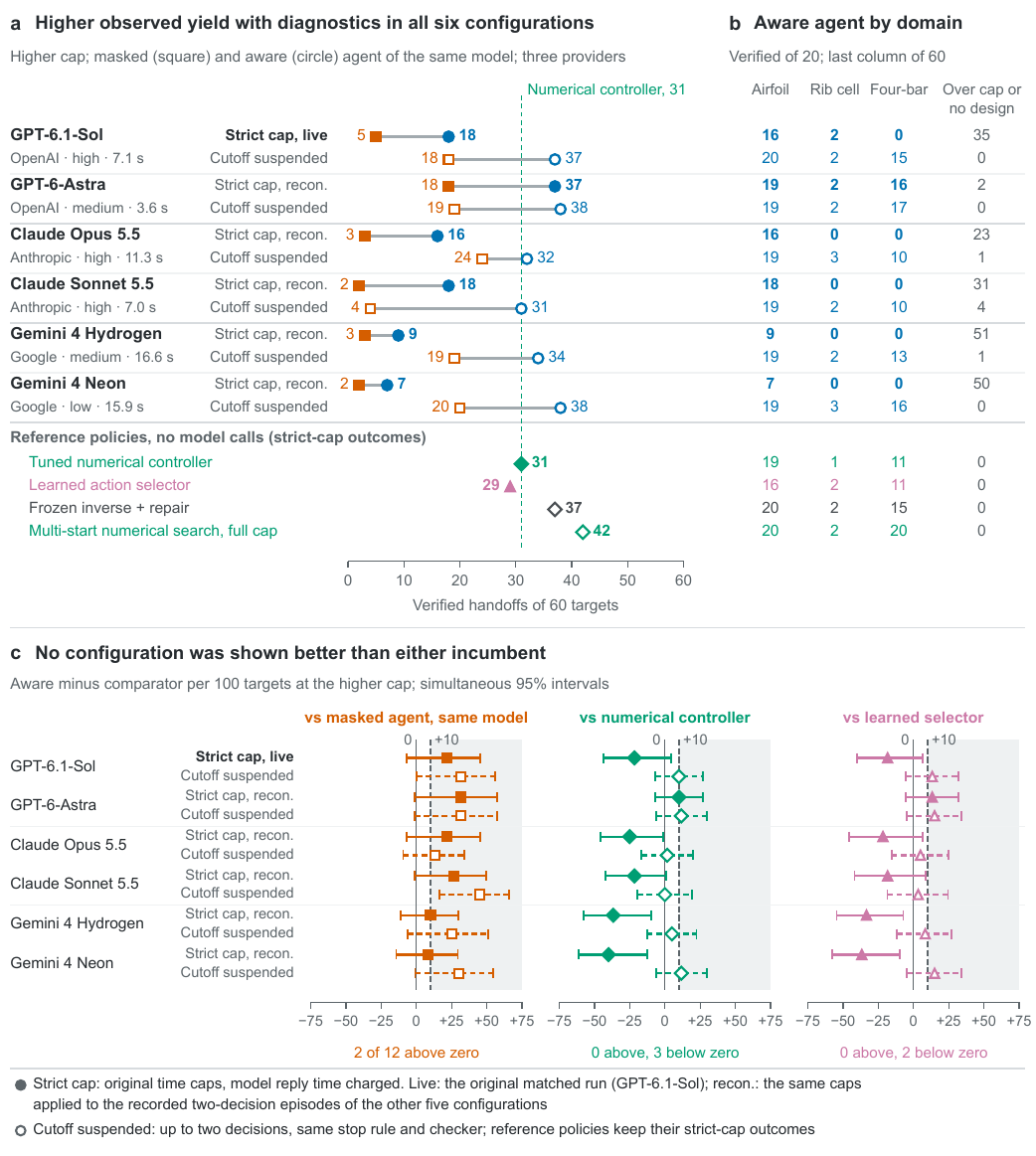}
\caption{Verified handoffs and paired contrasts for six configurations
from OpenAI, Anthropic, and Google. Strict higher-cap scores are live
for GPT-6.1-Sol and reconstructed for the other five. Cutoff-suspended
scores keep the independent check and up to two recorded decisions but
drop the deadline, so they are not time-matched to the references. (a) Verified designs out of 60 for each agent and
reference. (b) Aware handoffs out of 20 by task, and late or missing
designs out of 60. (c) Paired differences in percentage points with
simultaneous 95\% intervals within configuration and regime. Of 12
rows per comparator, two intervals lie above zero against masking,
both with the cutoff suspended. None lies above zero against either
incumbent. Three are below zero against numerical control and two
against learned selection. The numerical controller and learned selector verified 31 and 29 of 60.
The time-matched multi-start reference verified 42. The full paired
comparison is given in Supplementary Section~S3.}
\label{fig:models}
\end{figure}

All five reconstructions also favored showing diagnostics in
observed yield, spanning 7 to 37 verified designs with diagnostics
versus 2 to 18 masked, though none of their simultaneous strict-cap
intervals against masking excluded zero (Figure~\ref{fig:models}).
Fast GPT-6-Astra led the reconstructions with 37 versus 18, matching
the frozen inverse workflow and exceeding the two-decision controller's
31 and the learned selector's 29 (with intervals including zero).
Slower configurations delivered fewer verified designs under their
measured reply times: Claude Sonnet 5.5 verified 18 versus 2,
Claude Opus 5.5 verified 16 versus 3, Gemini 4 Hydrogen verified 9
versus 3, and Gemini 4 Neon verified 7 versus 2, with Claude Opus 5.5,
Gemini 4 Hydrogen and Gemini 4 Neon each below the numerical controller
with simultaneous 95\% intervals excluding zero (Table~\ref{tab:six-configurations}).
Time-matched multi-start numerical search verified 42 designs, more
than any agent.

\begin{table}[!htbp]
\centering
\small
\setlength{\tabcolsep}{4pt}
\caption{Prespecified live matched comparison with GPT-6.1-Sol agents}
\label{tab:paired-comparison}
\begin{tabular}{llrrrrrrrr}
\toprule
Cap & Comparator & Aware & Comp. & Win & Loss & Both & Neither & Gain & \shortstack[r]{95\% simultaneous\\interval} \\
\midrule
Lower & Numerical controller & 2/60 & 31/60 & 0 & 29 & 2 & 29 & \(-48.3\) & -- \\
Lower & Learned selector & 2/60 & 28/60 & 0 & 26 & 2 & 32 & \(-43.3\) & -- \\
Lower & Diagnostic-masked agent & 2/60 & 9/60 & 2 & 9 & 0 & 49 & \(-11.7\) & -- \\
Higher & Numerical controller & 18/60 & 31/60 & 1 & 14 & 17 & 28 & \(-21.7\) & \([-43.8, +4.5]\) \\
Higher & Learned selector & 18/60 & 29/60 & 1 & 12 & 17 & 30 & \(-18.3\) & \([-40.0, +6.6]\) \\
Higher & Diagnostic-masked agent & 18/60 & 5/60 & 15 & 2 & 3 & 40 & \(+21.7\) & \([-6.8, +45.6]\) \\
\bottomrule
\end{tabular}
\par\smallskip
{\footnotesize The learned selector was fitted on a small
development sample.\par}
\medskip
\begin{tabular}{@{}lrrr@{}}
\toprule
Higher-cap secondary analysis & Paired 95\% score interval & Exact \(p\) & Holm \(p\) \\
\midrule
Numerical controller & $[-32.67,-9.53]$ & 0.000977 & 0.00293 \\
Learned selector & $[-28.97,-6.86]$ & 0.003418 & 0.0047 \\
Masked agent & $[+8.59,+34.44]$ & 0.00235 & 0.0047 \\
\bottomrule
\end{tabular}
\par\smallskip
\begin{minipage}{0.97\linewidth}\footnotesize
A win is a target for which only the agent shown diagnostics delivered a
verified design. A loss is a target for which only the policy in the
comparison row did. The gain is wins minus losses per 100 targets, with
the three tasks weighted equally. The prespecified Bernoulli Kullback--Leibler (KL)
intervals \citep{hoeffding1963} cover all three higher-cap contrasts jointly. The lower cap is
descriptive.
Paired Newcombe--Wilson score intervals \citep{newcombe1998} have nominal 95\% coverage.
Exact two-sided McNemar \(p\)-values address zero difference and are
Holm-adjusted across the three higher-cap contrasts \citep{mcnemar1947,holm1979}. Neither secondary
analysis changes the prespecified \(+10\) practical gain.
\end{minipage}
\end{table}

\begin{table}[!htbp]
\centering
\footnotesize
\setlength{\tabcolsep}{4pt}
\caption{Verified handoffs and paired effects for the six configurations at the higher cap}
\label{tab:six-configurations}
\begin{tabular}{@{}llrrrrr@{}}
\toprule
Configuration & Scoring & Reply (s) & A/M & Aware by task & Vs. masked (pp) & Vs. numerical (pp) \\
\midrule
GPT-6.1-Sol & Live & 7.11 & 18/5 & 16/2/0 & \(+21.7\ [-6.8,+45.6]\) & \(-21.7\ [-43.8,+4.5]\) \\
 & Recon. &  & 16/3 & 14/1/1 & \(+21.7\ [-6.8,+45.6]\) & \(-25.0\ [-47.5,+2.3]\) \\
 & Suspended &  & 37/18 & 20/2/15 & \(+31.7\ [+0.4,+56.2]\) & \(+10.0\ [-6.9,+27.3]\) \\
GPT-6-Astra & Recon. & 3.63 & 37/18 & 19/2/16 & \(+31.7\ [-1.2,+57.6]\) & \(+10.0\ [-6.9,+27.3]\) \\
 & Suspended &  & 38/19 & 19/2/17 & \(+31.7\ [-1.2,+57.6]\) & \(+11.7\ [-6.2,+29.5]\) \\
Claude Opus 5.5 & Recon. & 11.29 & 16/3 & 16/0/0 & \(+21.7\ [-6.8,+45.6]\) & \(-25.0\ [-45.7,-1.3]\) \\
 & Suspended &  & 32/24 & 19/3/10 & \(+13.3\ [-9.4,+33.9]\) & \(+1.7\ [-16.5,+19.6]\) \\
Claude Sonnet 5.5 & Recon. & 7.00 & 18/2 & 18/0/0 & \(+26.7\ [-1.2,+49.3]\) & \(-21.7\ [-41.9,+0.8]\) \\
 & Suspended &  & 31/4 & 19/2/10 & \(+45.0\ [+16.5,+65.9]\) & \(+0.0\ [-19.4,+19.4]\) \\
Gemini 4 Hydrogen & Recon. & 16.60 & 9/3 & 9/0/0 & \(+10.0\ [-11.0,+29.5]\) & \(-36.7\ [-57.9,-9.8]\) \\
 & Suspended &  & 34/19 & 19/2/13 & \(+25.0\ [-6.2,+50.8]\) & \(+5.0\ [-12.8,+22.4]\) \\
Gemini 4 Neon & Recon. & 15.86 & 7/2 & 7/0/0 & \(+8.3\ [-14.3,+29.5]\) & \(-40.0\ [-61.2,-12.4]\) \\
 & Suspended &  & 38/20 & 19/3/16 & \(+30.0\ [-0.9,+54.5]\) & \(+11.7\ [-6.2,+29.5]\) \\
\bottomrule
\end{tabular}
\par\smallskip
\begin{minipage}{0.97\linewidth}\footnotesize
A/M gives aware and masked handoffs out of 60. Task counts are airfoil,
rib cell and four-bar, each out of 20. Reply time is the configuration
median. Gains are in percentage points (pp). Recon.\ means reconstructed strict-cap scoring on the two-decision
trajectories. For GPT-6.1-Sol, the sample combines complete live
episodes with trajectories collected without the cutoff for briefs where
live admission curtailed the search. Suspended allows up to two decisions
on those trajectories without enforcing elapsed time. Intervals use the original
simultaneous construction jointly across the three contrasts within each
configuration and regime. Numerical reference scores retain
the original cap.
\end{minipage}
\end{table}

\subsection{The live diagnostic contrast was concentrated in airfoils}

\begin{figure}[!tb]
\centering
\includegraphics[width=\linewidth]{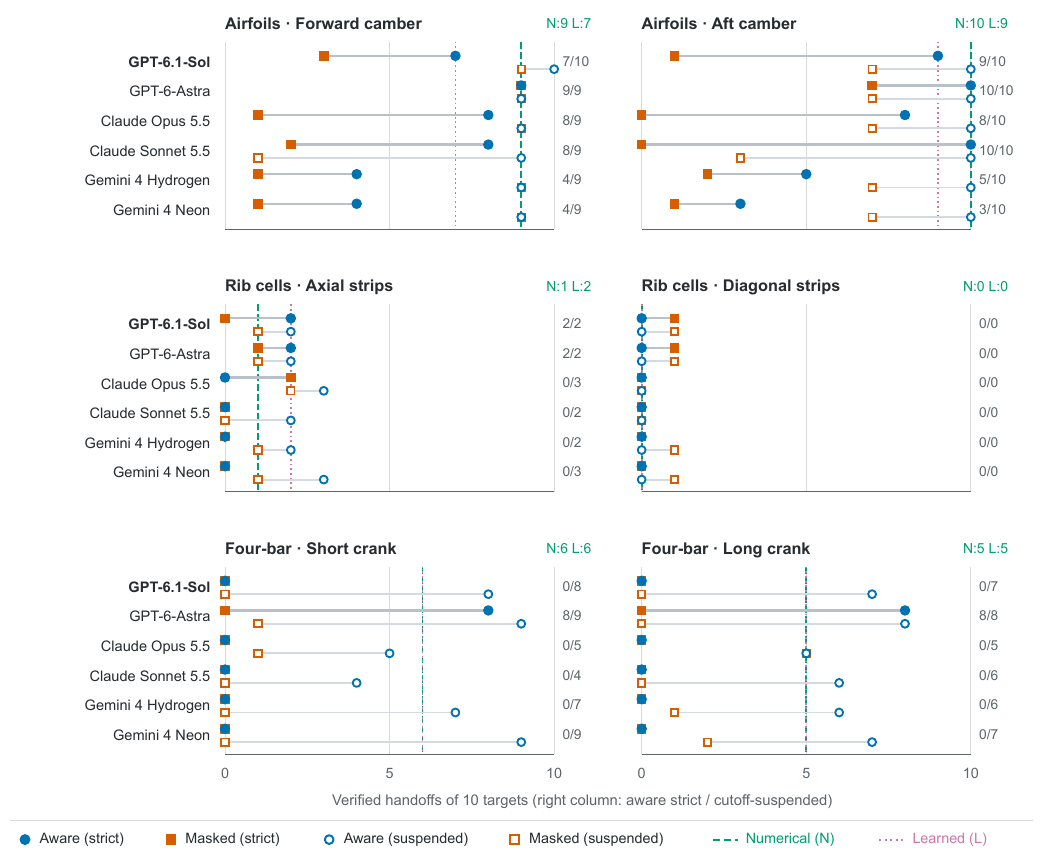}
\caption{Verified handoffs by family for the six configurations at the
higher cap and with the cutoff suspended. Each family contains 10 targets.
Squares mark the masked agents and circles the agents shown diagnostics.
Filled marks denote strict scoring (live for GPT-6.1-Sol, reconstructed
for the others), and open marks denote cutoff-suspended scoring. The
numbers at right give counts with diagnostics, strict first and suspended
second. N and L identify the numerical controller and learned selector
at the higher cap. Family comparisons are descriptive.}
\label{fig:families}
\end{figure}

Airfoils supplied 12 of the 13 net gains in the live comparison at the
longer deadline (16 of 20 with diagnostics versus 4 of 20 without).
Rib cells contributed the remaining gain (2 versus 1), and neither live
agent verified a four-bar linkage. Among the six headline strict-cap scores, only GPT-6-Astra verified
linkages (16 of 20, reconstructed). A separate strict-cap reconstruction
for GPT-6.1-Sol verified one of 20 (Table~\ref{tab:six-configurations}).
The task comparisons are descriptive (Figure~\ref{fig:families} and
Supplementary Section~S3).
Pooling targets across the different families, a secondary exact McNemar
test found an imbalance in favor of diagnostics among pairs where only
one agent verified a design (\(p=0.00235\), Holm-adjusted \(p=0.0047\))
\citep{mcnemar1947,holm1979}. The prespecified interval for the
equal-weight average across tasks still allows a tie.

At the shorter deadline, the two agent arms reversed (2 with diagnostics
versus 9 masked), while the numerical controller and learned selector
remained ahead with 31 and 28 verified designs, respectively. On 7 of
the masked agent's 9 shorter-deadline passes, the subsequent trajectory
exceeded the longer deadline (Section~\ref{sec:deployment}). Most masked-only
successes coincided with an overrun by the agent shown diagnostics. The
comparison does not establish the separate roles of reply time and action
choice in the reversal. Supplementary
Sections~S3--S5 break down the outcomes by family, initial geometry order,
fixed-brief repeats and reply time.

\subsection{Decision failures and time lost before verification}

Most live failures occurred before a design could be checked. Reply
time alone exceeded the longer deadline on 32 of 60 paths with
diagnostics and 35 without them. All 18 live successes with diagnostics
came after the first decision. At that point, the agent had not seen
perturbation tests or the outcome of a trial repair, although its
numerical repair tool could still use the tests.

First choices help explain the live difference. On the 15 targets
verified only by the agent shown diagnostics, it kept the start on 5
and repaired it on 10. Its initial forward prediction was within
tolerance on 12 of those targets, which does not mean the independent
check would pass. The masked agent restarted on all 17 targets where
exactly one agent succeeded. On the 15 it lost, it ran out of time on
12 and missed verification on 3. The pattern ties first choices and
charged time to the outcome without identifying the effect of any
one diagnostic field (Supplementary Sections~S3 and~S9).

For the six strict-cap comparisons, a model request hitting its own
timeout was distinct from a path being stopped by the time gate before
another action could begin. No request timed out, yet the time gate
stopped further actions on all 60 reconstructed masked paths for
Gemini 4 Hydrogen and Gemini 4 Neon; because an already-submitted
first design could still reach verification, those masked arms still
delivered 3 and 2 verified handoffs, respectively (and 2 and 6 verified
misses). Unusable outputs also reduced delivery under masking for
Claude Opus 5.5 (20 requests), Gemini 4 Hydrogen (19) and Gemini 4 Neon
(15). Table~\ref{tab:multi-yield} separates handoff outcomes from
unusable requests and time-gate cutoffs. The breakdown
of unusable replies, repeated restarts and explicit decisions to submit
no design is in Supplementary Section~S5.3.

Time was not the limiting factor for the incumbents. Neither exceeded
either deadline, but each had three designs within forward tolerance
that the independent checker did not accept at the longer deadline.
Forward tolerance was therefore an imperfect guide even with enough
time to check the design (Supplementary Section~S8).

\begin{table}[!htb]
\centering
\footnotesize
\setlength{\tabcolsep}{3pt}
\caption{Higher-cap verdicts and decision failures with and without diagnostics}
\label{tab:multi-yield}
\begin{tabular}{@{}llrrrrrrrr@{}}
\toprule
& & \multicolumn{5}{c}{Handoff outcomes per 60 targets in each arm} &
\multicolumn{2}{c}{Requests} & Paths \\
\cmidrule(lr){3-7}\cmidrule(lr){8-9}
Model & Regime & Verified & No nom. & Over cap & Miss & Unresolved & Unusable & Timeout & Cutoff \\
\midrule
GPT-6.1-Sol & Live & 18/5 & 25/8 & 10/30 & 7/14 & 0/3 & 1/1 & 0/0 & 50/21 \\
 & Suspended & 37/18 & 0/0 & 0/0 & 21/40 & 2/2 & 0/0 & 0/0 & 0/0 \\
\addlinespace
GPT-6-Astra & Reconstructed & 37/18 & 1/0 & 1/2 & 17/38 & 4/2 & 0/0 & 0/0 & 8/1 \\
 & Suspended & 38/19 & 0/0 & 0/0 & 20/39 & 2/2 & 0/0 & 0/0 & 0/0 \\
\addlinespace
Claude Opus 5.5 & Reconstructed & 16/3 & 13/53 & 10/1 & 19/0 & 2/3 & 0/20 & 0/0 & 42/57 \\
 & Suspended & 32/24 & 1/19 & 0/0 & 23/14 & 4/3 & 0/33 & 0/0 & 0/0 \\
\addlinespace
Claude Sonnet 5.5 & Reconstructed & 18/2 & 8/57 & 23/1 & 9/0 & 2/0 & 0/0 & 0/0 & 37/24 \\
 & Suspended & 31/4 & 4/53 & 0/0 & 22/2 & 3/1 & 0/0 & 0/0 & 0/0 \\
\addlinespace
Gemini 4 Hydrogen & Reconstructed & 9/3 & 45/55 & 6/0 & 0/2 & 0/0 & 0/19 & 0/0 & 46/60 \\
 & Suspended & 34/19 & 1/16 & 0/0 & 21/23 & 4/2 & 3/36 & 0/0 & 0/0 \\
\addlinespace
Gemini 4 Neon & Reconstructed & 7/2 & 43/50 & 7/0 & 1/6 & 2/2 & 0/15 & 0/0 & 43/60 \\
 & Suspended & 38/20 & 0/10 & 0/0 & 18/28 & 4/2 & 0/30 & 0/0 & 0/0 \\
\bottomrule
\end{tabular}
\par\smallskip
\begin{minipage}{0.97\linewidth}\footnotesize
Counts show outcomes with diagnostics shown or masked, respectively, across 60 held-out targets per arm.
No nom.\ counts targets for which no eligible design was selected for checking (explicit abstentions are
tallied separately in Supplementary Section~S5.3). Miss denotes rejection by the
independent verifier. Unresolved means the error plus or minus its refinement
allowance straddles the tolerance, the linkage loop residual exceeds tolerance,
or the time remaining is below the verification reserve. Unusable covers invalid
outputs, tool-call attempts, and one live masked service failure. No issued request timed out. Cutoff counts
paths stopped by the time gate, not model timeouts, and can overlap handoff
outcomes. Only the GPT-6.1-Sol live row uses live admission. The other strict
rows enforce the cap in reconstruction. Suspended rows keep the stop rule and
two-decision limit without the time cutoff (Table~\ref{tab:six-configurations};
Supplementary Sections~S1.2, S5 and~S9).
\end{minipage}
\end{table}

\subsection{Reply timing and checks on starting designs changed what was delivered}
\label{sec:replay}

\begin{figure}[!htbp]
\centering
\includegraphics[width=\linewidth]{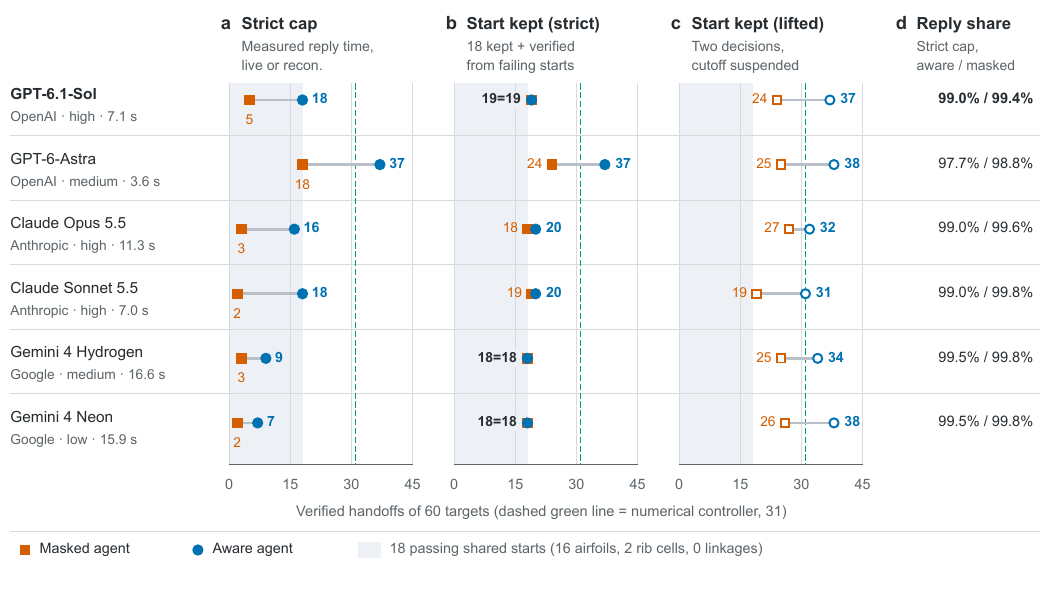}
\caption{Delivery when starting designs that pass an independent check
are kept. Squares show agents with diagnostics hidden and circles show
agents with diagnostics shown. (a) Strict higher-cap scores without
a start check, live for GPT-6.1-Sol and reconstructed for the other five.
(b) Strict higher-cap scores with the start check charged.
(c) Start retention with the cutoff suspended. In (b, c), the shaded bar marks the 18 passing
starts kept by both agents. Counts beyond it are verified handoffs from
failing starts, reached by repair or a restart from the alternate design.
(d) Fraction of charged time spent on replies under the original deadline.
The replays hold the choices fixed (Supplementary Section~S9.2).}
\label{fig:decoupled}
\end{figure}

\paragraph{Keeping passing starts.}
The live score gives no credit for a passing start if the agent
submits a different design that misses. To separate keeping a
passing design from finding one, a replay checks the start first
and retains it if it passes. The GPT-6.1-Sol gap disappeared.
The two agents kept the same 18 passing starts and each verified one
airfoil from a failing start, tying at 19 designs. The initial check
leaves less time for repair on the other briefs. Among the
reconstructions, only fast GPT-6-Astra still showed a sizeable gap with
start retention (37 versus 24, with 19 versus 6 from failing starts,
interval still including zero), whereas Claude Opus 5.5,
Claude Sonnet 5.5, Gemini 4 Hydrogen and Gemini 4 Neon all narrowed to
18--20 versus 18--19 (at most 2 failing-start handoffs;
Table~\ref{tab:replay-summary}, Figure~\ref{fig:decoupled} and
Supplementary Section~S9.2).

\begin{figure}[!tb]
\centering
\includegraphics[width=\linewidth]{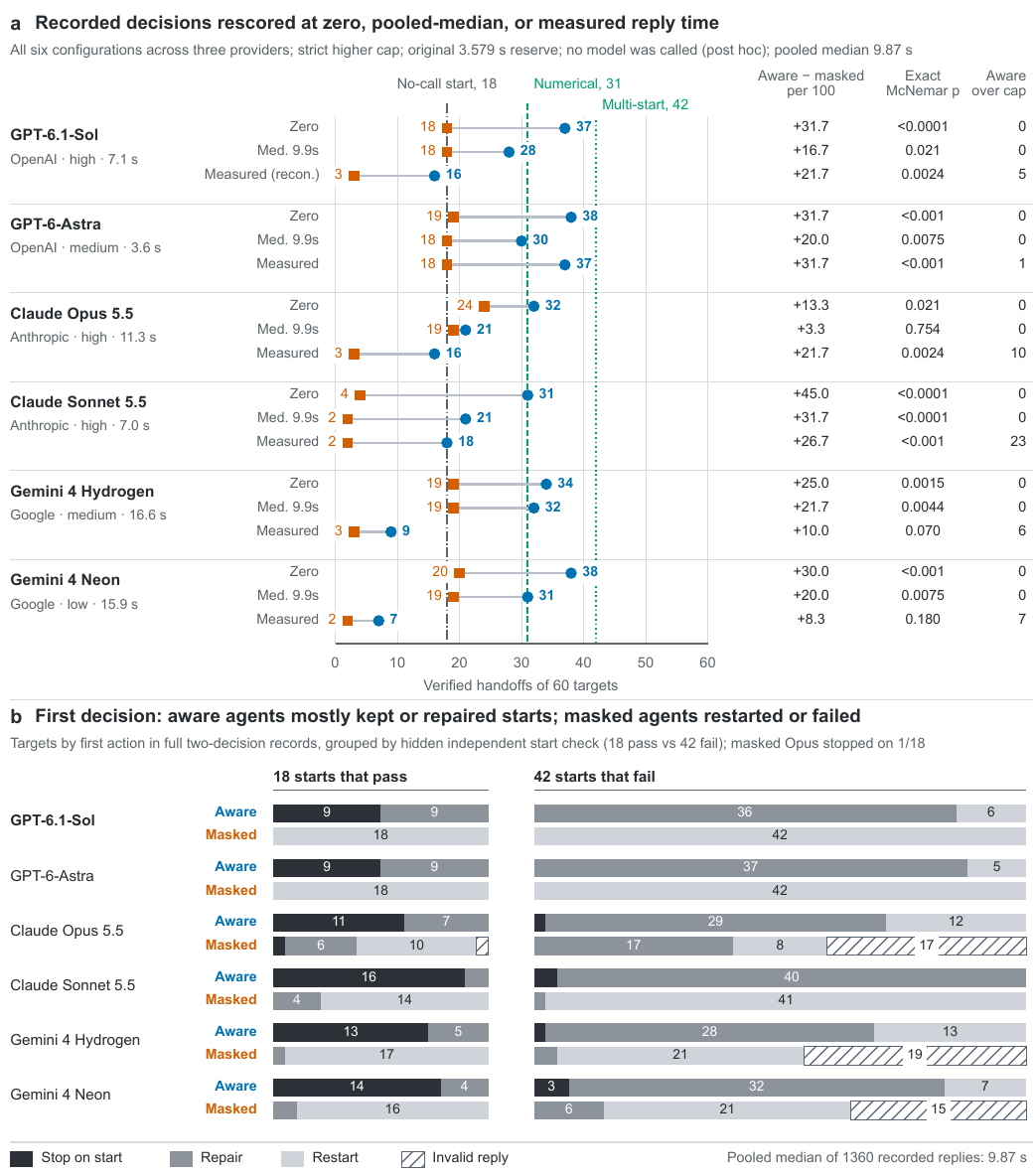}
\caption{How the time counted for a reply changes delivery from recorded
choices across six configurations. (a) At the original longer deadlines, replies count as taking
no time, the pooled median time (9.87\,s), or their measured time. Sending
the starting design without a model call verifies 18 of 60. The measured
GPT-6.1-Sol scores are reconstructed from full two-decision records
(16 with diagnostics versus 3 masked). Its live scores (18 versus 5)
appear in Figures~\ref{fig:models} and~\ref{fig:decoupled}a and
Table~\ref{tab:paired-comparison}. The numerical
references retain the original deadlines. Fifteen of 18 simultaneous
masking intervals include zero.
(b) First choices grouped by whether the starting design passed its
independent check. The masked Claude Opus 5.5 agent stopped on one of
18 passing starts. The replay holds the choices fixed
(Supplementary Section~S9.2).}
\label{fig:reply-charge}
\end{figure}

\paragraph{Changing reply charges.}
A separate replay tests the cost of waiting for a reply without
changing any recorded choice or submission. At the pooled median
charge of 9.87\,s, no second request fit, but some first repairs
or restarts still verified and the observed advantage of showing
diagnostics persisted. This replay uses the full two-decision records
for all six configurations. Its reconstructed GPT-6.1-Sol counts at
measured reply times are given in Figure~\ref{fig:reply-charge}a.
The primary live counts are in Figure~\ref{fig:models}. Both replays
use existing decisions (Supplementary Section~S9.2).

\begin{table}[!htbp]
\centering
\scriptsize
\setlength{\tabcolsep}{2.0pt}
\caption{Effects of changing reply times or keeping designs that pass a check before search (60 targets, six configurations)}
\label{tab:replay-summary}
\begin{tabular}{@{}ll@{\hspace{4pt}}rr@{\hspace{5pt}}rr@{}}
\toprule
Replay regime (fixed recorded choices) & Scope & \shortstack[r]{Aware /\\masked} & \shortstack[r]{Verified from\\failing starts} & \shortstack[r]{Aware vs.\\masked (pp)} & \shortstack[r]{Exact\\\(p\)} \\
\midrule
\multicolumn{6}{@{}l}{\textit{Reply-charge replay without retaining starts (starting design without a reply: 18/60)}} \\
Pooled median (9.87\,s), 3.579\,s reserve & All 6 models & 21--32 / 2--19 & --- & \(+3.3\) to \(+31.7\) & \(\le 0.754\) \\
Zero charge, 3.579\,s reserve & All 6 models & 31--38 / 4--24 & --- & \(+13.3\) to \(+45.0\) & \(\le 0.022\) \\
Measured charge, 3.579\,s reserve & All 6 models & 7--37 / 2--18 & --- & \(+8.3\) to \(+31.7\) & \(\le 0.180\) \\
\addlinespace
\multicolumn{6}{@{}l}{\textit{Verify-and-retain eligible start up front (18 passing starts kept; 42 failing starts)}} \\
Live measured-time replay & GPT-6.1-Sol & 19 / 19 & 1 / 1 & \(+0.0\ [-13.5,+13.5]\) & \(1.0\) \\
Reconstructed measured replay & GPT-6-Astra & 37 / 24 & 19 / 6 & \(+21.7\ [-8.5,+47.2]\) & \(0.0044\) \\
Reconstructed measured replay & Claude \& Gemini (4) & 18--20 / 18--19 & 0--2 / 0--1 & \(+0.0\) to \(+3.3\) & \(\ge 0.500\) \\
Cutoff suspended, up to 2 decisions & All 6 models & 31--38 / 19--27 & 13--20 / 1--9 & \(+8.3\) to \(+21.7\) & \(\le 0.125\) \\
\bottomrule
\end{tabular}
\par\smallskip
\begin{minipage}{0.97\linewidth}\scriptsize
All rows use recorded choices from the indicated configurations.
Paired counts show diagnostics first and masking second. Gains are in
percentage points (pp). The column for
failing starts counts verified handoffs among the 42 targets whose
starting design failed the first check. At the pooled
median reply time no second request fit, and no handoff was late.
Supplementary Section~S9.2 gives the configuration-level results
and the separate reply-charge sensitivity.
\end{minipage}
\end{table}

\begin{figure}[!htbp]
\centering
\includegraphics[width=\linewidth]{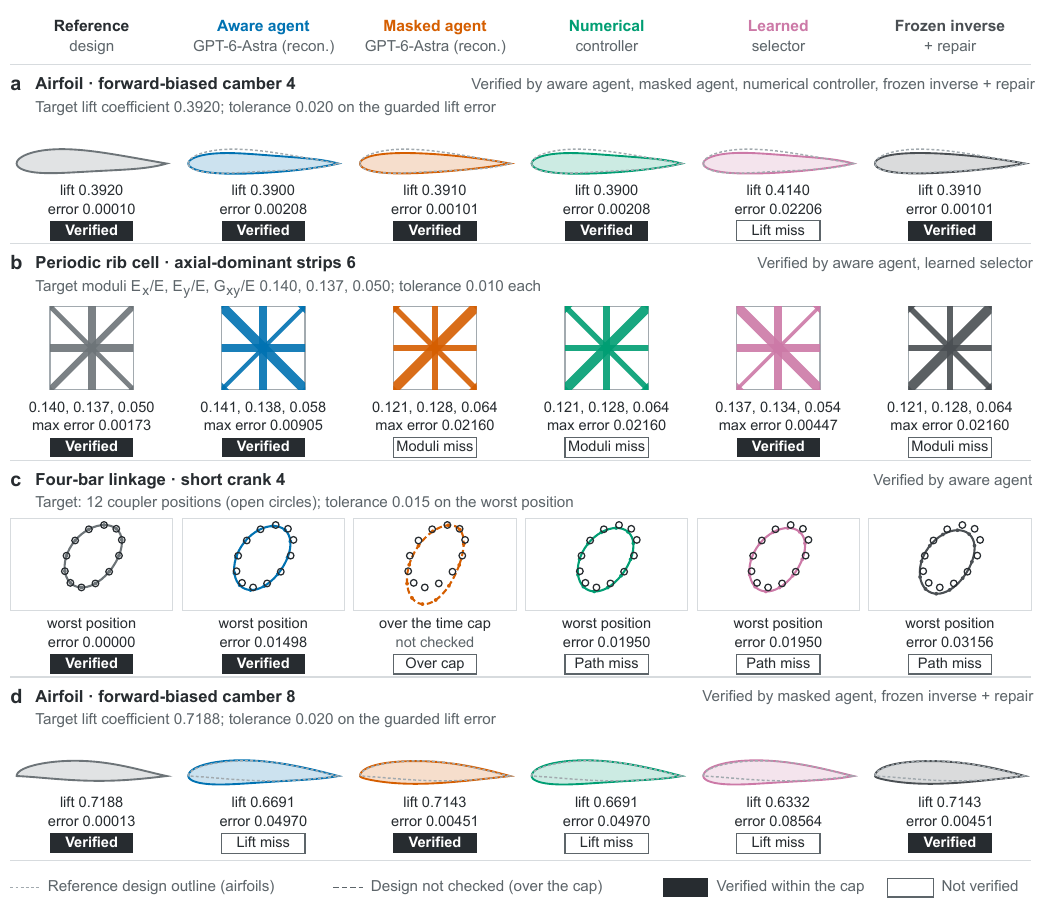}
\caption{Checked designs and missed deliveries for reconstructed
GPT-6-Astra and its comparators at the longer deadline. (a--c) A verified
design with diagnostics shown in each task, selected where the fewest
comparators passed, with ties broken by target sampling order. The
numerical controller also verified the airfoil in (a). (d) A miss with
diagnostics shown where the most comparators passed. The reference
geometry defines the brief and the dashed airfoil outlines. Linkage
paths are checked at the specified positions. The lift and modulus
errors include an allowance for the change under refinement. Late
designs can be shown without an independent verdict. These examples do
not estimate frequencies.}
\label{fig:samples}
\end{figure}

The reconstructed GPT-6-Astra designs show how the comparison can go
either way at the longer deadline
(Figure~\ref{fig:samples}). The agent shown diagnostics verified a rib
cell and a linkage that the masked agent, numerical controller and
frozen inverse reference missed. On the high-lift airfoil, it kept the
starting section and missed, while the masked agent and the inverse
reference passed with a different section.

\subsection{Deployment references and rolling-handoff sensitivity}
\label{sec:deployment}

Among the three deployment references that differ in initialization,
the frozen inverse workflow led with 39 verified designs at the shorter
deadline and 37 at the longer one. The next-best reference, which ranked catalog
starts with the frozen forward surrogate, verified 19 and 29. Median
active time at the longer deadline was about 12\,s for live agents and
0.02\,s for the incumbents. Preparation costs exclude human effort
(Supplementary Section~S5).

One sensitivity counts a design verified at the shorter deadline even
if the final nomination does not pass in time. Keeping that design reduced the
observed live gap from 18 versus 5 to 18 versus 12, even after charging
for that earlier check. The resulting gain was 10.0 percentage points,
with uncertainty spanning no difference. The live agent with diagnostics
still delivered fewer verified designs than either the numerical controller
or the learned selector. The inverse workflow's drop from 39 to 37
under the original score also illustrates how a later choice can cost an
earlier pass (Supplementary Section~S6.2).

\subsection{More search at the original deadline and rescoring at wider caps}

At the original longer deadlines, the numerical controller verified
40 designs instead of 31 when allowed more than two decisions.
Adaptive multi-start search verified 42 of 60 without using the
verifier to guide search. These comparisons give the numerical
policies more opportunities to act, not more time.

The agent comparison varies time instead. When recorded choices were
rescored at wider caps, all six configurations reached the two-decision
controller's 31, but none reached the multi-start search's 42. Counts
did not always rise with the cap because a later choice could displace
a better design (Supplementary Section~S5.2).

\begin{figure}[!htbp]
\centering
\includegraphics[width=\linewidth]{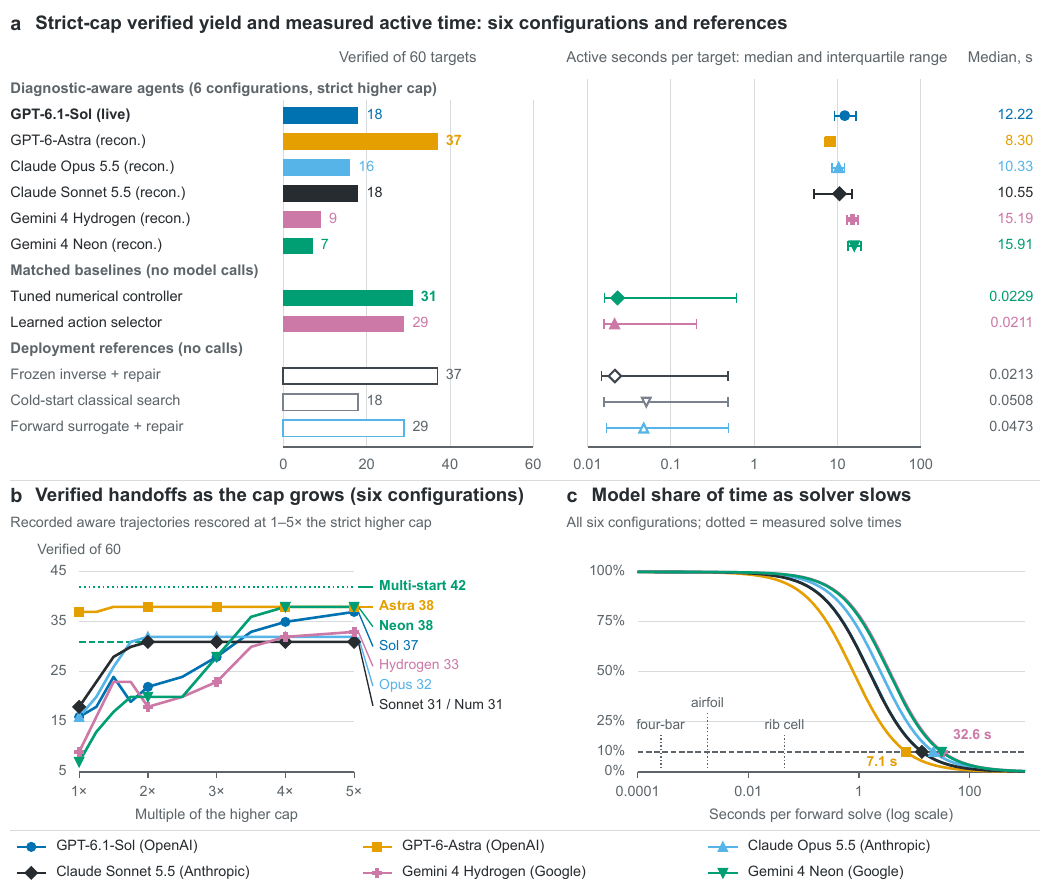}
\caption{Verified delivery and the time available for search across six
configurations. (a) At the longer deadline, verified designs out of 60
and active time (median and interquartile range, IQR), including failures.
The matched baselines and deployment references use no large language
model (LLM) calls. GPT-6.1-Sol ran live. The other five configurations
were scored from recorded decisions.
(b) Choices made with diagnostics shown, scored at one to five times the
original longer deadline. The numerical reference lines still use the
original deadline. (c) Projected share of time spent on two replies as
each forward solve takes longer, holding engineering work fixed. Vertical
markers show measured solve times. Supplementary Section~S5.2 gives the
scoring and projection.}
\label{fig:deploy}
\end{figure}

Figure~\ref{fig:deploy}a,b compares these wider-cap scores with search
at the original deadlines. Panel (c) projects time allocation, not
verified yield with a slower solver. For the same engineering work,
two median replies would take 10\% of the time at 7.1--32.6\,s per
solve, depending on the configuration (Supplementary Section~S5.2).

\subsection{Recorded choices scored without a deadline}

Under cutoff-suspended scoring, more four-bar linkages passed, yielding
31--38 aware verified handoffs versus 4--24 masked across all six configurations:
GPT-6-Astra (38 versus 19) and Gemini 4 Neon (38 versus 20) led,
followed by GPT-6.1-Sol (37 versus 18), Gemini 4 Hydrogen (34 versus
19), Claude Opus 5.5 (32 versus 24) and Claude Sonnet 5.5 (31 versus
4). Only GPT-6.1-Sol and Claude Sonnet 5.5
had simultaneous intervals above zero against masking. The Sonnet result was
sensitive to what counted when the agent declined to submit a design
(Supplementary Sections~S3 and~S5.3).

\subsection{Same-start alternatives recovered nine higher-cap numerical misses}

Other choices recovered nine of the numerical controller's 29 misses at
the longer deadline, starting from the same design and allowing the same
time. The recovered designs were one airfoil, three rib cells and five
linkages. Three misses were recovered at the shorter deadline. These
counts show that alternatives were reachable, not that a live agent could
afford to choose them. The breakdown by initial action and policy is in Supplementary Section~S3.

\begin{figure}[!htbp]
\centering
\includegraphics[width=\linewidth]{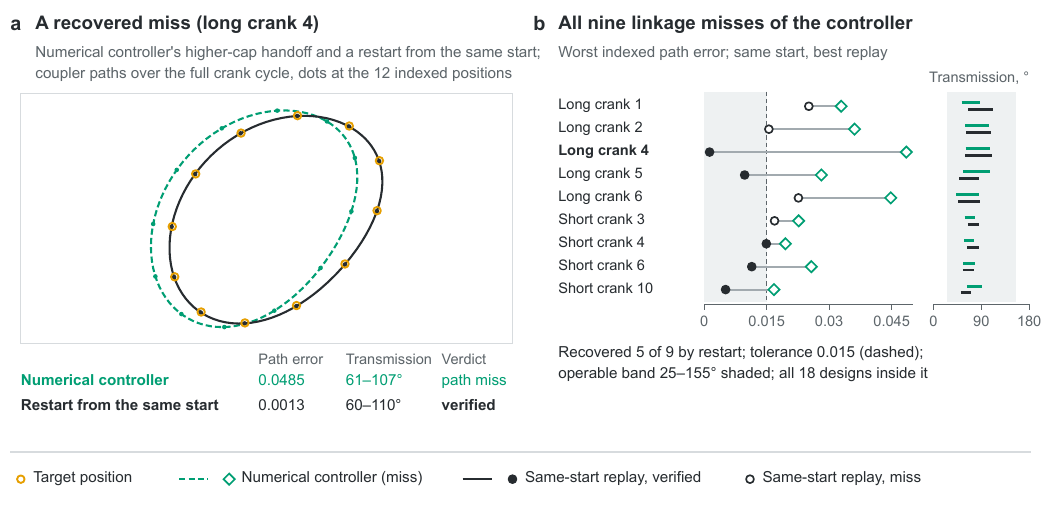}
\caption{From the same initial brief and starting design, restarting to
the supplied alternate recovered five of nine linkage misses within the
original longer deadline. (a) In a linkage with
a long input crank, the alternative met the path tolerance at the 12
specified crank positions. (b) Worst path errors and full-cycle
transmission-angle ranges for the nine original designs and the best
recorded alternatives. All 18 designs remained operable throughout
the cycle (Supplementary Section~S9.3).}
\label{fig:linkage-case}
\end{figure}

The nine linkage misses failed on indexed path fit, not full-cycle
operability. On a long-crank brief, a same-start restart reduced the
worst indexed error from 0.0485 to 0.0013 against the 0.015 tolerance
(Figure~\ref{fig:linkage-case}). Separate inspection of the live
trajectories and the reconstructed GPT-6-Astra example found no case
where an agent recognized an inoperable design that fit the indexed path
(Supplementary Section~S9.3).

\subsection{The rib-cell raster missed changes that mattered to verification}

\begin{figure}[!htbp]
\centering
\includegraphics[width=\linewidth]{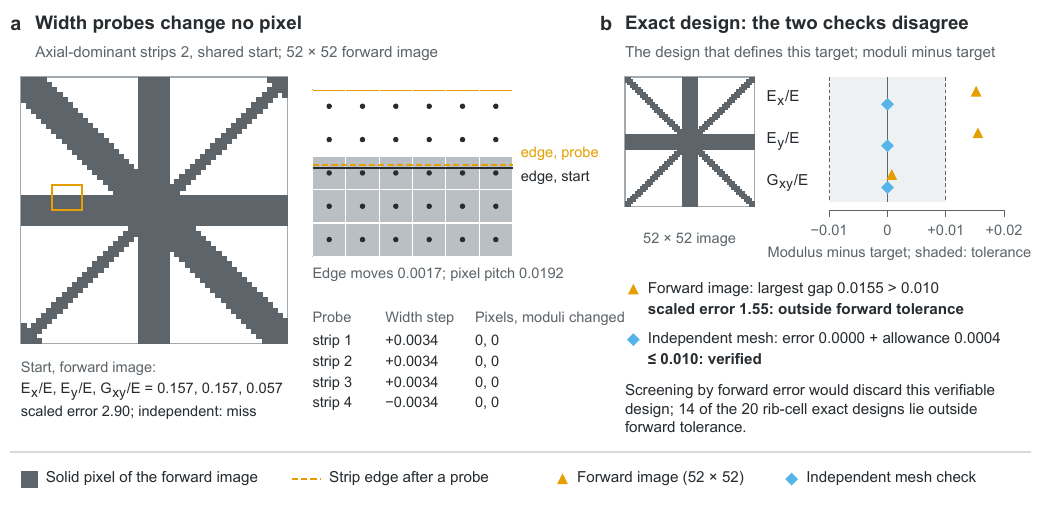}
\caption{A width perturbation can be invisible to the rib-cell forward
model, and forward tolerance can disagree with independent verification.
(a) Four probes on the second axial-dominant brief leave all pixels
and predicted moduli unchanged. Each width step of magnitude 0.0034
moves an edge by 0.0017, compared with a pixel pitch of 0.0192.
(b) The exact reference geometry has a maximum forward modulus
gap of 0.0155 against the 0.010 tolerance. It is outside forward
tolerance, but the independent mesh gives zero target error by
construction plus a refinement allowance of 0.0004, so it passes.
The full resolution comparison is given in Supplementary Section~S5.4.}
\label{fig:rib-case}
\end{figure}

A width step smaller than one pixel left 66 of 80 probes at the
common starts with no change in predicted modulus. The raster put
14 of 20 independently passing references outside forward tolerance.
A finer raster brought all 20 within tolerance at higher cost. All
policies searched the original raster, and designs outside forward
tolerance could still be checked (Figure~\ref{fig:rib-case} and
Supplementary Section~S5.4).

\FloatBarrier
\section{Discussion}

\subsection{What the decision record reveals and what the verifier decides}

The 18 verified live handoffs with diagnostics all followed the first
decision, before the agent saw a directional probe or evidence that a
repair worked as predicted. Its numerical repair tool could still use
probes internally. The first observations could inform whether to repair
or keep the starting design, but the comparison does not identify which
field changed the choice. A flat probe only describes the forward model
at the tested step and resolution (Supplementary Section~S9.3).

Across the six configurations, retaining independently passing starts
separates an already deliverable design from one found by an action.
On initially failing starts, a successful repair and a successful
restart both count as a new handoff, but only the repair improves the
starting geometry. At measured reply times, the start-retention replay
tied the live GPT-6.1-Sol agents at 19 versus 19, with one handoff each
from a failing start, and narrowed Claude Opus 5.5, Claude Sonnet 5.5,
Gemini 4 Hydrogen and Gemini 4 Neon to 18--20 versus 18--19 (0--2
versus 0--1 from failing starts). Reconstructed GPT-6-Astra verified
37 versus 24, of which 19 versus 6 came from failing starts (diagnostics
shown versus masked). The replay identifies where the additional designs
came from, without separating action choice from the decision to submit
the result of that action (Supplementary Section~S9.2).

\subsection{Limits of the evaluation}

The reconstructed comparisons do not measure how agents adapt to live
deadlines. The paired tests also leave the effects of individual diagnostic
fields and prompt form unresolved.

The result applies to millisecond forward solves and the tested
target families, starting designs and actions. Neither live agent
verified a linkage in the held-out comparison, although every brief
had an independently verified example. A missed handoff therefore
does not show infeasibility, and a pass does not establish that the
design is unique. The coarse rib-cell solver could miss changes in
strip width and disagree with the independent check. These yields do
not establish performance with slower or finer solvers, different
starts or unspecified briefs. Searches with more steps or starts
were exploratory (Supplementary Section~S5.2).

The resolution guard uses the difference between two finite
discretizations as an adverse allowance. It is an operational rule
for these solvers and tolerances, not a validated error bound for
heterogeneous cells. Agreement under refinement does not bound error
outside the shared physical model. Attached potential flow predicts
sectional lift at the specified incidence. The cell and linkage models
assume ideal periodic elasticity and planar rigid-link kinematics.
The results therefore concern numerical verification under specified
models, not physical validation. Supplementary Section~S1.1 reports
the validation cases and the scope of the cell geometry fixture.

Upfront start verification followed by repair, a single decision
allowed to use the full deadline, and live search with a finer cell
raster remain untested. A format-matched control record would help
distinguish the informational effect from the effect of record form.
These are separate tests from rescoring existing choices or checking
reference designs at finer resolution.

\subsection{Implications for engineering informatics}

A handoff record can distinguish a geometry that is ready for delivery
from an action worth trying while time remains. Under a retention rule,
an earlier verified geometry and its independent verdict remain available
even if a later forward prediction looks better. In live use, checking the start first would change both which
briefs reach the agent and the time available to act. The replay cannot show
how the agent would respond to that change (Supplementary Section~S9.2).

The same distinction gives a role to learning before search begins.
The frozen inverse model proposes a starting geometry from the target,
while the frozen forward surrogate ranks catalog designs. Neither workflow
requires a live model reply during deployment. Inverse initialization
verified 37 of 60 designs with numerical repair, but its comparison with
the mixed-start controller does not isolate the effect of initialization.
When forward solves take longer than those tested here, whether a diagnostic
record saves solves or improves delivery against time-matched search
remains untested (Supplementary Section~S5.2).

\FloatBarrier
\section{Conclusion}

Across all six tested configurations from OpenAI (GPT-6.1-Sol,
GPT-6-Astra), Anthropic (Claude Opus 5.5, Claude Sonnet 5.5) and Google
(Gemini 4 Hydrogen, Gemini 4 Neon), showing forward diagnostics raised
observed verified yields across one live configuration and five deadline
reconstructions at the longer deadline (7--37 versus 2--18 of 60; 31--38
versus 4--24 in cutoff-suspended replays). Within-configuration
strict-cap intervals did not settle those contrasts,
only fast reconstructed GPT-6-Astra (37) exceeded the two-decision
incumbents in observed yield, and the prespecified live GPT-6.1-Sol
comparison (18 versus 31 and 29) ruled out the gain required to
replace either incumbent. No agent reached the 42 of 60 verified designs
delivered by time-matched multi-start numerical search.

In the live comparison, the observed gain over masking came mainly
from airfoils and reversed at the shorter deadline. An offline check
that kept passing starts before search tied live GPT-6.1-Sol at 19 of
60 and narrowed all four slower Anthropic and Google reconstructions to
18--20 versus 18--19, leaving only fast GPT-6-Astra with a sizeable
failing-start gain (19 versus 6). This separates designs already fit
for delivery from designs reached through a new decision.

Under the tested millisecond-solve deadlines, solver evidence supports
choosing the next action, while the independent check determines which
geometry can be delivered. A coarse prediction can miss a design that
passes that check. The strongest observed delivery came from numerical
search with time reserved for verification. Whether a live agent adds
verified designs when solves are slower and passing starts are kept
remains open.

\backheading{Author contributions (CRediT)}
\textbf{Shaoliang Yang}\quad Methodology, Software, Formal analysis, Writing -- original draft.

\textbf{Jun Wang}\quad Conceptualization, Funding acquisition, Supervision, Writing -- review and editing.

\backheading{Funding}
This work is supported by Santa Clara University.
The university had no role in the study design, data collection, analysis or
interpretation, manuscript preparation, or decision to submit the work.

\backheading{Declaration of competing interest}
The authors declare that they have no known competing financial interests or personal relationships
that could have appeared to influence the work reported in this paper.

\backheading{Data availability}
The public data release at \url{https://github.com/nbbllxx0/Forward-diagnostics}
(tag \texttt{v1.0.0}) contains the design targets reserved for
testing, independently verified reference designs, initial geometries,
policy choices, elapsed times and charged costs, and independent check
results. These records support the matched comparison of four policies
and the comparisons across six model configurations. Study settings and
aerodynamic verification cases are also included (Supplementary
Section~S1.1).

\backheading{Code availability}
The MIT-licensed software release at
\url{https://github.com/nbbllxx0/Forward-diagnostics} (tag \texttt{v1.0.0})
includes the solvers used to guide search, the independent checks, the
scoring code and the deterministic replay scripts. It also specifies which
solver observations each agent receives. The recorded decisions, time
counted against each deadline and check results reproduce the matched
comparisons and the six-configuration displays without contacting the
model providers. A fresh live replication needs provider access at the
specified reasoning settings. Providers may serve different model versions
under the same names (Supplementary Section~S7.2).

\backheading{Supplementary material}
The supplement documents the validation and scoring rules and reports
how choices, verified delivery and costs changed across the study's
additional checks and repeated briefs.

\backheading{Declaration of generative AI and AI-assisted technologies in the manuscript preparation process}
The authors designed the study, conducted the experiments and analysis, and wrote the manuscript. During the preparation of this work the authors used AI tools based on OpenAI Codex, Anthropic Claude, and Google Antigravity, including models evaluated in this study (GPT-6.1-Sol, GPT-6-Astra, Claude Opus 5.5, Claude Sonnet 5.5, Gemini 4 Hydrogen, and Gemini 4 Neon) to support software development and language editing. After using these tools, the authors reviewed and edited the content as needed and take full responsibility for the content of the published article.

\begingroup
\small
\setlength{\bibsep}{0.3pt}
\bibliography{refs}
\endgroup
\end{document}

\maketitle

\section{Verification and scoring checks}

\subsection{Independent mechanics}
\label{sec:si-independent-mechanics}

The main article gives the benchmark geometries and acceptance rules
in Sections~3.1 and~4.5. The implementation details and fixtures below
describe the two solvers for each task and exercise the acceptance
boundaries without changing the study endpoints.

\paragraph{Airfoil.}
The camber coefficients \(m_i\) lie in \([-0.06,0.12]\) and the half-thickness
coefficients \(t_i\) in \([0.10,0.25]\).

Positive half-thickness coefficients give positive interior thickness. The class function closes it at both ends. The geometry
check computes maximum thickness at the stationary points on the
open chord interval, independently of lift.

The forward airfoil solver uses 128 panels with constant sources and
shared circulation. The independent solver uses a linearly varying vortex
sheet on separate 256- and 384-panel layouts. The panel-system residual
must be at most \(10^{-9}\), and the lift change between the two check
resolutions must be at most 0.002. The independent solver calculates lift
from circulation, chord and freestream speed.

The airfoil solver fixtures use the zero lift by symmetry of a closed-trailing-edge
National Advisory Committee for Aeronautics (NACA) 0012 profile at zero
incidence (section family defined in
\href{https://ntrs.nasa.gov/citations/19930091108}{\mbox{NACA Report 460}}) and the
analytic lift of a symmetric, cusped Joukowski section at \(3^\circ\)
(\href{https://web.mit.edu/16.unified/www/SPRING/fluids/Lecture_Notes/F4LectureNotes.pdf}{\mbox{MIT Unified Engineering}, Thick Airfoils}).
The Joukowski reference lift coefficient was 0.35319477. The absolute lift error was \(8.97\times10^{-5}\) for the 128-panel
forward calculation. The independent solver errors were \(2.27\times10^{-5}\)
and \(1.01\times10^{-5}\) at 256 and 384 panels. An earlier
drag-verification pilot did not meet its
refined-mesh convergence criterion. The held-out aerodynamic endpoints cover
potential-flow lift only.

Witness screening required family membership, admissible geometry and independent
verification. Three candidate airfoil witnesses exceeded the maximum
thickness-to-chord ratio of 0.16 and were excluded before a lift target was
set. The retained sample comprised 60 independently verified targets (main
article, Section~4.2).

\paragraph{Rib cell.}
The rib-cell forward model assigns material by element center on a
\(52\times52\) raster. The independent check assembles constant-strain
triangles on the solid, clipping to its boundaries on grids with 24 and 42
subdivisions per side. Both calculations impose periodic displacements
under prescribed macroscopic strains and use linear plane stress. The
independent check tests mesh area, equilibrium, reciprocity and positive
definiteness before accepting the effective moduli. The acceptance guard,
an allowance for discretization error, uses the change under refinement (Section~\ref{sec:si-cell-assembly}).

Each strip width lies between 0.035 and 0.12 side lengths. The geometry
check also limits the union to half the cell. The fixtures exercised the
homogeneous plane-stress solution and symmetry under exchange of the two axes.
An invalid cell fixture triggered both an excessive width and the solid-area
cap. Increasing any strip width can only enlarge the union. The geometry
implementation gave a union area of 0.495482 when all widths were at the
legal maximum of 0.12. Since even this corner is below 0.50, the area
cap is non-binding throughout the legal width box. The fixture does not
test a standalone area-cap rejection.

The two-resolution guard uses \(e_j=|y^{\mathrm{fine}}_j-y^*_j|\) and
\(d_j=|y^{\mathrm{fine}}_j-y^{\mathrm{medium}}_j|\).

At both residual signs, the airfoil boundary fixture accepted guarded
errors 0.0199999 and 0.0200000 and gave an unresolved result at 0.0200001.

\paragraph{Four-bar linkage.}
The linkage forward solver locates the coupler through circle
intersections on the specified branch and checks a sampled revolution.
The verifier instead solves the vector loop at the indexed angles to
within \(10^{-11}\) ground spans and computes errors in the fixed ground
frame without registration or a phase shift. Closure and transmission
angle are checked at the minimum and maximum distances from crank pin
to rocker pivot, which cover the full cycle because the angle increases
monotonically with that distance for fixed link lengths.

For a linkage with crank length \(a\), coupler length \(b\) and rocker length \(c\),
the extreme distances \(d\) from the moving crank pin to the rocker ground pivot
are \(1-a\) and \(1+a\). Closure throughout the cycle requires \(|b-c|<d<b+c\)
at both extremes. The angle \(\gamma\) between the coupler and rocker satisfies
\(\cos\gamma=(b^2+c^2-d^2)/(2bc)\). Thus \(\gamma\) increases with \(d\) on
the admissible range, so checking its two extrema covers the full cycle.
Known-path, wrong-path, closure and transmission tests exercised
the linkage acceptance rules.

\subsection{Staged cost and interface isolation}
\label{sec:si-staged-cost}

The main article gives the reference workloads for the two deadlines.
Each reference decision includes the reply allowance, measured decision
overhead, one forward probe per free coordinate and a trial. Admission
charges the reply allowance for a model request, zero for a no-call
policy decision, and the calibrated solve and check costs for numerical
work. A denied operation ends search without changing the last nomination.
An admitted request retains its 60\,s timeout even if the higher cap passes.

Without a nomination there is no handoff. If the work through nomination
already exceeds the cap, the handoff is late and the check does not run.
If the remaining time is shorter than the verification reserve, the
result is unresolved. Otherwise the check runs and its actual time is
charged. A cap overrun takes precedence over the independent verdict.

The first and second requests display the fixed lower and higher caps,
respectively. The 3.579\,s decision allowance is about 202, 8.74 and
24,165 times the airfoil, cell and linkage check reserves, respectively.
Median first aware replies on held-out targets took 7.9, 8.5 and 16.3\,s.
The table lists the domain-specific inputs to the private admission test.

\begin{center}
\small
\begin{tabular}{lrr}
\toprule
Task & Per forward solve (s) & Independent-check reserve (s) \\
\midrule
Airfoil & 0.001839 & 0.01772 \\
Rib cell & 0.04535 & 0.4096 \\
Four-bar linkage & 0.0002640 & 0.0001481 \\
\bottomrule
\end{tabular}
\end{center}

Section~\ref{sec:si-airfoil-overrun} illustrates separate
scoring with an airfoil that passed its first check and exceeded its
higher cap. Exceeding the lower cap did not block otherwise affordable
work under the higher one. On an unsuccessful first action there was no
earlier nomination to carry forward.

At a fixed decision number and visible geometry history, changing
private time, early convergence, solver failure or affordability left a
sent masked request unchanged. A stopped or unaffordable path sent no
further request. Requests inherited no prior context and offered no
tools for file access, search or browsing. A reply attempting tool use
was invalid. Neither the single masked service failure nor the single
aware invalid response yielded a nomination at either cap. Both were
charged and retained.

The companion repository retains the underlying request, action and
timing records. The main article's Data availability statement describes
the study data.

\section{Uncertainty and development sensitivity}

The paired-outcomes subsection of the main article defines the contrasts.
Let \(W_+\) count targets verified only by the agent shown diagnostics and
\(W_-\) count those verified only by its comparator. The remaining pairs
are those where both pass or both miss. The paired gain is
\[
 \widehat{\Delta}=100\,\frac{W_+-W_-}{60}.
\]
The prespecified construction bounds wins and losses separately. The
counts are dependent, so subtracting the marginal bounds is conservative.
For either direction of disagreement, let \(p\) be the mean of the
directional probabilities over the fixed mixture of equally represented
target families, and let \(\hat p\) be the observed share of targets in that
direction. The probabilities can differ across families. The lower and
upper bounds on \(p\) are on either side of \(\hat p\). The lower bound is zero
when \(\hat p=0\), and the upper bound is one when \(\hat p=1\). The
remaining bounds solve
\begin{equation}
 60 \left[\hat p\log\frac{\hat p}{p}
 + (1-\hat p)\log\frac{1-\hat p}{1-p}\right]
 = -\log(0.05/12).
\end{equation}
The expression in brackets is the Bernoulli Kullback--Leibler (KL) divergence \citep{hoeffding1963},
evaluated by its limiting form when the observed share is zero or one.
If \(L_+,U_+\) and \(L_-,U_-\) bound the two directions, the net interval
is \(100[L_+-U_-,\,U_+-L_-]\). The 12 one-sided limits cover both tails for
both directions in each of the three contrasts. Allocating error across
them via the union bound gives simultaneous 95\% coverage at the higher cap under independent
target pairs. The six-configuration comparison uses this allocation within each configuration
and timing regime. It does not give simultaneous coverage across all
models or both regimes. Applying the same construction with \(0.05/96\)
per tail gives a simultaneous sensitivity analysis for the four OpenAI and
Anthropic configurations across both timing regimes. This adjustment does
not cover the two Google configurations. It changes
the cutoff-suspended
GPT-6.1-Sol masking interval to \([-5.5,+59.9]\) and the Claude Sonnet 5.5
interval to \([+10.5,+69.3]\). Only the latter still excludes zero.

The paired sensitivity analysis conditions the exact two-sided McNemar test
on \(W_++W_-\) \citep{mcnemar1947}. Under exchangeable outcomes within
discordant pairs, the count in one direction has binomial probability
\(1/2\). The Holm--Bonferroni adjustment covers the three tests within
a given configuration and regime \citep{holm1979}.
Paired Newcombe--Wilson score intervals (method 10) \citep{newcombe1998} use the two marginal
Wilson intervals and the within-pair association. These nominal intervals
are not simultaneous. The exact tests address zero difference under their
null and do not test the practical replacement margin.

The simultaneous interval procedure in the article retains nonzero
uncertainty at zero discordance. On 60 targets this case would give
bounds of approximately \(-8.73\) to \(+8.73\) handoffs per 100.

With assumed aware-only and masked-only pass probabilities of 0.15 and
0.05, the planning calculation gives a 0.40\% probability of a positive
lower prespecified bound with 60 independent targets. At the same assumed
probabilities, power to reject equality with the exact two-sided test
is 30.75\% at a nominal 0.05 level, or 16.54\% at \(0.05/3\). These
figures describe different criteria and neither makes a failure to reject
evidence of equivalence. A repeat on the same brief or the
outcome at the other cap adds no independent target.

At fixed loss probability 0.05, exact enumeration of paired
multinomial counts gives 80\%-power minimum gains of 40.3 points at
60 pairs and 77.1 at 20 pairs for a positive simultaneous lower bound.
The corresponding nominal exact-test minima are 20.1 and 46.0 points,
or 24.6 and 55.9 points at \(0.05/3\). These are conditional planning
sensitivities for a positive diagnostic contrast, not estimates of
detectability for the incumbent replacement margin or claims about
the attained effects.

The numerical rules, fitted action scores and starting-design models
were fixed using development data before the held-out comparison.
Table~\ref{tab:development-budget} distinguishes briefs used to choose
policy settings from the numerical labels used to fit the initializers.

\begin{table}[!htbp]
\centering
\small
\setlength{\tabcolsep}{3.5pt}
\caption{Development data used to fix the controllers and starting-design models}
\label{tab:development-budget}
\begin{tabular}{@{}L{.19\linewidth}L{.18\linewidth}L{.20\linewidth}L{.18\linewidth}L{.18\linewidth}@{}}
\toprule
Policy or initializer & Development targets & Fitting labels & Action coverage & Tuning \\
\midrule
Numerical controller & 12 development briefs & No fitted action labels & Fixed rules for all six actions & Thresholds and radii frozen in development \\
Separate development comparison & Five development briefs & Not fitting labels & Policy-level outcome comparison & Sensitivity only \\
Small-sample linear action scoring & Seven fitting briefs & 20 cap-level decision labels & Five of six actions observed & Ridge penalty by held-out target folds \\
Cold-start search & Shared controller development & No initializer labels & Same numerical controller & Target-independent geometry draw \\
Frozen inverse & Shared controller development & Eight response labels per task & Same numerical controller & Frozen inverse ridge fit \\
Forward surrogate & Shared controller development & 48 response labels per task & Same numerical controller & Frozen quadratic ridge fit \\
\bottomrule
\end{tabular}
\par\smallskip
\begin{minipage}{0.97\linewidth}\footnotesize
Response labels are numerical evaluations of geometries, not independent
inverse-design briefs. The matched policies share the catalog and inverse
initializers. The 48 surrogate labels per task include the eight shared
response labels. Coordinate search was absent from selector training.
Supplementary Section~S2 gives the development sensitivity outcomes.
\end{minipage}
\end{table}

In development the controller verified eight of 12 targets under each cap,
and prescribed replays recovered two of the four misses at each cap. The
controller verified all four development linkages under the lower cap.
On a separate set of five development targets, the higher-cap counts were
one for each agent, three for the controller, two for the learned action selector
and three for the frozen forward surrogate. For a sensitivity calculation
we added the observed decision time for each agent, 3.579\,s with diagnostics
and 12.491\,s with diagnostics masked, to the fixed successful replay paths
for each decision. Each charge comes from a single observation. Both
recoveries at each cap remained affordable with the first charge, and
neither with the second. The calculation holds the actions and
affordability decisions fixed and gives no estimate of actual agent yield.

\FloatBarrier
\section{Held-out outcomes by family, route and action}

Table~\ref{tab:multi-intervals} expands the article's paired comparison
by configuration and regime. The live agent shown diagnostics shared
17 higher-cap passes with each incumbent, on different sets of targets.
Gemini 4 Neon rose from 7 to a joint best of 38 with the cutoff suspended.
Section~\ref{sec:si-abstention} gives the abstention sensitivities.

\paragraph{Live masking contrast by task.}
The descriptive higher-cap score intervals for airfoils, rib cells and
linkages were \([+28.5,+77.4]\), \([-15.5,+25.8]\) and
\([-16.1,+16.1]\) points, respectively. The nine masked-only lower-cap
passes coincided with seven aware overruns and two absent aware designs.

\begin{table}[!htbp]
\centering
\scriptsize
\setlength{\tabcolsep}{3pt}
\renewcommand{\arraystretch}{0.94}
\caption{Higher-cap paired contrasts and secondary statistics for all six configurations and both regimes}
\label{tab:multi-intervals}
\begin{tabular}{@{}llrrrrrr@{}}
\toprule
Regime & Comparator & Win/loss & Gain & Simultaneous 95\% & Paired 95\% score & Exact \(p\) & Holm \(p\) \\
\midrule
\multicolumn{8}{@{}l}{\textbf{GPT-6.1-Sol (high)}} \\
Strict & Masked agent & 15/2 & +21.7 & $[-6.8,+45.6]$ & $[+8.59,+34.44]$ & 0.00235 & 0.0047 \\
 & Numerical controller & 1/14 & -21.7 & $[-43.8,+4.5]$ & $[-32.67,-9.53]$ & 0.000977 & 0.00293 \\
 & Learned selector & 1/12 & -18.3 & $[-40.0,+6.6]$ & $[-28.97,-6.86]$ & 0.003418 & 0.0047 \\
Suspended & Masked agent & 21/2 & +31.7 & $[+0.4,+56.2]$ & $[+17.10,+44.07]$ & \(6.60\times10^{-5}\) & 0.000198 \\
 & Numerical controller & 6/0 & +10.0 & $[-6.9,+27.3]$ & $[+1.78,+17.88]$ & 0.03125 & 0.03125 \\
 & Learned selector & 8/0 & +13.3 & $[-5.4,+31.7]$ & $[+4.11,+22.00]$ & 0.007812 & 0.015625 \\
\addlinespace[2pt]
\multicolumn{8}{@{}l}{\textbf{GPT-6-Astra (medium)}} \\
Strict & Masked agent & 22/3 & +31.7 & $[-1.2,+57.6]$ & $[+16.30,+44.73]$ & 0.000157 & 0.00047 \\
 & Numerical controller & 6/0 & +10.0 & $[-6.9,+27.3]$ & $[+1.78,+17.88]$ & 0.03125 & 0.03125 \\
 & Learned selector & 8/0 & +13.3 & $[-5.4,+31.7]$ & $[+4.11,+22.00]$ & 0.007812 & 0.015625 \\
Suspended & Masked agent & 22/3 & +31.7 & $[-1.2,+57.6]$ & $[+16.30,+44.72]$ & 0.000157 & 0.00047 \\
 & Numerical controller & 7/0 & +11.7 & $[-6.2,+29.5]$ & $[+2.92,+20.00]$ & 0.015625 & 0.015625 \\
 & Learned selector & 9/0 & +15.0 & $[-4.6,+33.9]$ & $[+5.33,+24.03]$ & 0.003906 & 0.007812 \\
\addlinespace[2pt]
\multicolumn{8}{@{}l}{\textbf{Claude Opus 5.5 (high)}} \\
Strict & Masked agent & 15/2 & +21.7 & $[-6.8,+45.6]$ & $[+8.76,+34.44]$ & 0.00235 & 0.0047 \\
 & Numerical controller & 0/15 & -25.0 & $[-45.7,-1.3]$ & $[-35.59,-13.23]$ & \(6.10\times10^{-5}\) & 0.000183 \\
 & Learned selector & 2/15 & -21.7 & $[-45.6,+6.8]$ & $[-33.55,-8.64]$ & 0.00235 & 0.0047 \\
Suspended & Masked agent & 9/1 & +13.3 & $[-9.4,+33.9]$ & $[+3.02,+23.00]$ & 0.021484 & 0.064453 \\
 & Numerical controller & 3/2 & +1.7 & $[-16.5,+19.6]$ & $[-6.12,+9.39]$ & 1 & 1 \\
 & Learned selector & 5/2 & +5.0 & $[-15.6,+24.8]$ & $[-3.98,+13.77]$ & 0.453125 & 0.90625 \\
\addlinespace[2pt]
\multicolumn{8}{@{}l}{\textbf{Claude Sonnet 5.5 (high)}} \\
Strict & Masked agent & 17/1 & +26.7 & $[-1.2,+49.3]$ & $[+13.76,+39.41]$ & 0.000145 & 0.000435 \\
 & Numerical controller & 0/13 & -21.7 & $[-41.9,+0.8]$ & $[-31.83,-10.50]$ & 0.000244 & 0.000488 \\
 & Learned selector & 2/13 & -18.3 & $[-41.8,+8.9]$ & $[-29.79,-5.93]$ & 0.007385 & 0.007385 \\
Suspended & Masked agent & 27/0 & +45.0 & $[+16.5,+65.9]$ & $[+31.05,+57.06]$ & \(1.49\times10^{-8}\) & \(4.47\times10^{-8}\) \\
 & Numerical controller & 3/3 & 0.0 & $[-19.4,+19.4]$ & $[-8.38,+8.38]$ & 1 & 1 \\
 & Learned selector & 5/3 & +3.3 & $[-18.5,+24.6]$ & $[-6.21,+12.72]$ & 0.726562 & 1 \\
\addlinespace[2pt]
\multicolumn{8}{@{}l}{\textbf{Gemini 4 Hydrogen (medium)}} \\
Strict & Masked agent & 7/1 & +10.0 & $[-11.0,+29.5]$ & $[+0.18,+20.86]$ & 0.070312 & 0.070312 \\
 & Numerical controller & 0/22 & -36.7 & $[-57.9,-9.8]$ & $[-48.29,-23.34]$ & \(4.77\times10^{-7}\) & \(1.43\times10^{-6}\) \\
 & Learned selector & 0/20 & -33.3 & $[-54.6,-7.2]$ & $[-44.92,-20.43]$ & \(1.91\times10^{-6}\) & \(3.81\times10^{-6}\) \\
Suspended & Masked agent & 18/3 & +25.0 & $[-6.2,+50.8]$ & $[+10.59,+37.74]$ & 0.00149 & 0.00447 \\
 & Numerical controller & 4/1 & +5.0 & $[-12.8,+22.4]$ & $[-2.76,+12.59]$ & 0.375 & 0.375 \\
 & Learned selector & 6/1 & +8.3 & $[-11.7,+27.3]$ & $[-0.57,+16.88]$ & 0.125 & 0.25 \\
\addlinespace[2pt]
\multicolumn{8}{@{}l}{\textbf{Gemini 4 Neon (low)}} \\
Strict & Masked agent & 7/2 & +8.3 & $[-14.3,+29.5]$ & $[-1.95,+19.28]$ & 0.179688 & 0.179688 \\
 & Numerical controller & 0/24 & -40.0 & $[-61.2,-12.4]$ & $[-51.82,-26.38]$ & \(1.19\times10^{-7}\) & \(3.58\times10^{-7}\) \\
 & Learned selector & 0/22 & -36.7 & $[-57.9,-9.8]$ & $[-48.51,-23.42]$ & \(4.77\times10^{-7}\) & \(9.54\times10^{-7}\) \\
Suspended & Masked agent & 20/2 & +30.0 & $[-0.9,+54.5]$ & $[+15.65,+42.30]$ & 0.000121 & 0.000363 \\
 & Numerical controller & 7/0 & +11.7 & $[-6.2,+29.5]$ & $[+2.92,+20.00]$ & 0.015625 & 0.015625 \\
 & Learned selector & 9/0 & +15.0 & $[-4.6,+33.9]$ & $[+5.33,+24.03]$ & 0.003906 & 0.007812 \\
\bottomrule
\end{tabular}
\par\smallskip
\begin{minipage}{0.97\linewidth}\footnotesize
Win/loss gives aware-only and comparator-only verified counts. Gain and
intervals are per 100 targets. Kullback--Leibler intervals and Holm
adjustments each cover the three contrasts within the same configuration
and regime. Paired Newcombe--Wilson intervals are nominal. Exact tests
are two-sided McNemar tests. All rows use the same 60 targets. Strict
is live for GPT-6.1-Sol and reconstructed for the other five configurations.
When the cutoff is suspended, the incumbent outcomes are their strict-cap
reference outcomes, not a matched-time comparison.
\end{minipage}
\end{table}

Table~\ref{tab:diagnostic-ablation} gives the family and start-source comparisons.
At the higher cap the aware-minus-masked estimate was \(+10.0\) per 100 on the 30
catalog-first targets and \(+33.3\) on the 30 inverse-fit-first targets. At the
lower cap the analogous sample differences were \(-20.0\) and \(-3.3\). The groups
contain different targets, so these differences do not estimate within-target
sensitivity to initial order.

\begin{table}[!htbp]
\centering
\small
\setlength{\tabcolsep}{4pt}
\caption{Handoffs with forward diagnostics exposed or masked}
\label{tab:diagnostic-ablation}
\begin{tabular}{lrrrrrr}
\toprule
Scope & Lower aware & Lower masked & Gain & Higher aware & Higher masked & Gain \\
\midrule
All targets & 2/60 & 9/60 & -11.7 & 18/60 & 5/60 & +21.7 \\
Airfoil & 2/20 & 7/20 & -25.0 & 16/20 & 4/20 & +60.0 \\
Rib cell & 0/20 & 2/20 & -10.0 & 2/20 & 1/20 & +5.0 \\
Four-bar & 0/20 & 0/20 & 0.0 & 0/20 & 0/20 & 0.0 \\
Forward-biased camber & 1/10 & 3/10 & -20.0 & 7/10 & 3/10 & +40.0 \\
Aft-biased camber & 1/10 & 4/10 & -30.0 & 9/10 & 1/10 & +80.0 \\
Axial-dominant ribs & 0/10 & 1/10 & -10.0 & 2/10 & 0/10 & +20.0 \\
Diagonal-dominant ribs & 0/10 & 1/10 & -10.0 & 0/10 & 1/10 & -10.0 \\
Short crank & 0/10 & 0/10 & 0.0 & 0/10 & 0/10 & 0.0 \\
Long crank & 0/10 & 0/10 & 0.0 & 0/10 & 0/10 & 0.0 \\
Catalog first & 1/30 & 7/30 & -20.0 & 7/30 & 4/30 & +10.0 \\
Inverse fit first & 1/30 & 2/30 & -3.3 & 11/30 & 1/30 & +33.3 \\
\bottomrule
\end{tabular}
\par\smallskip
\begin{minipage}{0.97\linewidth}\footnotesize Gain is the aware-minus-masked difference per 100 targets. The lower cap and all subgroup contrasts are descriptive. Both caps use the same targets. The starting-geometry rows use the common primary source across targets.\end{minipage}
\end{table}

\begin{samepage}
Table~\ref{tab:recoverability} counts same-start recoveries by route. At the
higher cap, five of the nine recovered targets passed only the restart replay,
two passed both restart and a matched alternative, one passed both replay actions,
and one passed only a matched alternative. Across routes, restart
recovered eight targets, small repair recovered one and other policies
recovered three. Each eligible
alternative was tested, and a target recovered by more than one route
counted once in the total.
\end{samepage}

\begin{table}[!htbp]
\centering
\small
\setlength{\tabcolsep}{4pt}
\caption{Observed same-start recoveries of numerical-controller misses}
\label{tab:recoverability}
\begin{tabular}{llrrrrrrr}
\toprule
Cap & Scope & Misses & Rec./miss & Rec./all & Restart & Repair & Matched & Untested \\
\midrule
Lower & All targets & 29 & 3/29 & 3/60 & 3 & 0 & 3 & 0 \\
Lower & Airfoil & 1 & 1/1 & 1/20 & 1 & 0 & 1 & 0 \\
Lower & Rib cell & 18 & 2/18 & 2/20 & 2 & 0 & 2 & 0 \\
Lower & Four-bar & 10 & 0/10 & 0/20 & 0 & 0 & 0 & 0 \\
Higher & All targets & 29 & 9/29 & 9/60 & 8 & 1 & 3 & 0 \\
Higher & Airfoil & 1 & 1/1 & 1/20 & 1 & 0 & 1 & 0 \\
Higher & Rib cell & 19 & 3/19 & 3/20 & 2 & 0 & 2 & 0 \\
Higher & Four-bar & 9 & 5/9 & 5/20 & 5 & 1 & 0 & 0 \\
\bottomrule
\end{tabular}
\par\smallskip
\begin{minipage}{0.97\linewidth}\footnotesize Every accepted target had an independently passing witness. Recovery requires a verified handoff on the same target from the same start at the same cap. The last four columns count targets recovered by each replay action, targets recovered by another matched policy and untested branches among misses. Recovery groups overlap. The action-specific denominator is all numerical misses in that row.\end{minipage}
\end{table}

\FloatBarrier

\begin{figure}[!htbp]
\centering
\includegraphics[width=\linewidth]{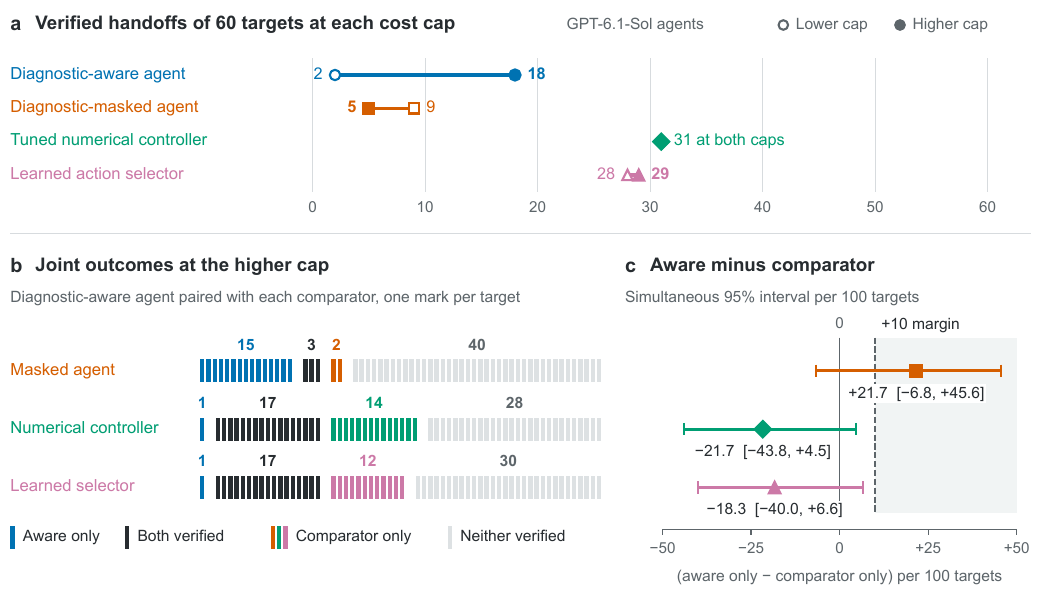}
\caption{For GPT-6.1-Sol, higher-cap bounds exclude the prespecified gain over either incumbent.
(a) Open and filled marks give yields under the lower and higher caps, respectively.
Lower-cap comparisons are descriptive. (b) Each mark counts one target in a paired
higher-cap outcome. (c) The prespecified higher-cap differences are aware minus
comparator per 100 targets, with simultaneous 95\% intervals. The solid vertical
line marks zero. The dashed line marks the prespecified gain of \(+10\) handoffs
per 100.}
\label{fig:paired}
\end{figure}

\begin{figure}[!htbp]
\centering
\includegraphics[width=\linewidth]{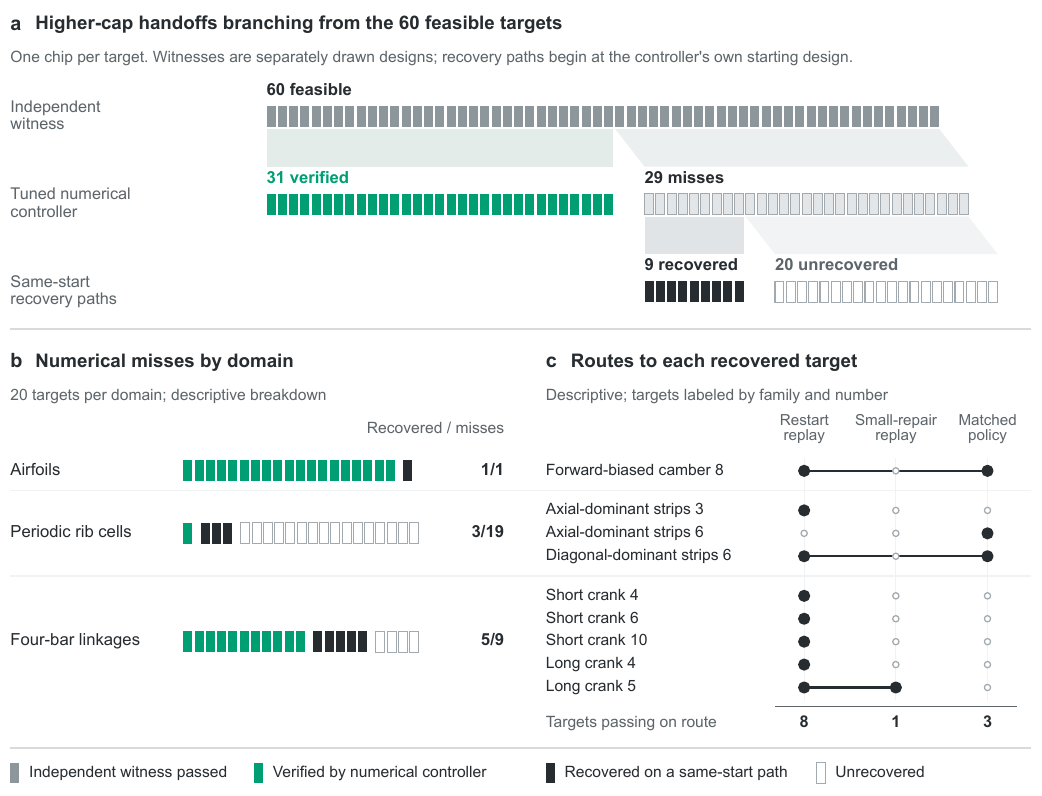}
\caption{Same-start alternatives recovered nine of the numerical controller's
higher-cap misses. (a) Separately drawn,
independently passing witnesses establish attainability for all 60 briefs. The controller
verified 31, and nine of its 29 misses were recovered from the controller's own starting
design at the same cap. (b) Each mark counts one target in its task. (c) Targets are
labeled by family and number within the family. Filled marks identify passing same-start
routes, and multiple routes for a target contribute one recovery. The task and route
breakdowns are descriptive. The adjacent table reports recoveries at both caps.}
\label{fig:recovery}
\end{figure}

Tables~\ref{tab:decisions-lower} and \ref{tab:decisions-higher} pair the
first jointly issued choices that differed in action or repair size. A
separate row covers paths that ended without such a difference. The
evaluator classifies the last shared forward state, which remains hidden
from the masked agent. A reference is visible if it names an available
observation, including a static rule. A withheld diagnostic is marked
masked, an omitted or unavailable reference is marked absent, and a
reference outside the allowed vocabulary is invalid. At the higher cap,
all 17 aware and 16 of 17 masked choices on discordant briefs cited visible
information (Table~\ref{tab:decision-evidence}). A citation does not imply
that an observation caused the action. The main article gives the
live comparison of these routes.

\begin{table}[!htbp]
\centering
\small
\setlength{\tabcolsep}{4pt}
\caption{First action differences among lower-cap discordances}
\label{tab:decisions-lower}
\begin{tabular}{lllllr}
\toprule
Comparator & Winner & Aware action & Comp. action & Residuals & Targets \\
\midrule
Numerical controller & Comparator & No joint divergence & -- & Outside & 5 \\
Numerical controller & Comparator & No joint divergence & -- & Within & 4 \\
Numerical controller & Comparator & Repair & Repair & Outside & 10 \\
Numerical controller & Comparator & Repair & Repair & Within & 3 \\
Numerical controller & Comparator & Repair & Stop & Within & 6 \\
Numerical controller & Comparator & Stop & Repair & Within & 1 \\
Learned action selector & Comparator & No joint divergence & -- & Outside & 3 \\
Learned action selector & Comparator & No joint divergence & -- & Within & 5 \\
Learned action selector & Comparator & Repair & Repair & Outside & 7 \\
Learned action selector & Comparator & Repair & Stop & Outside & 2 \\
Learned action selector & Comparator & Repair & Stop & Within & 9 \\
Diagnostic-masked agent & Aware & Stop & Restart & Within & 2 \\
Diagnostic-masked agent & Comparator & Repair & Restart & Outside & 4 \\
Diagnostic-masked agent & Comparator & Repair & Restart & Within & 3 \\
Diagnostic-masked agent & Comparator & Stop & Restart & Within & 2 \\
\bottomrule
\end{tabular}
\par\smallskip
\begin{minipage}{0.97\linewidth}\footnotesize Discordance means only one policy verified a handoff. The first jointly issued distinct action or parameter choice defines the pair. Residuals are evaluator-assigned using the last shared forward state and grouped by forward tolerance. Residuals remained masked to the masked agent.\end{minipage}
\end{table}

\begin{table}[!htbp]
\centering
\small
\setlength{\tabcolsep}{4pt}
\caption{First action differences among higher-cap discordances}
\label{tab:decisions-higher}
\begin{tabular}{lllllr}
\toprule
Comparator & Winner & Aware action & Comp. action & Residuals & Targets \\
\midrule
Numerical controller & Aware & No joint divergence & -- & Outside & 1 \\
Numerical controller & Comparator & No joint divergence & -- & Outside & 4 \\
Numerical controller & Comparator & Repair & Repair & Outside & 9 \\
Numerical controller & Comparator & Repair & Stop & Within & 1 \\
Learned action selector & Aware & Repair & Stop & Outside & 1 \\
Learned action selector & Comparator & No joint divergence & -- & Outside & 4 \\
Learned action selector & Comparator & Repair & Repair & Outside & 7 \\
Learned action selector & Comparator & Repair & Stop & Within & 1 \\
Diagnostic-masked agent & Aware & Repair & Restart & Outside & 3 \\
Diagnostic-masked agent & Aware & Repair & Restart & Within & 7 \\
Diagnostic-masked agent & Aware & Stop & Restart & Within & 5 \\
Diagnostic-masked agent & Comparator & Repair & Restart & Outside & 1 \\
Diagnostic-masked agent & Comparator & Repair & Restart & Within & 1 \\
\bottomrule
\end{tabular}
\par\smallskip
\begin{minipage}{0.97\linewidth}\footnotesize Discordance means only one policy verified a handoff. The first jointly issued distinct action or parameter choice defines the pair. Residuals are evaluator-assigned using the last shared forward state and grouped by forward tolerance. Residuals remained masked to the masked agent.\end{minipage}
\end{table}

\begin{table}[!htbp]
\centering
\small
\setlength{\tabcolsep}{4pt}
\caption{Evidence references on discordant paired outcomes}
\label{tab:decision-evidence}
\begin{tabular}{lllrrr}
\toprule
Cap & Comparator & Winner & Targets & Aware evidence & Comp. evidence \\
\midrule
Lower & Numerical controller & Comparator & 29 & 20/0/9/0 & 20/0/9/0 \\
Lower & Learned action selector & Comparator & 26 & 18/0/8/0 & 18/0/8/0 \\
Lower & Diagnostic-masked agent & Aware & 2 & 2/0/0/0 & 2/0/0/0 \\
Lower & Diagnostic-masked agent & Comparator & 9 & 9/0/0/0 & 8/0/1/0 \\
Higher & Numerical controller & Aware & 1 & 0/0/1/0 & 0/0/1/0 \\
Higher & Numerical controller & Comparator & 14 & 10/0/4/0 & 10/0/4/0 \\
Higher & Learned action selector & Aware & 1 & 1/0/0/0 & 1/0/0/0 \\
Higher & Learned action selector & Comparator & 12 & 8/0/4/0 & 8/0/4/0 \\
Higher & Diagnostic-masked agent & Aware & 15 & 15/0/0/0 & 14/0/1/0 \\
Higher & Diagnostic-masked agent & Comparator & 2 & 2/0/0/0 & 2/0/0/0 \\
\bottomrule
\end{tabular}
\par\smallskip
\begin{minipage}{0.97\linewidth}\footnotesize Evidence counts are present / masked / absent / invalid. Present denotes a valid reference to an item visible to the policy, including static inputs. Masked denotes a diagnostic field withheld by design. Absent includes no jointly issued divergent choice. Invalid denotes a reference outside the visible packet.\end{minipage}
\end{table}

\begin{figure}[!p]
\centering
\includegraphics[width=\linewidth]{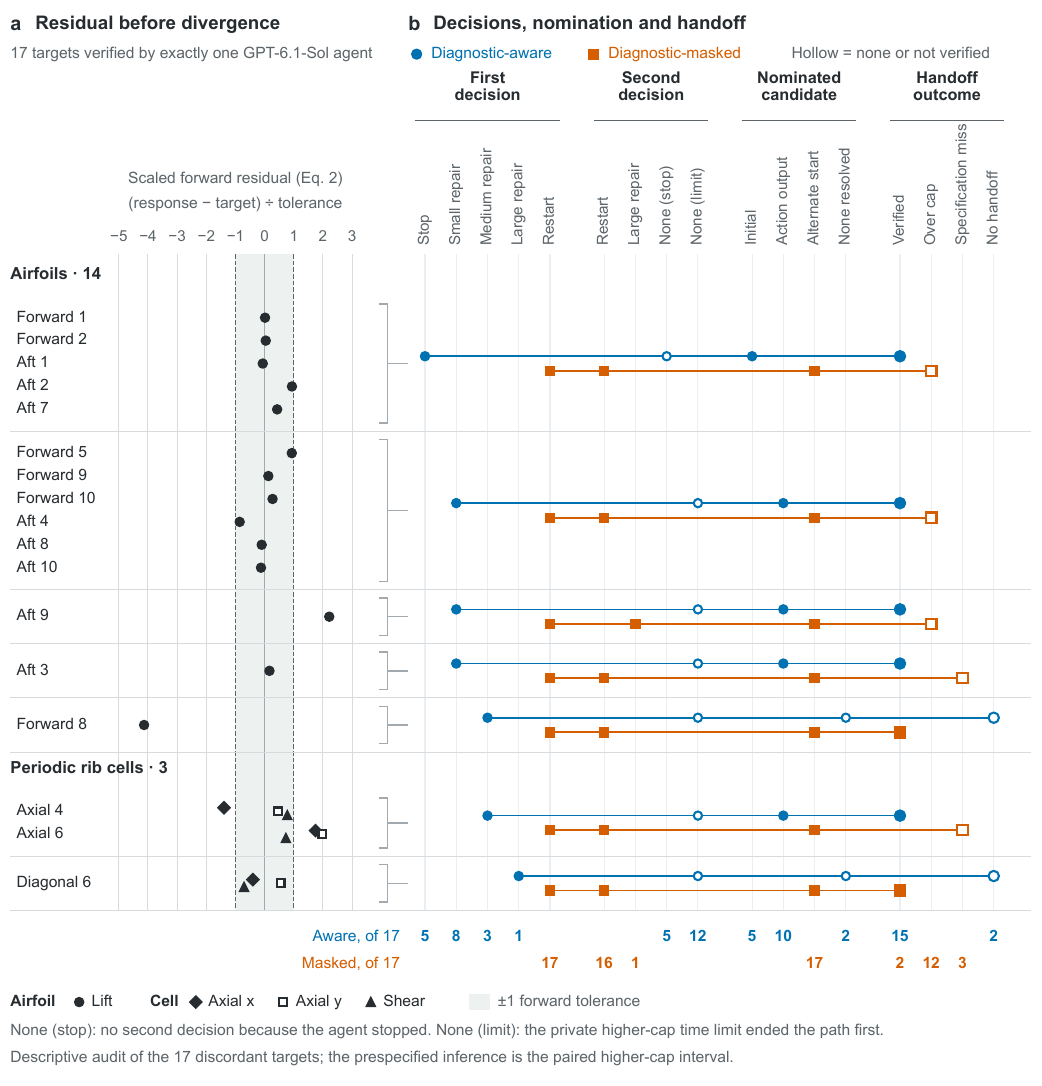}
\caption{Actions on higher-cap targets verified by exactly one GPT-6.1-Sol agent.
(a) For the
last shared forward evaluation before the action difference, each mark gives
the scaled forward residual in Eq.~2 of the main article. The axis shows the
unscaled response error divided by tolerance. The masked agent could not see it.
(b) Brackets group targets by their recorded decision sequences and dispositions.
\emph{Specification miss} denotes rejection under the independent
verifier acceptance rule. Hollow marks denote
a miss, no resolved nomination or a second decision that was never issued.
\emph{None (stop)} means the agent stopped, and \emph{None (limit)} means the
private higher-cap limit ended the path. All 17 masked trajectories began with a
restart. The aware agent stopped on five targets and repaired on 12.
Twelve masked handoffs exceeded the cap and three missed the physical brief.
On the two masked-only successes the aware agent chose
\emph{Action output} for its repair. A trial can be nominated only if it yields
an eligible design under the forward rules (Section~\ref{sec:si-decision-inputs}).
The airfoil trial yielded no eligible design (Forward 8). The time limit
prevented evaluation of the rib-cell trial (Diagonal 6). Neither path had
an earlier nomination to carry forward. This descriptive audit covers discordant
outcomes. The prespecified higher-cap inference uses all 60 paired targets.}
\label{fig:decision}
\end{figure}

Figure~\ref{fig:decision} locates action differences among higher-cap runs with
exactly one successful agent.

\section{Fixed-target repeats}
\label{sec:si-fixed-target-repeats}

{\interlinepenalty=10000
Each of six fixed briefs was evaluated five times to assess whether
the main comparison's outcomes recurred. Pairs on the same brief and at
the same deadline were scored as a win, loss or tie. At the higher cap, all masked
airfoil passes were shared with the agent shown diagnostics. Neither agent
won every paired repeat at that cap on any brief. At the lower cap, the
agent shown diagnostics lost all five paired repeats to each incumbent on
two briefs. Table~\ref{tab:anchor-outcomes} gives counts for each brief and cap,
including cells and linkages. The repeat results are descriptive, with each
independent target contributing once to the main comparison.\par}

{\interlinepenalty=10000
For each fixed target and cap, a policy submitted the same geometry in every repeat
that produced a submission, even when timing, actions or verified outcomes
varied. Some repeats produced no submission. A policy could submit different
geometries at the two caps. Table~\ref{tab:anchor-variation} gives the
variation across the six fixed briefs.\par}

\begin{table}[!htbp]
\centering
\small
\setlength{\tabcolsep}{4pt}
\caption{Within-target variation in actions and nominations}
\label{tab:anchor-variation}
\begin{tabular}{llrrrr}
\toprule
Target family & Cap & Aware & Masked & Numerical & Learned \\
\midrule
Forward-biased camber & Lower & 1/1 & 1/1 & 1/1 & 1/1 \\
Forward-biased camber & Higher & 1/1 & 2/1 & 1/1 & 1/1 \\
Aft-biased camber & Lower & 1/1 & 1/1 & 1/1 & 1/1 \\
Aft-biased camber & Higher & 1/1 & 2/1 & 1/1 & 1/1 \\
Axial-dominant ribs & Lower & 2/1 & 1/1 & 1/1 & 1/1 \\
Axial-dominant ribs & Higher & 3/1 & 1/1 & 1/1 & 1/1 \\
Diagonal-dominant ribs & Lower & 2/1 & 1/1 & 1/1 & 1/1 \\
Diagonal-dominant ribs & Higher & 3/1 & 1/1 & 1/1 & 1/1 \\
Short crank & Lower & 2/1 & 1/1 & 1/1 & 1/1 \\
Short crank & Higher & 2/1 & 3/1 & 1/1 & 1/1 \\
Long crank & Lower & 1/1 & 1/1 & 1/1 & 1/1 \\
Long crank & Higher & 1/1 & 2/1 & 1/1 & 1/1 \\
\bottomrule
\end{tabular}
\par\smallskip
\begin{minipage}{0.97\linewidth}\footnotesize Each cell gives the number of distinct action sequences / distinct submitted geometries. The geometry count includes only repeats that produced a submission. Values can stay fixed while the cost qualification changes.\end{minipage}
\end{table}

\begin{table}[!htbp]
\centering
\small
\setlength{\tabcolsep}{4pt}
\caption{Verified handoffs at fixed targets}
\label{tab:anchor-outcomes}
\begin{tabular}{llrrrrrrr}
\toprule
Target family & Cap & Aware & Masked & Num. & Learned & vs. num. & vs. learned & vs. mask \\
\midrule
Forward-biased camber & Lower & 4/5 & 1/5 & 5/5 & 5/5 & 0/1/4 & 0/1/4 & 3/0/2 \\
Forward-biased camber & Higher & 5/5 & 2/5 & 5/5 & 5/5 & 0/0/5 & 0/0/5 & 3/0/2 \\
Aft-biased camber & Lower & 0/5 & 2/5 & 5/5 & 5/5 & 0/5/0 & 0/5/0 & 0/2/3 \\
Aft-biased camber & Higher & 5/5 & 1/5 & 5/5 & 5/5 & 0/0/5 & 0/0/5 & 4/0/1 \\
Axial-dominant ribs & Lower & 0/5 & 0/5 & 0/5 & 0/5 & 0/0/5 & 0/0/5 & 0/0/5 \\
Axial-dominant ribs & Higher & 0/5 & 0/5 & 0/5 & 0/5 & 0/0/5 & 0/0/5 & 0/0/5 \\
Diagonal-dominant ribs & Lower & 0/5 & 0/5 & 0/5 & 0/5 & 0/0/5 & 0/0/5 & 0/0/5 \\
Diagonal-dominant ribs & Higher & 0/5 & 0/5 & 0/5 & 0/5 & 0/0/5 & 0/0/5 & 0/0/5 \\
Short crank & Lower & 0/5 & 0/5 & 5/5 & 5/5 & 0/5/0 & 0/5/0 & 0/0/5 \\
Short crank & Higher & 2/5 & 0/5 & 5/5 & 5/5 & 0/3/2 & 0/3/2 & 2/0/3 \\
Long crank & Lower & 0/5 & 0/5 & 0/5 & 0/5 & 0/0/5 & 0/0/5 & 0/0/5 \\
Long crank & Higher & 0/5 & 0/5 & 0/5 & 0/5 & 0/0/5 & 0/0/5 & 0/0/5 \\
\bottomrule
\end{tabular}
\par\smallskip
\begin{minipage}{0.97\linewidth}\footnotesize Aware and Masked denote the agents with diagnostics shown and hidden. Num. is the numerical controller and Learned is the learned action selector. Policy columns give verified passes out of five repeats. Contrasts give aware wins / losses / ties at each target (mask denotes Masked). Repeat outcomes are descriptive.\end{minipage}
\end{table}

\section{Deployment costs}

{\interlinepenalty=10000
Table~\ref{tab:deployment} adds machine preparation per target to mean deployment
time at both caps. The workload of 60 is the observed target count.
The larger workloads (528, 780, 816 and 1,110) are hypothetical. They
are the smallest balanced target counts for the respective power criteria.
The diagnostic scenarios assume aware-only and comparator-only probabilities
of \((0.15,0.05)\) or \((0.20,0.10)\) and a zero margin. Their workloads,
528 and 780, target at least 80\% power for one diagnostic bound. The
incumbent scenarios use \((0.25,0.05)\) or \((0.30,0.10)\) and a 0.10 margin.
Their workloads, 816 and 1,110, target at least 90\% power per incumbent
bound, which implies at least 80\% power to clear both incumbent margins
under a union bound, without assuming independence. The workloads
illustrate the dilution of preparation time, not yields measured at
larger workloads. The forward surrogate ranks initial geometries and, like
the other references, deploys without live model calls. Every workflow is
charged 0.379\,s for shared development labels except cold-start classical
search, which uses no labels. The learned action selector is also charged
0.006\,s for fitting. The forward-surrogate workflow is charged an additional
7.799\,s, comprising 5.153\,s to specify the surrogate with GPT-6-Astra
at low reasoning effort, 2.528\,s for additional labels and 0.118\,s for
fitting. These operations and the shared labels account for 8.178\,s of
the 8.926\,s elapsed, and only that time is charged. Incremental fees were
zero, and human effort was unmeasured.\par}

\begin{table}[!htbp]
\centering
\small
\setlength{\tabcolsep}{3.2pt}
\caption{Verified yield and charged time across deployment workflows}
\label{tab:deployment}
\begin{tabular}{@{}llrrrrrrrr@{}}
\toprule
Cap & Policy & Yield & Median & Q1--Q3 & 60 & 528 & 780 & 816 & 1110 \\
\midrule
Lower & Diagnostic-aware agent & 2/60 & 9.839 & 7.542--15.952 & 11.659 & 11.654 & 11.653 & 11.653 & 11.653 \\
Lower & Diagnostic-masked agent & 9/60 & 5.809 & 5.225--7.116 & 8.695 & 8.690 & 8.689 & 8.689 & 8.689 \\
Lower & Numerical controller & 31/60 & 0.022 & 0.014--0.434 & 0.237 & 0.232 & 0.231 & 0.231 & 0.231 \\
Lower & Learned action selector & 28/60 & 0.021 & 0.013--0.203 & 0.138 & 0.133 & 0.132 & 0.132 & 0.132 \\
Lower & Cold-start classical search & 14/60 & 0.049 & 0.013--0.438 & 0.240 & 0.240 & 0.240 & 0.240 & 0.240 \\
Lower & Frozen inverse initialization & 39/60 & 0.021 & 0.013--0.429 & 0.229 & 0.224 & 0.224 & 0.224 & 0.223 \\
Lower & Forward-surrogate initialization & 19/60 & 0.045 & 0.013--0.430 & 0.366 & 0.245 & 0.240 & 0.240 & 0.237 \\
Higher & Diagnostic-aware agent & 18/60 & 12.216 & 9.200--16.801 & 13.235 & 13.229 & 13.229 & 13.229 & 13.229 \\
Higher & Diagnostic-masked agent & 5/60 & 12.688 & 11.210--18.718 & 16.755 & 16.749 & 16.749 & 16.749 & 16.749 \\
Higher & Numerical controller & 31/60 & 0.023 & 0.016--0.613 & 0.279 & 0.273 & 0.273 & 0.273 & 0.273 \\
Higher & Learned action selector & 29/60 & 0.021 & 0.016--0.204 & 0.129 & 0.123 & 0.123 & 0.123 & 0.123 \\
Higher & Cold-start classical search & 18/60 & 0.051 & 0.016--0.482 & 0.274 & 0.274 & 0.274 & 0.274 & 0.274 \\
Higher & Frozen inverse initialization & 37/60 & 0.021 & 0.015--0.483 & 0.265 & 0.259 & 0.259 & 0.259 & 0.259 \\
Higher & Forward-surrogate initialization & 29/60 & 0.047 & 0.017--0.491 & 0.424 & 0.304 & 0.299 & 0.298 & 0.295 \\
\bottomrule
\end{tabular}
\par\smallskip
\begin{minipage}{0.97\linewidth}\footnotesize Times are seconds per target, including failures. Q1--Q3 gives the first to third quartiles. The workload columns add measured machine preparation per target to the mean. The hypothetical workloads 528 and 780 target at least 80\% power for one diagnostic bound. The workloads 816 and 1,110 target at least 90\% per incumbent bound, giving at least 80\% joint power by the union bound (Section~S5). Preparation is charged by its measured components (Section~S5). All three deployment references use the same numerical controller. Both fitted initializers were frozen. Human build and release effort were unavailable. Deployment comparisons are descriptive.\end{minipage}
\end{table}

Episodes with no nomination still incur work. For episodes that reach an
independent check, its cost is charged at the cap being scored.

\subsection{Response time within the end-to-end time caps}

\begin{figure}[!t]
\centering
\includegraphics[width=\linewidth]{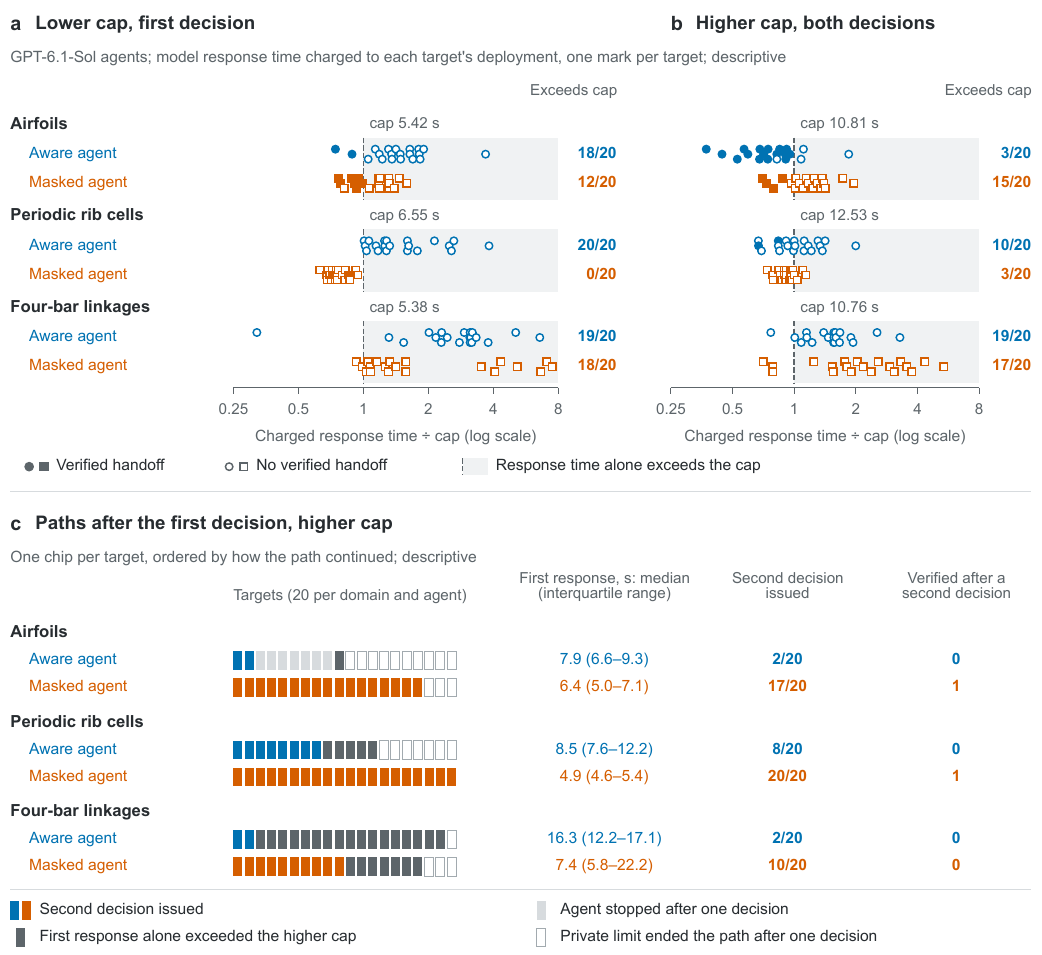}
\caption{GPT-6.1-Sol response time against the cap and paths after the first decision.
(a,b) A mark gives charged response time divided by the cap on a logarithmic scale.
The higher cap includes both decisions when issued. Filled marks show verified
handoffs, and shading indicates response time above the cap. Counts are out of 20
per task and agent. (c) A chip indicates continuation or why the path ended after one
decision. First-response times are medians with the interquartile range in
parentheses, from the 25th to the 75th percentile using inclusive linear
interpolation. All panels are descriptive.}
\label{fig:response-time}
\end{figure}

The post hoc breakdown separates model response time (including client and
transport), mechanics and independent verification for each cap. At the lower cap,
response time alone exceeded the cap on 57 of 60 paths with diagnostics shown
and 30 of 60 with diagnostics hidden. At the higher cap, response time alone
exceeded the cap on 32 aware and 35 masked paths out of 60
(Figure~\ref{fig:response-time}). Both incumbents' total charges stayed below 0.19
of each cap. Two masked successes followed a second decision, one airfoil and one
rib cell. All aware successes followed one decision (Table~\ref{tab:domain-timing}).
The aware agent reached a second decision on 12 of 60 paths and the masked
agent on 47. The observed times, actions, nominations and continuation describe the paths
each policy took. The prespecified paired analysis remains the higher-cap comparison.

On linkages, reply time alone exceeded the 10.76\,s higher cap in
19 of 20 paths with diagnostics shown and 17 of 20 with them hidden.
The median first replies took 16.3 and 7.4\,s, respectively. The latter
does not include the time for a second reply.

The two-step numerical controller took a median 0.023\,s of the
approximately 10.8--12.5\,s higher caps. At those caps it verified 19
airfoils, one rib cell and 11 linkages; the learned selector verified
16, two and 11, respectively. The full-budget, time-matched multi-start
search verified 20 airfoils, two rib cells and 20 linkages. These counts
are distinct from the separate rib-cell audit.

Under the higher cap, the intervals were wholly negative against the
numerical controller for Claude Opus 5.5 and both Google configurations.
Both Google configurations also had negative intervals against the learned
selector. Their comparisons against the controller became positive in
point estimate with the cutoff suspended but included zero. GPT-6-Astra's
exploratory equality tests favored it over both incumbents under the
original reconstructed cap. Its linkage count rose from 16 to 17 without
the cap. Across configurations, aware cutoff-suspended yields were
10--17 of 20 linkages and 2--3 of 20 cells. The live aware agent passed
2 of 5 repeats on a short-crank brief (Section~\ref{sec:si-fixed-target-repeats}).
The article and Table~\ref{tab:multi-intervals} give the overall paired
results. Section~\ref{sec:si-abstention} distinguishes explicit abstentions
from time and reply failures.

Among the full recorded paths for the additional models, Claude Opus 5.5
had 43 invalid replies in 311 requests across both arms, including 43 of
166 masked replies and none of 145 aware replies. No decision failures
were recorded for GPT-6-Astra or Claude Sonnet 5.5. These request counts
include repeated briefs. They are not strict-cap episode rates.
Among the 42 Claude Opus 5.5 targets with no invalid reply in either
recorded trace, the aware and masked agents verified 14 and three under
the strict cap and 27 and 23 with the cutoff suspended. The resulting
paired gains are \(+26.2\) and \(+9.5\) percentage points,
with unadjusted exact \(p=0.00739\) and \(p=0.219\), respectively;
the full suspended-cutoff gain is \(+13.3\). Conditioning on reply
validity can select different targets, so these comparisons are descriptive.

Section~\ref{sec:si-fixed-charge} separates scoring agreement on the
original live choices from agreement when those choices are replaced by
fresh recorded trajectories. Applying the calibrated deadlines to the recorded six-configuration paths
reproduces the reconstructed strict-cap classifications in the main
comparison.

\begin{table}[!htbp]
\centering
\small
\setlength{\tabcolsep}{3pt}
\caption{Agent response time, continuation and verified handoffs by domain}
\label{tab:domain-timing}
\begin{tabular}{lllrrrrrr}
\toprule
& & & & First response & \multicolumn{2}{c}{Response over cap} & \multicolumn{2}{c}{Verified handoffs} \\
\cmidrule(lr){6-7}\cmidrule(lr){8-9}
Domain & Agent & First time (s) & Continued & over high cap & Lower & Higher & Lower & Higher \\
\midrule
Airfoil & Aware & 7.9 (6.6--9.3) & 2 & 1 & 18 & 3 & 2 & 16 \\
 & Masked & 6.4 (5.0--7.1) & 17 & 0 & 12 & 15 & 7 & 4 \\
\addlinespace
Periodic rib cell & Aware & 8.5 (7.6--12.2) & 8 & 5 & 20 & 10 & 0 & 2 \\
 & Masked & 4.9 (4.6--5.4) & 20 & 0 & 0 & 3 & 2 & 1 \\
\addlinespace
Four-bar linkage & Aware & 16.3 (12.2--17.1) & 2 & 17 & 19 & 19 & 0 & 0 \\
 & Masked & 7.4 (5.8--22.2) & 10 & 7 & 18 & 17 & 0 & 0 \\
\bottomrule
\end{tabular}
\par\smallskip
\begin{minipage}{0.97\linewidth}\footnotesize
Counts are out of 20. First time is the median (interquartile range) in seconds,
including failed requests. Continued means a second decision was issued. Overruns
use model decision charges alone, including both decisions at the higher cap when issued.
\end{minipage}
\end{table}

\subsection{Cap, response-time and numerical-search sensitivities}
\label{sec:si-search-sensitivity}

At the measured 0.26--45\,ms solve times, two replies account for more
than 94\% of projected active time under the fixed workload below.

The cap grid rescores the affordable prefix at one to five times each
higher cap. The evaluator retains the original reserves for the next
operation and independent verification. A later nomination can displace
an earlier one, so verified yield need not increase monotonically with
the cap. The first grid points reaching the original controller's 31 handoffs
were \(3.5\times\) for GPT-6.1-Sol, \(1\times\) for GPT-6-Astra,
\(1.75\times\) for Claude Opus 5.5, \(2\times\) for Claude Sonnet 5.5,
\(4\times\) for Gemini 4 Hydrogen and \(3.5\times\) for Gemini 4 Neon.
At \(5\times\), the corresponding counts were 37, 38, 32, 31, 33 and 38.
None reached the 42 verified designs delivered by multi-start search
at the original deadlines. At \(1\times\), the reconstructed
GPT-6.1-Sol count is 16, compared with 18 observed live.

A separate fixed-charge sensitivity for the OpenAI and Anthropic
configurations kept the original longer deadlines. Charging 5.3\,s
per reply reproduced the yields with diagnostics shown and the cutoff
suspended (31--38 of 60), whether the reserve was unchanged or matched to
the assumed reply time. At 5.5\,s none of those configurations reached 31
with either reserve. These scores use the original choices.

The projection holds the workload fixed at two median replies, 7.18
forward evaluations and a check priced at two forward-solve equivalents.
The reply share falls to 10\% at approximately
7.1\,s (GPT-6-Astra), 13.7\,s (Claude Sonnet 5.5), 13.9\,s (GPT-6.1-Sol),
22.1\,s (Claude Opus 5.5), 32.6\,s (Gemini 4 Hydrogen) and 31.1\,s
(Gemini 4 Neon) per forward solve. At a 1\% reply share, the crossovers
for the four OpenAI and Anthropic configurations ranged from roughly
78 to 244\,s per forward solve. These are arithmetic crossovers, not computational
fluid dynamics or finite-element measurements at those solve costs.

The full-budget multi-start search uses the two supplied starts first.
When bounded Gauss--Newton search stalls, it samples legal geometries as
long as time remains for search and verification. It submits the eligible
design with the lowest maximum forward error. The independent verifier
checks only that design. The local search uses secant updates between
fresh probes. It may stop at maximum
scaled error 0.25 for airfoils and linkages or 0.30 for rib cells.
Including preparation, search and independent verification, median charged
time was 0.03, 12.06 and 0.003\,s for airfoils, rib cells and linkages,
respectively.

\subsection{Abstention and repeated restart in the recorded paths}
\label{sec:si-abstention}

An explicit no-design reply differs from a request failure or a handoff
that exhausts the cap. For masked Claude Sonnet 5.5, there were 53
explicit abstentions at each decision index (106 abstaining replies in
total), including 47 targets with an abstention at both indices. In all, 59
targets had at least one abstaining reply. Explicit abstention left no
nomination on 52 targets under the strict cap and 53 with the cutoff
suspended. The aware Sonnet agent also abstained, but neither fallback
changed its verified count. The table distinguishes these target-level
outcomes from repeated restarts and unusable replies among admitted
requests.

\begin{table}[!htbp]
\centering
\small
\caption{Targets without a nomination by abstention, repeated restarts and unusable replies}
\begin{tabular}{@{}llrrr@{}}
\toprule
Model & Regime & \shortstack{No nomination\\by abstention} & \shortstack{Restarted twice\\in record} & Unusable / admitted \\
\midrule
GPT-6.1-Sol & Strict (live) & 0 / 0 & 0 / 39 & 1/72 and 1/107 \\
 & Suspended & 0 / 0 & 0 / 58 & 0/111 and 0/120 \\
GPT-6-Astra & Strict (reconstructed) & 0 / 0 & 0 / 59 & 0/106 and 0/120 \\
 & Suspended & 0 / 0 & 0 / 59 & 0/111 and 0/120 \\
Claude Opus 5.5 & Strict (reconstructed) & 1 / 2 & 0 / 2 & 0/74 and 20/62 \\
 & Suspended & 1 / 2 & 0 / 2 & 0/108 and 33/119 \\
Claude Sonnet 5.5 & Strict (reconstructed) & 3 / 52 & 0 / 31 & 0/87 and 0/108 \\
 & Suspended & 3 / 53 & 0 / 31 & 0/102 and 0/120 \\
Gemini 4 Hydrogen & Strict (reconstructed) & 0 / 0 & 0 / 36 & 0/60 and 19/60 \\
 & Suspended & 0 / 0 & 0 / 36 & 3/106 and 36/120 \\
Gemini 4 Neon & Strict (reconstructed) & 0 / 0 & 0 / 36 & 0/60 and 15/60 \\
 & Suspended & 0 / 0 & 0 / 36 & 0/103 and 30/120 \\
\bottomrule
\end{tabular}
\par\smallskip
\begin{minipage}{0.96\linewidth}\footnotesize
Entries give aware and masked counts, respectively. No nomination by
abstention counts targets left without a higher-cap nomination because
of an explicit abstention, out of 60 per arm. The restart column counts
paths that restarted twice in the full recorded trajectory for each row,
before filtering recorded choices for admission. Figure~\ref{fig:si-abstention}
distinguishes these counts from paths that admitted both restarts. An
immediate second restart does not call the forward solver again.
Unusable replies include the one live masked service failure and are
counted only among admitted requests.
\end{minipage}
\end{table}

\begin{figure}[!tbp]
\centering
\includegraphics[width=\linewidth]{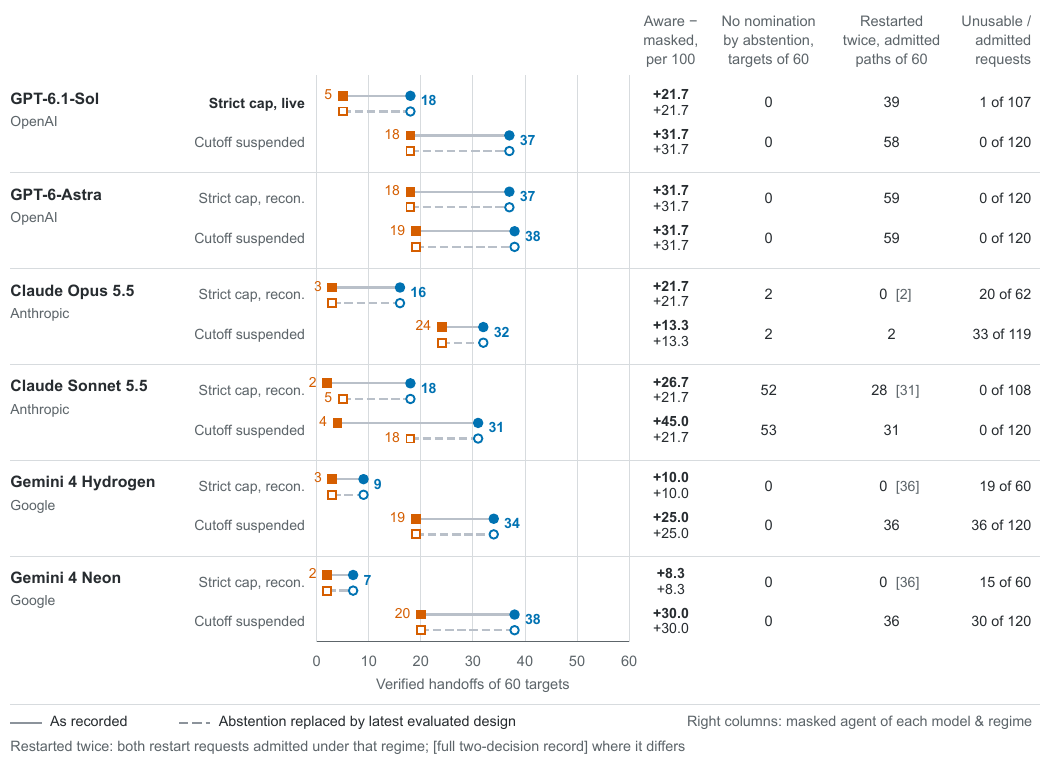}
\caption{Replacing explicit abstentions with the latest evaluated
design reduces Claude Sonnet 5.5's cutoff-suspended diagnostic contrast.
The display covers six configurations from three providers. The
strict GPT-6.1-Sol row is live and the other five are reconstructed.
The fallback leaves the aware scores unchanged. The right-hand columns
count targets with no nomination due to explicit abstention, paths with
both restart requests admitted (each out of 60), and unusable replies
among admitted requests. Brackets show full-record restart counts
when they differ. Neither masked Gemini agent had a second decision
admitted under the strict cap, so both have zero admitted double restarts.
Explicit abstention left masked Claude Sonnet 5.5 without a nomination
on 52 targets under the strict cap and 53 with the cutoff suspended.
In the full record, 59 targets had at least one abstaining reply and
106 replies abstained in total. The live masked GPT-6.1-Sol had one
service failure, not a malformed reply. Masked Claude Opus 5.5 gave
20 unusable replies in 62 strict-cap requests and 33 in 119 requests
with the cutoff suspended.
The residual-ranked fallback is not shown. Neither fallback tests new
choices by the agent.}
\label{fig:si-abstention}
\end{figure}

Table~\ref{tab:abstention-fallback} and Figure~\ref{fig:si-abstention}
compare the recorded and adjusted yields.

\begin{table}[!htbp]
\centering
\footnotesize
\caption{Sensitivity to replacing explicit abstentions in six configurations}
\label{tab:abstention-fallback}
\begin{tabular}{@{}llrrrr@{}}
\toprule
& & & \multicolumn{3}{c}{Masked verified count / aware gain per 100} \\
\cmidrule(lr){4-6}
Model & Regime & Aware & Recorded & Latest fallback & Best fallback \\
\midrule
GPT-6.1-Sol & Strict (live) & 18 & 5 / +21.7 & 5 / +21.7 & 5 / +21.7 \\
 & Suspended & 37 & 18 / +31.7 & 18 / +31.7 & 18 / +31.7 \\
GPT-6-Astra & Strict (reconstructed) & 37 & 18 / +31.7 & 18 / +31.7 & 18 / +31.7 \\
 & Suspended & 38 & 19 / +31.7 & 19 / +31.7 & 19 / +31.7 \\
Claude Opus 5.5 & Strict (reconstructed) & 16 & 3 / +21.7 & 3 / +21.7 & 3 / +21.7 \\
 & Suspended & 32 & 24 / +13.3 & 24 / +13.3 & 24 / +13.3 \\
Claude Sonnet 5.5 & Strict (reconstructed) & 18 & 2 / +26.7 & 5 / +21.7 & 8 / +16.7 \\
 & Suspended & 31 & 4 / +45.0 & 18 / +21.7 & 22 / +15.0 \\
Gemini 4 Hydrogen & Strict (reconstructed) & 9 & 3 / +10.0 & 3 / +10.0 & --- \\
 & Suspended & 34 & 19 / +25.0 & 19 / +25.0 & --- \\
Gemini 4 Neon & Strict (reconstructed) & 7 & 2 / +8.3 & 2 / +8.3 & --- \\
 & Suspended & 38 & 20 / +30.0 & 20 / +30.0 & --- \\
\bottomrule
\end{tabular}
\par\smallskip
\begin{minipage}{0.97\linewidth}\footnotesize
The latest-design fallback covers all six configurations and uses no
diagnostics. The best-design fallback uses the lowest maximum
forward error and so exposes diagnostic information. It was not
evaluated for either Gemini configuration, neither of which had any
explicit abstentions. Both fallbacks keep the actions and evaluated candidates fixed and leave the aware counts
unchanged. A dash denotes a fallback not evaluated.
\end{minipage}
\end{table}

The counterfactual replaces only missing nominations attributable to an
explicit abstention. It keeps the actions and evaluated candidates fixed
and applies the same verifier to the latest evaluated design, or to the
eligible design with the lowest maximum scaled forward error. For strict-cap
rescoring, the recorded charge plus the verification reserve still had to
fit the cap. The residual ranked fallback gives the masked workflow
information it did not have. The scoring rules for non-null handoffs
are the same with and without the fallback and gave identical outcomes
for all 1,438 non-null handoffs in the comparison.

With the cutoff suspended, the masked Claude Sonnet 5.5 agent declined to
submit a design on 53 of 60 targets. Its score rose from 4 to 18 of 60
under the latest-design fallback and to 22 under the residual-ranked
fallback. The corresponding gains were \(+21.7\) and \(+15.0\) per 100,
compared with \(+45.0\) as recorded. The simultaneous adjustment covers
the OpenAI and Anthropic configurations and both timing regimes, the
scope of the residual-ranked fallback. It does not cover the two Google
configurations. This adjustment gave simultaneous intervals of \([-14.0,+51.2]\) and \([-15.7,+41.8]\), compared with
\([+10.5,+69.3]\) as recorded. When the original deadline was applied
to the recorded choices, the masked score rose from two to five and
eight, respectively. Neither fallback changed any other score where
evaluated. No new agent decision was tested.

\subsection{Rib-cell probe resolution and agreement with the verifier}
\label{sec:si-rib-resolution}

The forward-image resolution and probe step were fixed before
sampling. The finer-resolution comparison measures how the predictions
change for the same geometries. All policy searches used the original
forward model. Designs outside forward tolerance remained eligible for
independent checking.

At the shared starts, 77.5\% of axial probes and 87.5\% of diagonal
probes changed no modulus. The finite singular-value ratios for nonzero
matrices ranged from \(1.56\times10^{16}\) to \(1.18\times10^{17}\).
The controller restarted at all nine rank-zero starts after an
unsuccessful local repair. For the 11 nonzero matrices, 10 first repairs
triggered coordinate search at the next decision and one rank-one start
stopped at the first decision (Section~\ref{sec:si-controller-rules}).

At 16 starts the maximum absolute difference between the \(52\times52\)
forward raster and the fine verifier mesh exceeded the 0.010 tolerance.
The verifier meshes had 24 and 42 background elements per side. Their
median response change at the starts was 0.00184. Across both initial
geometries, 84.4\% of the original probes gave zero response change.

\begin{center}
\small
\begin{tabular}{@{}lr@{}}
\toprule
Forward raster and independent mesh at the 20 rib-cell starts & Result \\
\midrule
Probes with no change in any modulus & 66/80 \\
Starts with sensitivity rank zero / one / two / three & 9 / 8 / 3 / 0 \\
Degenerate sensitivity matrices (9 flat rank-zero, 11 finite ratios \(>10^4\)) & 20/20 \\
Median maximum raster-to-fine-mesh discrepancy & 0.0145 \\
Median maximum change between verifier meshes & 0.00184 \\
\bottomrule
\end{tabular}
\end{center}

\begin{figure}[!tbp]
\centering
\includegraphics[width=\linewidth]{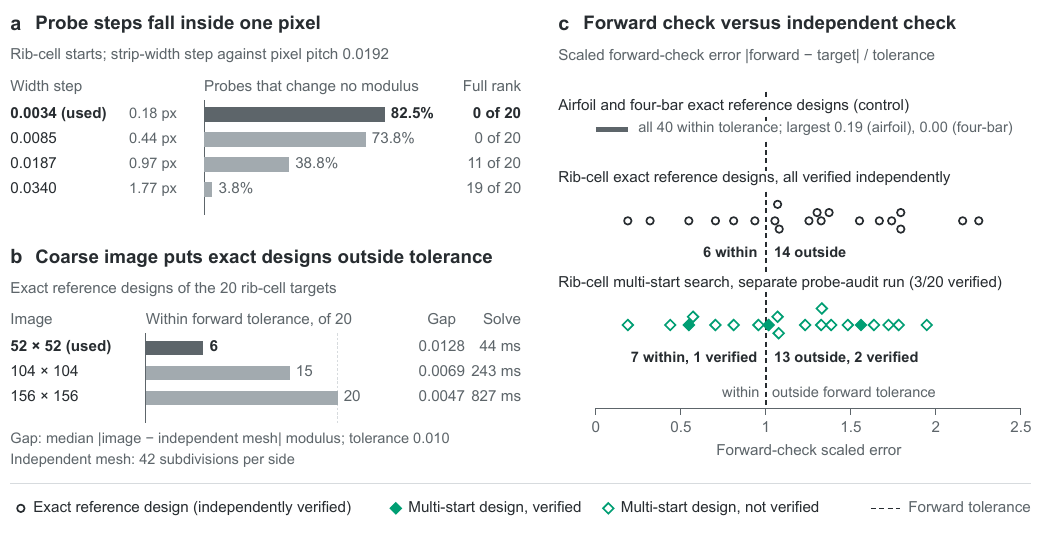}
\caption{The original rib-cell raster missed small width changes and placed
most independently verified witnesses outside forward tolerance. (a) At the
registered step of 0.0034, 66 of 80 probes changed no modulus and none of
20 starts had full-rank sensitivities. At width steps 0.0085, 0.0187 and
0.0340, the analogous full-rank counts were zero, 11 and 19.
(b) At $52\times52$, $104\times104$ and $156\times156$ pixels, the forward
solver placed six, 15, and 20 of 20 witnesses within forward tolerance,
respectively. Median gaps to the independent mesh with 42 subdivisions
per side were 0.0128, 0.0069 and 0.0047, against tolerance 0.010. Mean solve times were 44, 243 and 827\,ms.
(c) The scaled residual is the largest absolute forward error divided by
tolerance. A value at most one meets the forward tolerance. Exceeding
forward tolerance does not bar eligibility or nomination. Reference designs
and final designs from the separate probe-audit search are shown.
The latter verified 3 of 20 cells, including two with forward error
outside tolerance.}
\label{fig:si-rib-resolution}
\end{figure}

Figure~\ref{fig:si-rib-resolution} compares the original probe and raster
resolution with deterministic sensitivities. Larger width steps recovered
full rank on more starts. The original raster placed only six of the 20
independently verified rib-cell designs within forward tolerance. In
contrast, all 40 independently verified airfoil and linkage witnesses were
within forward tolerance. The finer rasters placed more rib-cell references
within tolerance at a higher cost. Exceeding forward tolerance does not bar
eligibility or nomination. No agent or controller in the matched
comparison used either finer raster.

The separate multi-start run used for the rib-cell audit attained 43 of 60
overall and three of 20 rib cells. Six of its seven rib-cell nominations
inside the forward tolerance failed independent verification, while two of
the 13 nominations outside that tolerance passed. This audit run is distinct
from the 42-of-60 time-matched numerical comparison in the main article,
which verified two rib cells. The audit establishes disagreement under the
operational acceptance rule, which does not by itself bound physical error.

\section{Worked airfoil examples}

\subsection{Why the starting section and the repair both passed}
\label{sec:si-airfoil-verification}

The aft-biased airfoil in main-text Figure~1 had a lift target of 0.28645 at
\(3^\circ\) with a tolerance of 0.020. The inverse-fit starting geometry
was predicted to produce 0.28979, a signed scaled excess of \(+0.167\),
with forward convergence and admissibility. Section~\ref{sec:si-decision-inputs}
shows what each agent saw at the first decision. In main-text Figure~1(c), the
numerical controller and learned selector stopped and submitted the start.
The agent shown diagnostics submitted a local repair at normalized radius
0.10, and the masked agent restarted to the catalog geometry. The start
verified at both caps, the repair verified only at the higher cap, and the
catalog geometry missed the independent lift tolerance at both caps
(Table~\ref{tab:worked-airfoil}). Main-text Figure~1(d) shows the guarded lift error
for the verified repair. Its guarded lift error was 0.0019 against the
0.020 tolerance, under the 5.42\,s and 10.81\,s time limits shown in
panel (c).

Panel (b) illustrates the third aft-biased camber brief. The scaled lift
residual shown there is \(+0.17\). The sensitivity ranges shown for camber
(6.2--17.8) and half-thickness (0.21--0.54) were recomputed with the
128-panel solver. The probes follow a first repair attempt. Neither
those probes nor the comparison of observed and predicted repair gains
was visible in the first live request. In panel (e), replies account
for 97.7--99.8\% of the time charged at the longer deadline. The
rib-cell counts in panel (d) are examined in Section~\ref{sec:si-rib-resolution}.

\begin{table}[H]
\centering
\small
\setlength{\tabcolsep}{4pt}
\caption{Independent lift and charged time for the airfoil in main-text Figure~1}
\label{tab:worked-airfoil}
\begin{tabular}{llrrrr}
\toprule
Policy & Design submitted & Fine \(C_L\) & Guarded lift error &
Lower (s) & Higher (s) \\
\midrule
Diagnostics shown & Small repair & 0.28457 & 0.00191 & 8.928 & 8.947 \\
Diagnostics masked & Alternate & 0.23637 & 0.05015 & 4.453 & 10.516 \\
Numerical controller & Starting shape & 0.28791 & 0.00148 & 0.021 & 0.020 \\
Learned action selector & Starting shape & 0.28791 & 0.00148 & 0.021 & 0.020 \\
\bottomrule
\end{tabular}
\par\smallskip
\begin{minipage}{0.97\linewidth}\footnotesize The acceptance error is the absolute
difference from the target at 384 panels plus the absolute lift change from
256 to 384 panels. For the repair those terms are 0.001882 and 0.000025,
respectively. All tabulated quantities are rounded separately. Both incumbents passed at both caps.
The alternate failed the lift requirement at both caps. The repair was
over the lower cap before verification and verified only under the higher cap.
\end{minipage}
\end{table}

\begin{samepage}
\subsection{Separate-cap overruns and rolling-handoff sensitivity}
\label{sec:si-airfoil-overrun}

Final-nomination scoring counts the design nominated for the given
deadline. A later nomination or overrun can displace an earlier pass.
The descriptive rolling-handoff score keeps an earlier verified design
eligible if later work delivers none.

For a held-out airfoil with a lift target of 0.48695, final-nomination
scoring credits the shorter-deadline pass (\(4.28\le 5.42\)\,s) but
not the longer-deadline nomination, which exceeded its cap before
checking (\(21.09>10.81\)\,s). Rolling handoff retains the verified
shorter-deadline design. The late nomination has no independent verdict.

\begin{center}
\small
\begin{tabular}{@{}lrrl@{}}
\toprule
Deadline & Limit (s) & Charged (s) & Independent outcome \\
\midrule
Shorter & 5.42 & 4.28 & Verified, including check time \\
Longer & 10.81 & 21.09 & Not checked \\
\bottomrule
\end{tabular}
\end{center}
Section~\ref{sec:si-staged-cost} gives the admission and scoring rules.
\end{samepage}

\begin{center}
\small
\begin{tabular}{@{}lrrrrl@{}}
\toprule
\multicolumn{6}{@{}l}{\textbf{Rolling-handoff sensitivity on 60 targets}} \\
\addlinespace
Policy & Shorter & Longer & Rolling & Rescued & Rescued by task \\
\midrule
Live aware & 2 & 18 & 18 & 0 & --- \\
Live masked & 9 & 5 & 12 & 7 & 6 airfoils, 1 rib cell \\
Numerical controller & 31 & 31 & 33 & 2 & 1 rib cell, 1 linkage \\
Learned selector & 28 & 29 & 30 & 1 & 1 linkage \\
Frozen learned inverse & 39 & 37 & 41 & 4 & 2 rib cells, 2 linkages \\
Frozen forward surrogate & 19 & 29 & 31 & 2 & 2 linkages \\
Cold-start classical & 14 & 18 & 18 & 0 & --- \\
\bottomrule
\end{tabular}
\end{center}

The rolling rule retains any design verified at the shorter deadline
and lost none of those passes across the seven policies, even when
charging the reserve for the first check. The live agent shown
diagnostics still verified 18 of 60, while the masked agent rose from 5
to 12. The agent shown diagnostics had 10 wins and 4 losses against
the masked agent
(\(+10.0\) percentage points, KL interval \([-17.4,+35.3]\), exact
McNemar \(p=0.180\)). The same agent had 0 wins and 15 losses against
the numerical controller (\(-25.0\) percentage points, KL interval
\([-45.7,-1.3]\), \(p=6.10\times 10^{-5}\)) and 1 win and 13 losses against
the learned selector (\(-20.0\) percentage points, KL interval
\([-41.9,+5.6]\), \(p=0.00183\)). The forward surrogate and learned selector
tied at 29 under final-nomination scoring. With earlier passes retained,
the surrogate verified 31 and the selector 30.

\section{Additional method details}

\subsection{Indexed linkage brief}

The ground span is the unit of length (Table~\ref{tab:linkage-bounds}). The point coordinates are assessed at
\(0^\circ,30^\circ,\ldots,330^\circ\) by their maximum Euclidean error against
prescribed positions. The assembly branch is defined by the planar cross
product of the vector from the moving crank pin to the fixed rocker pivot
with the vector from that same crank pin to the moving coupler--rocker
joint, in that order. Its out-of-plane component is positive, so the second
vector lies counterclockwise from the first by less than \(180^\circ\).
The perpendicular offset is positive counterclockwise from the coupler.
The transmission angle must remain in \([25^\circ,155^\circ]\) throughout
the revolution (Section~\ref{sec:si-independent-mechanics}).

\begin{table}[!htbp]
\centering
\small
\caption{Four-bar design bounds and indexed path tolerance}
\label{tab:linkage-bounds}
\begin{tabular}{ll}
\toprule
Quantity & Allowed range or value \\
\midrule
Ground length & 1 ground span \\
Crank length & \([0.10,0.24]\) ground spans \\
Coupler length & \([0.70,1.10]\) ground spans \\
Rocker length & \([0.55,0.95]\) ground spans \\
Point position along the coupler & \([0.25,0.75]\) of coupler length \\
Perpendicular offset & \([-0.35,0.35]\) ground spans \\
Maximum point error & 0.015 ground spans \\
\bottomrule
\end{tabular}
\end{table}

\subsection{Decision inputs and submitted geometry}
\label{sec:si-decision-inputs}

The diagnostic record links each solver observation to an evaluated
geometry and the brief. This differs from representations for ideation,
simulation setup or identification of conflicting requirements
\citep{jiang2025autotriz,xiao2026dmbimbem,khorshid2018}. The main article
gives the knowledge model and nomination rules. The type description
and worked examples below specify the literal request and reply fields.

\paragraph{Software and replay.}
The public software release (tag \texttt{v1.0.0};
\url{https://github.com/nbbllxx0/Forward-diagnostics}) includes the search solvers, independent
verifiers, scoring and replay code, and the specification of the
diagnostic record. The saved decisions, charged times and independent
verdicts allow replay of the matched comparisons and construction of the
six-configuration displays without contacting a provider. Live replication
requires access at the reasoning settings below. The public model names
were not pinned to backend versions, so they do not specify the exact
models that a provider will serve in a new evaluation.

\paragraph{Model configurations.}
Model requests were issued through vendor command-line clients with tool
execution disabled, including file access, search and browsing.
Reasoning effort was explicitly set. The request interface did not set
temperature, nucleus-sampling probability or an output-token limit. The
recorded model names identify the tested aliases. No separately versioned
provider snapshot was recorded.

\begin{center}
\small
\begin{tabular}{@{}llll@{}}
\toprule
Model alias & Provider & Reasoning effort & Request timeout \\
\midrule
GPT-6.1-Sol & OpenAI & High & 60\,s live, 120\,s for fresh traces \\
GPT-6-Astra & OpenAI & Medium & 120\,s \\
Claude Opus 5.5 & Anthropic & High & 120\,s \\
Claude Sonnet 5.5 & Anthropic & High & 120\,s \\
Gemini 4 Hydrogen & Google & Medium & 120\,s \\
Gemini 4 Neon & Google & Low & 120\,s \\
\bottomrule
\end{tabular}
\end{center}

\paragraph{Request and response shapes.}
The prompt contains instructions and the JavaScript Object Notation (JSON)
object described below.
The listing is a type description, not an additional observation available
to a model. All outer fields are present in the study. The masked input
omits the six diagnostic fields, and the exposed input omits probes and
agreement when unavailable. The candidate-keyed maps contain only the
recorded entries, and a signed residual is given only for a usable forward
response.

{\small
\begin{verbatim}
Request object
  schema: "inverse-repair/2"
  task: "airfoil" | "cell" | "linkage"
  target: number[]
  public_checkpoint_cap: number (minutes)
  decision_index: integer (1 or 2)
  coordinates: string[]
  bounds: [number[] (lower), number[] (upper)]
  rules: object (task-specific fixed assumptions and limits)
  action_menu: {action: string (precondition), ...}
  nomination_choices: {candidate_id: string, action_result: string, null: string}
  geometries: {id: string, coordinates: number[], provenance: string}[]
  normalized_repair_radii: {repair_small: number, repair_medium: number,
    repair_large: number, repair_derivative_free: number}
  observations: {
    rules: object, target: number[], <geometry id>: number[], ...
    forward?: {<evaluated id>: number[] | null, ...}
    residual?: {<evaluated id>: number[], ...}
    convergence?: {<evaluated id>: boolean, ...}
    admissibility?: {<evaluated id>: boolean, ...}
    probes?: {coordinate: integer, normalized_step: number,
              scaled_derivative: number[] | null}[]
    agreement?: {agreement: number | null, condition: number | null,
                 accepted: boolean}
  }

Fields of rules by task (same object in observations)
  airfoil: unit, coefficient_units, shape, interior_thickness,
           thickness_chord, incidence_degrees, flow, applicability,
           load, lift_tolerance
  cell: unit, width_units, shape, solid_fraction_max, material,
        base_E, poisson, load, property_tolerance
  linkage: unit, branch, coordinate_units, offset_direction,
           index_angles_degrees, path_tolerance, full_cycle,
           transmission_angle_degrees

Response JSON Schema
{
  "type": "object",
  "properties": {
    "action": {"type": "string", "enum": ["repair_small", "repair_medium",
      "repair_large", "repair_derivative_free", "restart", "stop"]},
    "nominate": {"type": ["string", "null"]},
    "evidence": {"type": ["string", "null"]}
  },
  "required": ["action", "nominate", "evidence"],
  "additionalProperties": false
}
\end{verbatim}
}

The evaluator checks eligibility before accepting a named nomination. A
restart activates the alternate after its first evaluation. Local repair
can designate a trial for submission without advancing to it. Coordinate
search designates its best eligible trial. An invalid reply, service
failure or timeout adds no action or nomination, but the time spent on
the request is charged. A stop can retain, replace or withdraw an
evaluated nomination but cannot nominate an action output. Evidence
strings are assessed against the observations visible in the current request.

\paragraph{First decision for the airfoil in main-text Figure~1.}
Both agents received the same brief, geometries and action choices.
Only the agent shown diagnostics received the four forward observations
listed below. The complete issued request pair appears in the companion
supplementary data and repository, under
Traced airfoil requests (first decision, aware and masked). Each request
preserves the exact serialized prompt as sent.
The following instructions define the choice and submission
rule for both agents.
{\small
\begin{verbatim}
Choose one action from the fixed engineering menu. Before the action
executes, nominate a previously forward-evaluated candidate by local ID,
use action_result for the designated output of the selected action, or
use null for no handoff. Use one visible observation ID as evidence or
use null. Return only the fixed JSON response. The harness executes the
action and resolves the nomination. Use only the engineering packet.
\end{verbatim}
}

\noindent\textbf{Shared brief and menu.}
At the first decision the serialized public cap was 0.0903\,min
(5.42\,s), matching the minute unit in the request schema above.
The task was airfoil design with target \(C_L^*=0.286455\) at
\(3^\circ\), dimensionless sectional lift tolerance 0.020 and a 1\,m chord.
The model was two-dimensional incompressible inviscid potential flow with a
Kutta condition, applicable to attached flow at the specified incidence.
The shape used \(\sqrt{x}(1-x)\) times cubic Bernstein camber plus or minus
half-thickness. The coordinate order was \(m_0,\ldots,m_3,t_0,\ldots,t_3\).
Dimensionless camber coefficients lay in \([-0.06,0.12]\) and half-thickness
coefficients in \([0.10,0.25]\), with strictly positive interior thickness and
a thickness-to-chord ratio in \([0.09,0.16]\).

The small, medium and large local repairs required an evaluated current
geometry and used normalized radii of 0.10, 0.22 and 0.40, respectively.
Coordinate search also required an evaluated current geometry and used a
step of 0.10. Restart used the supplied alternate and charged its first
evaluation. Stop ended decisions with an evaluated geometry or no handoff.
The agent could submit a previously evaluated geometry, choose the designated
output of the action awaiting evaluation, or choose no handoff. Choosing no
handoff cleared any earlier commitment.

\noindent\textbf{Shared geometry observations.}
The first row of each pair gives the camber coefficients and the second the
half-thickness coefficients, in Bernstein order. The request assigned the
first candidate identifier to the inverse-fit start and the second candidate
identifier to the catalog alternate (shown literally in the verbatim
replies below).
{\small
\[
\begin{array}{@{}r@{\quad}r@{\quad}r@{\quad}r@{}}
\multicolumn{4}{@{}l}{\mbox{Inverse-fit start}}\\
-0.02514 & -0.00331 & -0.01087 & -0.02395\\
0.21270 & 0.15238 & 0.14182 & 0.17876\\[2pt]
\multicolumn{4}{@{}l}{\mbox{Catalog alternate}}\\
-0.03931 & -0.01297 & -0.00707 & -0.04334\\
0.24513 & 0.10155 & 0.16005 & 0.17266
\end{array}
\]
}

\noindent\textbf{Diagnostic observations and replies.}
The request with diagnostics reported a forward lift of \(0.289794\) and a
signed scaled residual of \(+0.16696\) for the inverse-fit start. The forward
solve converged and the design was admissible. The masked request contained
only the shared entries. No probe or agreement observations or
forward evaluation of the alternate were available at that decision. The
sensitivities and repair agreement in main-text Figure~1(b) describe the action,
not the information the agent received before choosing it. The common response format
required exactly three fields: an action from the menu, a nomination and an
evidence reference. In the last two fields the agent could give a text value
or explicitly indicate that it had no value to give.

\begin{samepage}
\noindent With diagnostics
\begin{verbatim}
{"action":"repair_small","nominate":"action_result","evidence":"g0"}
\end{verbatim}
\noindent With diagnostics masked
\begin{verbatim}
{"action":"restart","nominate":"action_result","evidence":"g1"}
\end{verbatim}
\end{samepage}

The evidence references point to the starting geometry and the alternate,
respectively. The repair verified only at the higher cap. The alternate was
checked and missed the lift tolerance at both caps (Section~\ref{sec:si-airfoil-verification}).

A probe gives a sampled change in one coordinate and the corresponding
derivative of the scaled response when available. The agreement ratio
compares the observed and predicted decreases where the latter exceeds the
numerical guard in Section~\ref{sec:si-controller-rules}. A low ratio questions the local approximation.
The trial can still be nominated if eligible.

The main article distinguishes the active trial from the design nominated
for checking. The earlier resolved nomination stays fixed for its own cap
even if a later action changes the final submission.

\subsection{Action selection, deployment starts and recovery paths}

\paragraph{Learned action selector.}
The error feature takes the smallest maximum scaled error over available
responses, caps it at 10 and divides by 10. Without a response it uses 1
and sets a missing-residual indicator. Additional features are a constant,
indicators for the second decision and an alternate residual entry, and
task indicators. Eligibility is checked separately. Among top-scoring
ties the selector prefers the controller's choice if available, then
small, medium and large repair, coordinate search, restart and stop in
that order. Leave-one-target-out squared error chose the ridge penalty
from \(\{0.1,1,10\}\).

\paragraph{Deployment starts.}
The matched policies share an ordered pair of catalog and inverse-fit
geometries. The catalog criterion uses the scaled lift difference for an
airfoil, the largest scaled modulus difference for a cell and the largest
scaled indexed-point error for a linkage. The inverse fit maps standardized
responses to normalized design coordinates by ridge regression with penalty
0.15 and a response-scale floor of \(10^{-3}\). Predictions are clipped to
the legal parameter box. If the clipped geometry fails the geometry rules,
the fit moves toward the catalog candidate along a fixed decreasing step
schedule and falls back to that candidate if needed. The frozen forward
surrogate uses standardized quadratic features, an intercept and a ridge
penalty of one (48 converged labels per task, including the shared labels). Frozen inverse initialization puts the inverse-fit geometry first.
Forward-surrogate initialization chooses its first geometry from the public catalog
and pairs it with the inverse-fit geometry. Cold-start classical search uses
target-independent starting geometries. All three workflows use the same tuned numerical
controller as the matched comparison.

\paragraph{Same-start recovery.}
The prespecified alternatives substitute a restart or the smallest local
repair for the numerical controller's first action when different. They
use the controller for any second decision. The scorer charges the
numerical work without a model reply.

\subsection{Periodic cell assembly}
\label{sec:si-cell-assembly}

Strip widths are perpendicular to their axes. The geometry check clips the
unit square at the nearest periodic strip boundaries and counts intersections
once. On the \(52\times52\) raster, each bilinear element takes its center's
material, with void stiffness \(10^{-7}\) times the solid stiffness.
Both solvers impose macroscopic normal and engineering shear strains to
calculate the effective stiffness. They identify opposite edge degrees of
freedom and fix a node to remove rigid translation. The reciprocals of the
compliance diagonal give the two Young's moduli and shear modulus.

The independent solver clips the squares of \(24\times24\) and \(42\times42\)
partitions at the strip boundaries and assembles constant-strain triangles
over the solid. Both solvers require the residual norm divided by one plus
the load norm to be below \(10^{-8}\). The checker requires the summed mesh
area to agree with the geometric solid area to within \(10^{-9}\) of unit
area. Its effective stiffness must be positive definite with maximum
absolute asymmetry below \(10^{-8}\). The change in each modulus enters the
refinement guard. Both calculations assume linear plane stress and ideal
periodic strip geometry.

\subsection{Numerical controller rule order}
\label{sec:si-controller-rules}

The numerical controller takes the first applicable choice. It stops to
submit the best eligible design at scaled error 0.60 or less. With no
eligible design it uses the unevaluated alternate, or coordinate search
if the alternate has been evaluated. Otherwise it uses coordinate search
if the last local repair took probes and its singular-value ratio is
missing or above \(10^4\). The next rule favors an unused alternate
after a rejected repair. If an
agreement ratio is available it repairs at radius 0.40 for a ratio at
least 0.65 and at 0.10 otherwise. Without a ratio it uses 0.22.
Non-stop actions nominate their output.

The singular-value ratio uses the unaugmented Jacobian, with
the denominator floored at \(10^{-15}\). An identically zero Jacobian
therefore yields a zero ratio, not a value above \(10^4\). Its step gives
no predicted decrease. After rejection the controller restarts from the
unused alternate. The separate probe audit treats rank-zero matrices
and ratios above \(10^4\) as degenerate
(Section~\ref{sec:si-rib-resolution}).

Local repair can reuse the updated Jacobian. It computes trial agreement
only when the predicted decrease in unregularized squared error,
\(\|\mathbf{r}\|_2^2-\|\mathbf{r}+J\mathbf{s}\|_2^2\), exceeds \(10^{-12}\).
The rank-one update divides by \(\max(\mathbf{s}^{\top}\mathbf{s},10^{-15})\).
The stop rule breaks ties by evaluation order. Coordinate search uses a
positive step at the midpoint and breaks ties by coordinate order.

\subsection{Scope of the exposure and timing comparisons}

The catalog and inverse-fit geometries were equally likely to come first across
targets. The study did not measure what reversing their order would change on
the same target. An agent may infer properties from the shapes even when the
diagnostics are hidden. Masking the measured diagnostics as a group leaves the
contribution of prior domain knowledge and of individual fields unresolved
(Section~\ref{sec:si-decision-inputs}).

The fixed-brief repeats describe delivery on those briefs under the same
model service. The six-configuration comparison reuses the same 60 targets and compares particular model
and reasoning settings. Transfer to other model versions, geometry representations
or wider action menus was not tested. The two time limits are scored from one
search, and a policy given only one decision at the higher cap could take
a different path.

The reconstructed scores apply the original operation allowances and
verification reserve before each recorded operation and score the resolved
first nomination at the lower cap and the resolved final nomination at the
higher cap. An explicit withdrawal clears the earlier nomination.
The cutoff-suspended requests retain the public caps even
though scoring ignores elapsed time. Of the 120 GPT-6.1-Sol episodes on
the held-out targets, 49 (10 aware and 39 masked) retained their live
decisions and charges, with unchecked nominations verified as needed.
The other 71 (50 aware and 21 masked) began fresh searches from the
initial design instead of resuming the interrupted live path.
Section~\ref{sec:si-fixed-charge} reports the resulting agreement and
the distinction between the live and reconstructed strict counts.

\FloatBarrier
\section{Handoff outcomes at both caps}

Among higher-cap designs within forward tolerance that were checked,
one rejection and two unresolved checks occurred for each incumbent
(33 controller designs and 30 selector designs in
Table~\ref{tab:handoff-failures}).

\begin{table}[H]
\centering
\small
\setlength{\tabcolsep}{4pt}
\caption{Handoff outcomes and failures at independent verification}
\label{tab:handoff-failures}
\begin{tabular}{llrrrrrrrr}
\toprule
& & \multicolumn{6}{c}{End-to-end outcome} & \multicolumn{2}{c}{Performed checks} \\
\cmidrule(lr){3-8}\cmidrule(lr){9-10}
Cap & Policy & Pass & None & Geom. & Spec. & Unres. & Cost & Check fail & Fwd rej. \\
\midrule
Lower & Diagnostic-aware agent & 2 & 25 & 0 & 0 & 0 & 33 & 0/2 & 0/2 \\
Lower & Diagnostic-masked agent & 9 & 8 & 0 & 17 & 3 & 23 & 19/28 & 1/9 \\
Lower & Numerical controller & 31 & 1 & 0 & 25 & 3 & 0 & 28/59 & 3/32 \\
Lower & Learned action selector & 28 & 0 & 0 & 29 & 3 & 0 & 32/60 & 3/29 \\
Lower & Cold-start classical search & 14 & 2 & 0 & 44 & 0 & 0 & 44/58 & 0/13 \\
Lower & Frozen inverse initialization & 39 & 0 & 0 & 17 & 4 & 0 & 21/60 & 2/38 \\
Lower & Forward-surrogate initialization & 19 & 3 & 0 & 37 & 1 & 0 & 38/57 & 1/20 \\
Higher & Diagnostic-aware agent & 18 & 25 & 0 & 7 & 0 & 10 & 7/25 & 1/17 \\
Higher & Diagnostic-masked agent & 5 & 8 & 0 & 14 & 3 & 30 & 16/21 & 1/6 \\
Higher & Numerical controller & 31 & 0 & 0 & 26 & 3 & 0 & 29/60 & 3/33 \\
Higher & Learned action selector & 29 & 0 & 0 & 28 & 3 & 0 & 31/60 & 3/30 \\
Higher & Cold-start classical search & 18 & 0 & 0 & 42 & 0 & 0 & 42/60 & 0/18 \\
Higher & Frozen inverse initialization & 37 & 0 & 0 & 22 & 1 & 0 & 23/60 & 3/39 \\
Higher & Forward-surrogate initialization & 29 & 0 & 0 & 26 & 5 & 0 & 31/60 & 3/29 \\
\bottomrule
\end{tabular}
\par\smallskip
\begin{minipage}{0.97\linewidth}\footnotesize
The end-to-end columns partition the 60 scheduled targets per policy and cap.
The last three workflows at each cap use the same numerical controller after initialization.
None is no nomination. Geom. and Spec. denote invalid geometry and rejection
under the verifier acceptance rule, respectively. Unres. includes inconclusive checks and nominations that
fit the cap before checking but had too little time for the check reserve.
Cost covers nominations over cap before or after checking and takes precedence
over any checker verdict. Check fail counts nonpassing checks, including
inconclusive checks, per performed check. Fwd rej. applies that rule to
performed checks on nominal forward passes. Skipped checks are excluded
from both verifier columns. One masked higher-cap nomination had an
inconclusive check whose charge pushed the handoff over cap. It contributes
to Cost and Check fail.
\end{minipage}
\end{table}

The incumbents differed on 32 of 60 action sequences (27 first
decisions and five of 20 shared second decisions). On both airfoil
anchors the aware agent and incumbents passed all five higher-cap
repeats; the masked agent passed fewer. Neither rib-cell anchor passed
in any repeat under any policy (Section~\ref{sec:si-fixed-target-repeats}).

\FloatBarrier
\section{Decision paths and fixed-charge replay}

\subsection{Discordant pairs under the two live caps}
\begin{table}[!htbp]
\centering
\scriptsize
\setlength{\tabcolsep}{4pt}
\caption{Lower-cap live agent pairs with exactly one verified handoff}
\label{tab:live-discordance-1}
\begin{tabular}{@{}lllllllll@{}}
\toprule
Brief & \multicolumn{4}{l}{Aware: action, nomination, checked, verdict} & \multicolumn{4}{l}{Masked: action, nomination, checked, verdict} \\
\midrule
Airfoil 1 & Stop & Start & Yes & Pass & Restart & Alternate & No & Unobserved (late) \\
Airfoil 4 & Small repair & Repair trial & No & Unobserved (late) & Restart & Alternate & Yes & Pass \\
Airfoil 8 & Medium repair & None & No & Unobserved (none) & Restart & Alternate & Yes & Pass \\
Airfoil 9 & Small repair & Repair trial & No & Unobserved (late) & Restart & Alternate & Yes & Pass \\
Airfoil 11 & Stop & Start & No & Unobserved (late) & Restart & Alternate & Yes & Pass \\
Airfoil 12 & Stop & Start & No & Unobserved (late) & Restart & Alternate & Yes & Pass \\
Airfoil 14 & Small repair & Repair trial & No & Unobserved (late) & Restart & Alternate & Yes & Pass \\
Airfoil 17 & Stop & Start & Yes & Pass & Restart & Alternate & No & Unobserved (late) \\
Airfoil 19 & Small repair & Repair trial & No & Unobserved (late) & Restart & Alternate & Yes & Pass \\
Rib cell 3 & Large repair & Repair trial & No & Unobserved (late) & Restart & Alternate & Yes & Pass \\
Rib cell 16 & Large repair & None & No & Unobserved (none) & Restart & Alternate & Yes & Pass \\
\bottomrule
\end{tabular}
\par\smallskip
\begin{minipage}{0.97\linewidth}\footnotesize
The action is the first recorded choice. The nomination is the geometry resolved for the stated cap. Briefs are numbered within task. A physical verdict is unobserved when no check took place.
\end{minipage}
\end{table}

\begin{table}[!htbp]
\centering
\scriptsize
\setlength{\tabcolsep}{4pt}
\caption{Higher-cap live agent pairs with exactly one verified handoff}
\label{tab:live-discordance-2}
\begin{tabular}{@{}lllllllll@{}}
\toprule
Brief & \multicolumn{4}{l}{Aware: action, nomination, checked, verdict} & \multicolumn{4}{l}{Masked: action, nomination, checked, verdict} \\
\midrule
Airfoil 1 & Stop & Start & Yes & Pass & Restart & Alternate & No & Unobserved (late) \\
Airfoil 2 & Stop & Start & Yes & Pass & Restart & Alternate & No & Unobserved (late) \\
Airfoil 5 & Small repair & Repair trial & Yes & Pass & Restart & Alternate & No & Unobserved (late) \\
Airfoil 8 & Medium repair & None & No & Unobserved (none) & Restart & Alternate & Yes & Pass \\
Airfoil 9 & Small repair & Repair trial & Yes & Pass & Restart & Alternate & No & Unobserved (late) \\
Airfoil 10 & Small repair & Repair trial & Yes & Pass & Restart & Alternate & No & Unobserved (late) \\
Airfoil 11 & Stop & Start & Yes & Pass & Restart & Alternate & No & Unobserved (late) \\
Airfoil 12 & Stop & Start & Yes & Pass & Restart & Alternate & No & Unobserved (late) \\
Airfoil 13 & Small repair & Repair trial & Yes & Pass & Restart & Alternate & Yes & Miss \\
Airfoil 14 & Small repair & Repair trial & Yes & Pass & Restart & Alternate & No & Unobserved (late) \\
Airfoil 17 & Stop & Start & Yes & Pass & Restart & Alternate & No & Unobserved (late) \\
Airfoil 18 & Small repair & Repair trial & Yes & Pass & Restart & Alternate & No & Unobserved (late) \\
Airfoil 19 & Small repair & Repair trial & Yes & Pass & Restart & Alternate & No & Unobserved (late) \\
Airfoil 20 & Small repair & Repair trial & Yes & Pass & Restart & Alternate & No & Unobserved (late) \\
Rib cell 4 & Medium repair & Repair trial & Yes & Pass & Restart & Alternate & Yes & Miss \\
Rib cell 6 & Medium repair & Repair trial & Yes & Pass & Restart & Alternate & Yes & Miss \\
Rib cell 16 & Large repair & None & No & Unobserved (none) & Restart & Alternate & Yes & Pass \\
\bottomrule
\end{tabular}
\par\smallskip
\begin{minipage}{0.97\linewidth}\footnotesize
The action is the first recorded choice. The nomination is the geometry resolved for the stated cap. Briefs are numbered within task. A physical verdict is unobserved when no check took place.
\end{minipage}
\end{table}

Of the 12 aware-only wins that began within forward tolerance, five
retained the start and seven repaired it. Neither masked-only win had
an aware submission.
\subsection{Reply charges and decision stages}
\label{sec:si-fixed-charge}

Table~\ref{tab:charge-yields} gives the three charges under the scoring
rule in the article. At zero reply charge the outcomes equal those with
the cutoff suspended. Fifteen of the 18 simultaneous masking intervals
include zero. The numerical references retain their original deadlines.
At the pooled median charge of 9.87\,s, the aware agents verified
21--32 of 60 and the masked agents verified 2--19. No second request fit
under the original caps, and no handoff was late.

Rescoring 168 original GPT-6.1-Sol episodes (including repeats) reproduced
all 336 cap-level outcomes. Substituting fresh recorded trajectories for
the 71 interrupted episodes gave the same pass status in 65 cases and
the same exact status in 34. At measured charge, the reconstruction
verified 16 and 3 of 60 compared with 18 and 5 live, respectively.
The 18 live aware handoffs were 16 airfoils and two rib cells.

The separate 6.9\,s sensitivity uses the median of 911 recorded replies
from the OpenAI and Anthropic configurations. Two replies at that charge
cost 13.8\,s, more than any of the original longer deadlines. With the
original 3.579\,s reserve, the verified designs were precisely the
independently passing starts on which an agent stopped. The masked
agents restarted on 10--18 of the 18 passing starts, whereas the agents
shown diagnostics did not restart on any of them.

\begin{table}[!htbp]
\centering
\footnotesize
\setlength{\tabcolsep}{4pt}
\caption{Higher-cap handoffs across all six configurations when each recorded reply is assigned zero, the pooled six-model median (9.87\,s), or its measured time}
\label{tab:charge-yields}
\begin{tabular}{@{}llrrr@{}}
\toprule
Configuration & Reply charge & Aware & Masked & Gain (pp) \\
\midrule
GPT-6.1-Sol & Zero & 37 & 18 & \(+31.7\ [+0.4,+56.2]\) \\
GPT-6.1-Sol & Pooled median (9.87\,s) & 28 & 18 & \(+16.7\ [-11.8,+41.6]\) \\
GPT-6.1-Sol & Measured & 16 & 3 & \(+21.7\ [-6.8,+45.6]\) \\
GPT-6-Astra & Zero & 38 & 19 & \(+31.7\ [-1.2,+57.6]\) \\
GPT-6-Astra & Pooled median (9.87\,s) & 30 & 18 & \(+20.0\ [-9.7,+45.4]\) \\
GPT-6-Astra & Measured & 37 & 18 & \(+31.7\ [-1.2,+57.6]\) \\
Claude Opus 5.5 & Zero & 32 & 24 & \(+13.3\ [-9.4,+33.9]\) \\
Claude Opus 5.5 & Pooled median (9.87\,s) & 21 & 19 & \(+3.3\ [-20.6,+26.6]\) \\
Claude Opus 5.5 & Measured & 16 & 3 & \(+21.7\ [-6.8,+45.6]\) \\
Claude Sonnet 5.5 & Zero & 31 & 4 & \(+45.0\ [+16.5,+65.9]\) \\
Claude Sonnet 5.5 & Pooled median (9.87\,s) & 21 & 2 & \(+31.7\ [+6.0,+52.9]\) \\
Claude Sonnet 5.5 & Measured & 18 & 2 & \(+26.7\ [-1.2,+49.3]\) \\
Gemini 4 Hydrogen & Zero & 34 & 19 & \(+25.0\ [-6.2,+50.8]\) \\
Gemini 4 Hydrogen & Pooled median (9.87\,s) & 32 & 19 & \(+21.7\ [-8.5,+47.2]\) \\
Gemini 4 Hydrogen & Measured & 9 & 3 & \(+10.0\ [-11.0,+29.5]\) \\
Gemini 4 Neon & Zero & 38 & 20 & \(+30.0\ [-0.9,+54.5]\) \\
Gemini 4 Neon & Pooled median (9.87\,s) & 31 & 19 & \(+20.0\ [-9.7,+45.4]\) \\
Gemini 4 Neon & Measured & 7 & 2 & \(+8.3\ [-14.3,+29.5]\) \\
\bottomrule
\end{tabular}
\par\smallskip
\begin{minipage}{0.97\linewidth}\footnotesize
Counts are out of 60 targets across all six configurations (OpenAI, Anthropic, Google) under the original 3.579\,s private reserve. Gains and simultaneous 95\% Kullback--Leibler intervals are within row. The pooled median reply charge across all 1360 recorded replies is 9.87\,s. GPT-6.1-Sol uses the reconstructed trajectory rather than the live run at the measured charge.
\end{minipage}
\end{table}

\begin{table}[!htbp]
\centering
\footnotesize
\setlength{\tabcolsep}{4pt}
\caption{First decisions and higher-cap handoff by decision stage across all six configurations}
\label{tab:decision-stages}
\begin{tabular}{@{}llrrrrr@{}}
\toprule
Configuration & Scoring & \shortstack{Stop on\\passing start} & \shortstack{Restart on\\passing start} & \shortstack{Stop on\\failing start} & \shortstack{Verified\\before decision 2} & \shortstack{Verified\\after decision 2} \\
\midrule
GPT-6.1-Sol & Live & 7/0 & 0/18 & 0/0 & 18/3 & 0/2 \\
GPT-6.1-Sol & Suspended & 9/0 & 0/18 & 0/0 & 9/0 & 28/18 \\
GPT-6-Astra & Recon. & 9/0 & 0/18 & 0/0 & 10/0 & 27/18 \\
GPT-6-Astra & Suspended & 9/0 & 0/18 & 0/0 & 9/0 & 29/19 \\
Claude Opus 5.5 & Recon. & 11/1 & 0/10 & 1/0 & 12/3 & 4/0 \\
Claude Opus 5.5 & Suspended & 11/1 & 0/10 & 1/0 & 11/1 & 21/23 \\
Claude Sonnet 5.5 & Recon. & 16/0 & 0/14 & 2/0 & 18/2 & 0/0 \\
Claude Sonnet 5.5 & Suspended & 16/0 & 0/14 & 2/0 & 16/0 & 15/4 \\
Gemini 4 Hydrogen & Recon. & 13/0 & 0/17 & 1/0 & 9/3 & 0/0 \\
Gemini 4 Hydrogen & Suspended & 13/0 & 0/17 & 1/0 & 13/0 & 21/19 \\
Gemini 4 Neon & Recon. & 14/0 & 0/16 & 3/0 & 7/2 & 0/0 \\
Gemini 4 Neon & Suspended & 14/0 & 0/16 & 3/0 & 14/0 & 24/20 \\
\bottomrule
\end{tabular}
\par\smallskip
\begin{minipage}{0.97\linewidth}\footnotesize
Entries are aware / masked across all six configurations (OpenAI, Anthropic, Google). Of 60 shared starts, 18 passed independent checking and 42 did not. For reconstructed configurations, the first-action columns describe the full trajectories, while the last two columns classify verified handoffs by decisions admitted in the stated scoring regime. See Supplementary Section~S5.3 for explicit abstentions and invalid replies.
\end{minipage}
\end{table}

With a common charge of 6.9\,s, the start-nomination baselines make
no model calls. For the configurations listed below, showing diagnostics
yielded 9--16 verified designs under the original reserve, below the 18
verified by submitting the starting design. With the reserve matched to
the reply charge, the counts rose to 21--30, but every simultaneous
interval against that baseline included zero. One baseline submits the
eligible start without consulting
diagnostics, and the other two submit it only if the magnitude of the
initial scaled forward residual meets the stated threshold. The two
thresholds verified 12 and 16 designs, respectively. With the original
reserve, second requests led to 35--50 overruns in the arms shown
diagnostics. Matching the decision reserve to the reply charge stops
search after one affordable decision and preserves its resolved nomination
for checking. No path exceeded the cap in that replay (0 of 60 per arm).
The live numerical controller already verified 31 at the shorter cap.
Both reserves were tested on fixed recorded choices rather than on agents
allowed to adapt to the new budget.

\begin{center}
\footnotesize
\setlength{\tabcolsep}{3pt}
\begin{tabular}{@{}lcccc@{}}
\toprule
\multicolumn{5}{@{}l}{\textbf{6.9\,s reply sensitivity: starting designs and two reserves}} \\
\addlinespace
\multicolumn{2}{@{}l}{Start-nomination baseline} & Verified & By task & \\
\midrule
\multicolumn{2}{@{}l}{Diagnostic-free eligible start} & 18/60 & 16/2/0 & \\
\multicolumn{2}{@{}l}{Development threshold, \(\lvert r\rvert\le 0.60\)} & 12/60 & 12/0/0 & \\
\multicolumn{2}{@{}l}{Forward tolerance, \(\lvert r\rvert\le 1.00\)} & 16/60 & 16/0/0 & \\
\midrule
\multicolumn{5}{@{}l}{\textit{Original 3.579\,s reserve}} \\
\addlinespace
Configuration & Verified & Over cap & \multicolumn{2}{c@{}}{Versus eligible start} \\
GPT-6.1-Sol (high) & 9/0 & 50/60 & \multicolumn{2}{c@{}}{\(-15.0\) pp, \(p=0.00391\)} \\
GPT-6-Astra (medium) & 9/0 & 50/60 & \multicolumn{2}{c@{}}{\(-15.0\) pp, \(p=0.00391\)} \\
Claude Opus 5.5 (high) & 11/1 & 47/37 & \multicolumn{2}{c@{}}{\(-11.7\) pp, \(p=0.0156\)} \\
Claude Sonnet 5.5 (high) & 16/0 & 35/3 & \multicolumn{2}{c@{}}{\(-3.3\) pp, \(p=0.500\)} \\
\midrule
\multicolumn{5}{@{}l}{\textit{Matched 6.9\,s one-decision reserve}} \\
\addlinespace
Configuration & Verified & \shortstack{By task\\shown (masked)}
  & Versus masked & Versus eligible start \\
\addlinespace
GPT-6.1-Sol (high) & 28/18 & 19/2/7 &
  \(+16.7\ [-11.8,+41.6]\) & \(+16.7\ [-3.7,+36.0]\) \\
 & & (16/2/0) & \(p=0.0213\) & \(p=0.00195\) \\
\addlinespace
GPT-6-Astra (medium) & 30/18 & 19/2/9 &
  \(+20.0\ [-9.7,+45.4]\) & \(+20.0\ [-1.8,+40.0]\) \\
 & & (16/2/0) & \(p=0.00754\) & \(p=0.000488\) \\
\addlinespace
Claude Opus 5.5 (high) & 21/19 & 18/2/1 &
  \(+3.3\ [-20.6,+26.6]\) & \(+5.0\ [-8.4,+19.7]\) \\
 & & (13/2/4) & \(p=0.754\) & \(p=0.250\) \\
\addlinespace
Claude Sonnet 5.5 (high) & 21/2 & 19/2/0 &
  \(+31.7\ [+6.0,+52.9]\) & \(+5.0\ [-8.4,+19.7]\) \\
 & & (2/0/0) & \(p=3.81\times 10^{-6}\) & \(p=0.250\) \\
\bottomrule
\end{tabular}
\par\smallskip
\begin{minipage}{0.97\linewidth}
Task counts are ordered airfoil, rib cell and linkage. Replay counts are
out of 60 per arm, with diagnostics shown first and masked second.
Contrasts are for the arm shown diagnostics, in percentage points, with
row-wise simultaneous 95\% Kullback--Leibler (KL) intervals (\(0.05/12\) per tail) where shown
and exact McNemar \(p\)-values.
\end{minipage}
\end{center}

Under the matched reserve, GPT-6.1-Sol had 10 wins and no losses
against the eligible-start baseline. GPT-6-Astra had 12 wins and no losses.

The up-front independent check is charged at the greater of its measured
time and the verification reserve. This leaves less time to search when the
start fails. The minimum charges are 0.0177\,s for
airfoils, 0.4096\,s for rib cells and 0.00015\,s for linkages. The 18 passing
starts were 16 airfoils and two rib cells. On the live traces, each arm
added one airfoil from a failing start, by repair with diagnostics or by
restart with masking. One masked rib-cell pass charged at 12.214\,s became
12.623\,s after the extra check charge, beyond the 12.525\,s cap. No live
linkage handoff passed. Linkage gains on failing starts were offline.

Reconstructed GPT-6-Astra's failing-start handoffs came from 19 repairs
with diagnostics and six alternate starts without them. The replay table
below separates the two routes. At the common 6.9\,s charge with the
original 3.579\,s reserve, all six configurations tied at 18 versus 18
with no verified handoffs from failing starts (\(+0.0\) points,
\([-8.7,+8.7]\), exact \(p=1.0\)). With a matching 6.9\,s reserve, the
aware and masked counts ranged from 21--32 and 19--25, respectively,
including 3--14 and 1--7 from failing starts. Paired gains ranged from
\(-5.0\) to \(+11.7\) points (exact \(p\ge 0.092\)). Replies took at least 97\% of mean live
charged time in each task and arm. With a 6.9\,s charge and matching
request allowance, Claude Opus 5.5 reversed to 21 with diagnostics versus
24 masked (\(-5.0\) points), and all six simultaneous intervals included
zero. At the pooled median without the up-front check, Gemini 4 Hydrogen
led the aware scores at 32 of 60 and Gemini 4 Neon followed at 31. The
largest cutoff-suspended gains on failing starts came from linkage
repairs. The replay does not separate action and nomination effects or
test a format-matched control record.

\begin{table}[!htbp]
\centering
\scriptsize
\setlength{\tabcolsep}{2.5pt}
\caption{Verify-and-retain eligible start counterfactual across all six configurations (60 targets: 18 passing starts preserved, 42 initially failing starts replayed). Handoffs on failing starts are split by geometric origin.}
\begin{tabular}{@{}lrrrrrr@{}}
\toprule
Configuration & Total / arm & \shortstack{Failing-start\\ / arm}
  & \shortstack{Failing-start by task\\shown (masked)}
  & \shortstack{Repair / alt-start\\(shown; masked)}
  & \shortstack{Gain (pp)\\and KL interval} & Exact \(p\) \\
\midrule
\multicolumn{7}{@{}l}{\textit{Live measured-time trace check}} \\
GPT-6.1-Sol (high) & 19/19 & 1/1 & 1/0/0 (1/0/0) & 1/0; 0/1 & \(+0.0\ [-13.5,+13.5]\) & 1.0 \\
\addlinespace
\multicolumn{7}{@{}l}{\textit{Strict measured times (reconstructed)}} \\
GPT-6.1-Sol (high) & 19/19 & 1/1 & 0/0/1 (1/0/0) & 1/0; 0/1 & \(+0.0\ [-13.5,+13.5]\) & 1.0 \\
GPT-6-Astra (medium) & 37/24 & 19/6 & 3/0/16 (4/2/0) & 19/0; 0/6 & \(+21.7\ [-8.5,+47.2]\) & 0.00443 \\
Claude Opus 5.5 (high) & 20/18 & 2/0 & 2/0/0 (0/0/0) & 2/0; 0/0 & \(+3.3\ [-8.6,+16.8]\) & 0.500 \\
Claude Sonnet 5.5 (high) & 20/19 & 2/1 & 2/0/0 (1/0/0) & 2/0; 0/1 & \(+1.7\ [-13.4,+16.8]\) & 1.0 \\
Gemini 4 Hydrogen (medium) & 18/18 & 0/0 & 0/0/0 (0/0/0) & 0/0; 0/0 & \(+0.0\ [-8.7,+8.7]\) & 1.0 \\
Gemini 4 Neon (low) & 18/18 & 0/0 & 0/0/0 (0/0/0) & 0/0; 0/0 & \(+0.0\ [-8.7,+8.7]\) & 1.0 \\
\addlinespace
\multicolumn{7}{@{}l}{\textit{Common 6.9\,s charge, original 3.579\,s reserve}} \\
All six configurations & 18/18 & 0/0 & 0/0/0 (0/0/0) & 0/0; 0/0 & \(+0.0\ [-8.7,+8.7]\) & 1.0 \\
\addlinespace
\multicolumn{7}{@{}l}{\textit{Common 6.9\,s charge, matched 6.9\,s one-decision reserve}} \\
GPT-6.1-Sol (high) & 28/24 & 10/6 & 3/0/7 (4/2/0) & 10/0; 0/6 & \(+6.7\ [-17.2,+29.2]\) & 0.344 \\
GPT-6-Astra (medium) & 30/24 & 12/6 & 3/0/9 (4/2/0) & 12/0; 0/6 & \(+10.0\ [-15.6,+33.6]\) & 0.146 \\
Claude Opus 5.5 (high) & 21/24 & 3/6 & 2/0/1 (2/0/4) & 3/0; 4/2 & \(-5.0\ [-22.4,+12.8]\) & 0.375 \\
Claude Sonnet 5.5 (high) & 21/19 & 3/1 & 3/0/0 (1/0/0) & 3/0; 0/1 & \(+3.3\ [-8.6,+16.8]\) & 0.500 \\
Gemini 4 Hydrogen (medium) & 32/25 & 14/7 & 3/0/11 (4/2/1) & 14/0; 2/5 & \(+11.7\ [-14.7,+35.6]\) & 0.0923 \\
Gemini 4 Neon (low) & 31/25 & 13/7 & 3/0/10 (4/2/1) & 13/0; 2/5 & \(+10.0\ [-15.6,+33.6]\) & 0.146 \\
\addlinespace
\multicolumn{7}{@{}l}{\textit{Cutoff suspended, up to two decisions}} \\
GPT-6.1-Sol (high) & 37/24 & 19/6 & 4/0/15 (4/2/0) & 18/1; 0/6 & \(+21.7\ [-6.8,+45.6]\) & 0.00235 \\
GPT-6-Astra (medium) & 38/25 & 20/7 & 3/0/17 (4/2/1) & 20/0; 1/6 & \(+21.7\ [-8.5,+47.2]\) & 0.00443 \\
Claude Opus 5.5 (high) & 32/27 & 14/9 & 3/1/10 (3/0/6) & 13/1; 7/2 & \(+8.3\ [-11.7,+27.3]\) & 0.125 \\
Claude Sonnet 5.5 (high) & 31/19 & 13/1 & 3/0/10 (1/0/0) & 13/0; 0/1 & \(+20.0\ [-1.8,+40.0]\) & 0.000488 \\
Gemini 4 Hydrogen (medium) & 34/25 & 16/7 & 3/0/13 (4/2/1) & 16/0; 2/5 & \(+15.0\ [-12.8,+39.7]\) & 0.0352 \\
Gemini 4 Neon (low) & 38/26 & 20/8 & 3/1/16 (4/2/2) & 19/1; 2/6 & \(+20.0\ [-7.9,+43.7]\) & 0.00418 \\
\bottomrule
\end{tabular}
\par\smallskip
\begin{minipage}{0.96\linewidth}\footnotesize
Totals are verified handoffs out of 60. Failing-start counts are out of 42.
Counts show the arm with diagnostics first and the masked arm second, in
airfoil, rib-cell and linkage order for task breakdowns. The ``Repair / alt-start''
column splits verified handoffs on initially failing starts
into designs modified by a repair operator and supplied alternate starting
geometries reached by a restart. Gains are shown minus masked in percentage
points, with simultaneous 95\% Kullback--Leibler (KL) intervals and
exploratory exact McNemar \(p\)-values.
\end{minipage}
\end{table}

The Google configurations often had no submission when the deadline
prevented further work, as shown in the main article's handoff outcome
table. A reply
that tried to invoke a tool instead of choosing an available action
was a different outcome, and neither configuration recorded a
request timeout. The reply shares below include the fixed-brief
repeats and are separate from the target-level verdicts.

\begin{center}
\small
\begin{tabular}{@{}lrr@{}}
\toprule
Configuration & With diagnostics & Without diagnostics \\
\midrule
Gemini 4 Hydrogen & 7/144 & 49/168 \\
Gemini 4 Neon & 0/139 & 41/168 \\
\bottomrule
\end{tabular}
\end{center}
The denominators are all recorded requests in the respective group.
These shares measure replies that tried to invoke a tool rather than
selecting a policy action. They are not timeout or late-delivery rates.

\begin{figure}[!htbp]
\centering
\includegraphics[width=\linewidth,height=.78\textheight,keepaspectratio]{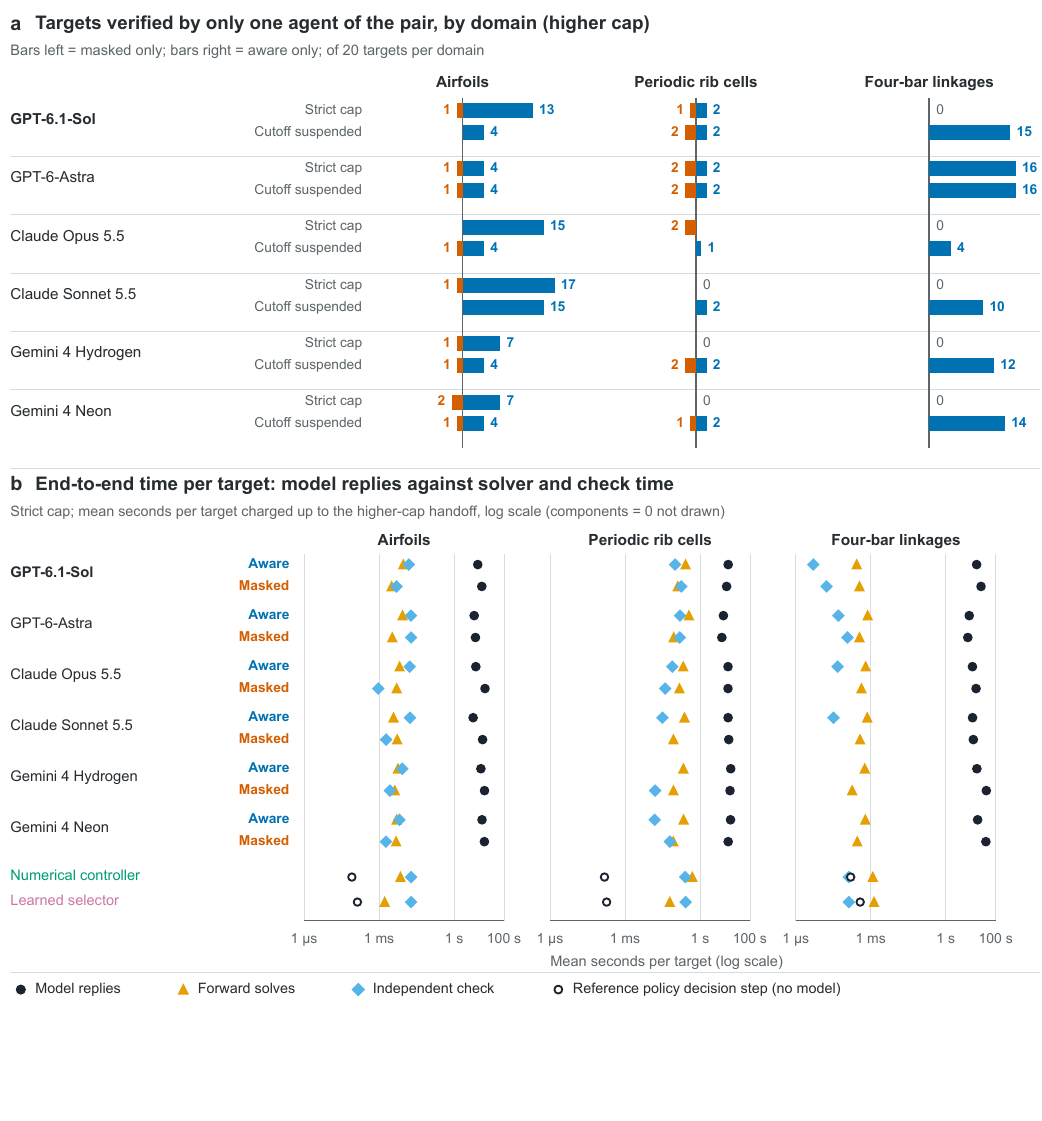}
\caption{Paired outcomes and timing components for all six configurations.
(a) Handoffs verified by only the masked agent or only the agent shown
diagnostics, out of 20 targets per task, under strict and cutoff-suspended
scoring. Strict denotes live admission for GPT-6.1-Sol and reconstructed
scoring for the other five. (b) Mean charge per target at the strict
higher cap. The plot separates model replies or reference policy
decisions, forward work and independent verification. Zero charges are
omitted on the logarithmic axis.}
\label{fig:si-mechanism}
\end{figure}

Across all six configurations, mean reply time per target ranged from
5.7 to 41.6\,s across arms and tasks at the original deadlines. Among
the OpenAI and Anthropic configurations, the upper end was 25.6\,s.
Mean forward and independent-check times were at most about 0.36 and
0.18\,s, respectively. Replies accounted for at least 94.3\% of charged
time. The numerical controller averaged 0.033\,s on airfoils, 0.77\,s
on rib cells and 0.015\,s on linkages. Figure~\ref{fig:si-mechanism}
shows the timing components. A recorded choice need not count if the
original deadline left too little time to request it.

\subsection{What limited rib-cell and linkage verification}

The second axial-dominant rib-cell brief illustrates two limits of the
forward image. All four width probes at the shared start left the
predicted moduli unchanged. The largest difference between the raster
and fitted-mesh moduli at that start was 0.0181 against a tolerance of
0.010. For the separate rib-cell sensitivity search, a scaled forward
error of 1.78 accompanied an unresolved independent verdict because
the interval formed by the measured error and its refinement allowance
straddled the tolerance. That outcome is not from the time-matched
search in the main article.

On the second short-crank linkage brief, the original live aware agent
made no nomination. In the comparison that used the two-decision
trajectory for reconstruction, the strict cap admitted the large first
repair but not the second decision. The first repair had a worst
indexed error of 0.02183 ground spans and missed the independent
check. A small second repair admitted with the cutoff suspended reduced
that error to 0.00550 against tolerance 0.015, with transmission-angle
extrema of \(58.1^\circ\) and \(76.5^\circ\), and independently passed.
This case illustrates a late path correction, not recovery from a
transmission-angle violation. In the separate same-start recovery
comparison, the long-crank example in the main text moves from a
worst indexed error of 0.0485 to 0.0013. The two designs have
transmission-angle ranges of \(61^\circ\)--\(107^\circ\) and
\(60^\circ\)--\(110^\circ\), respectively. All 18 designs in the
nine controller--replay pairs stayed inside the admissible band,
with observed extremes of \(43^\circ\) and \(112^\circ\) against
the admissible band of \(25^\circ\)--\(155^\circ\). The worked linkage
is the fourth brief in the long-crank family. Five of the nine linkage
misses were recovered under the original longer deadline. Independent
feasibility witnesses confirm that the live linkage misses were not
evidence of infeasible briefs.

\begin{table}[!htbp]
\centering
\footnotesize
\setlength{\tabcolsep}{4pt}
\caption{Time components with the cutoff suspended across all six configurations}
\label{tab:suspended-times}
\begin{tabular}{@{}llrrr@{}}
\toprule
Configuration & Arm & Airfoil & Rib cell & Four-bar \\
\midrule
GPT-6.1-Sol & Aware & 12.5 / 0.00822 / 0.02 & 22.3 / 0.401 / 0.157 & 35.3 / 0.000788 / \(5.8\times10^{-5}\) \\
GPT-6.1-Sol & Masked & 13.1 / 0.00323 / 0.0346 & 11.7 / 0.132 / 0.234 & 26.8 / 0.000426 / \(9.5\times10^{-5}\) \\
GPT-6-Astra & Aware & 6.44 / 0.00865 / 0.0188 & 8.99 / 0.392 / 0.166 & 9 / 0.000786 / \(5.3\times10^{-5}\) \\
GPT-6-Astra & Masked & 7.11 / 0.00336 / 0.0189 & 7.47 / 0.0893 / 0.155 & 7.58 / 0.000377 / 0.000124 \\
Claude Opus 5.5 & Aware & 8.36 / 0.00705 / 0.0185 & 19.1 / 0.354 / 0.147 & 18.7 / 0.000836 / \(5.3\times10^{-5}\) \\
Claude Opus 5.5 & Masked & 31 / 0.00948 / 0.0147 & 26.7 / 0.285 / 0.109 & 31.3 / 0.000469 / \(4.5\times10^{-5}\) \\
Claude Sonnet 5.5 & Aware & 6.12 / 0.00421 / 0.0181 & 14.6 / 0.363 / 0.131 & 15.6 / 0.000787 / \(5.3\times10^{-5}\) \\
Claude Sonnet 5.5 & Masked & 19.2 / 0.00882 / 0.0046 & 14.1 / 0.141 / 0.0157 & 13.2 / 0.000455 / 0 \\
Gemini 4 Hydrogen & Aware & 14.6 / 0.0061 / 0.0176 & 34.6 / 0.341 / 0.159 & 36 / 0.000815 / \(7.9\times10^{-5}\) \\
Gemini 4 Hydrogen & Masked & 34.3 / 0.00484 / 0.0183 & 29.9 / 0.0976 / 0.157 & 84.4 / 0.00021 / \(1.6\times10^{-5}\) \\
Gemini 4 Neon & Aware & 16.3 / 0.00549 / 0.0185 & 31.6 / 0.319 / 0.156 & 34.5 / 0.000786 / \(8.1\times10^{-5}\) \\
Gemini 4 Neon & Masked & 32.9 / 0.00538 / 0.0183 & 26.1 / 0.0856 / 0.157 & 82 / 0.000413 / \(4.8\times10^{-5}\) \\
\bottomrule
\end{tabular}
\par\smallskip
\begin{minipage}{0.97\linewidth}\footnotesize
Entries are mean seconds per target for model replies / forward work / independent check, out of 20 targets per task across all six configurations (OpenAI, Anthropic, Google). Other billed operations are not in these columns. The cutoff is suspended, not the model reply charge.
\end{minipage}
\end{table}

\FloatBarrier
\begingroup
\small
\setlength{\bibsep}{0.6pt}
\bibliography{refs}
\endgroup